\documentclass[aps,prd,reprint,a4paper,nofootinbib,superscriptaddress]{revtex4-2}

\usepackage{bbm}
\usepackage{amsmath}
\usepackage{mathtools}

\usepackage{graphicx}
\usepackage{float}
\usepackage{amssymb}%,ulem

\usepackage{amssymb}
\usepackage{hyperref}
\usepackage{epstopdf}

\usepackage[utf8]{inputenc}
\hypersetup{
    colorlinks=true,
    linkcolor=blue,
    citecolor=red,
}
\usepackage{color}
\usepackage[T1]{fontenc}
\usepackage{txfonts}
\usepackage{mathrsfs}
\usepackage{latexsym}
\usepackage{epsfig}
\usepackage{epstopdf}
\usepackage{epstopdf}
\usepackage{graphicx}
\usepackage{amssymb}
\usepackage{amsmath}
\usepackage{dcolumn}
\usepackage{bm}
\usepackage{color}
\usepackage{comment}
\usepackage{xcolor}
\usepackage{dsfont}
\usepackage{amsmath}
\usepackage{epsfig}
\usepackage{tabularx}
\usepackage{array}
\usepackage{subfig}
\usepackage{color}
\usepackage{float}
\usepackage{orcidlink}
\allowdisplaybreaks
\usepackage{hyperref}
\hypersetup{colorlinks=true,linkcolor=blue,citecolor=blue}
\usepackage{tikz}
\usepackage{placeins}
\usepackage{graphicx}
\usepackage{xcolor, soul}
\sethlcolor{green}
\usepackage{dcolumn}
\usepackage{bm}
\usepackage{placeins}
\usepackage{color}
\usepackage{enumitem}
\usepackage{mathrsfs}
\usepackage{amsmath}
\usepackage{amsmath}
\usepackage{amssymb}
\usepackage{placeins}
\usepackage{cleveref}
\usepackage{orcidlink}
\usepackage{ulem}
\usepackage{multirow}

\usepackage{physics}
 
\setstcolor{red}

\newcommand{\beq}{\begin{equation}}
\newcommand{\eeq}{\end{equation}}
\newcommand{\bea}{\begin{eqnarray}}
\newcommand{\eea}{\end{eqnarray}}
\newcommand{\non}{\nonumber}
\usepackage{geometry}
\begin{document}

\title{Spin-Induced Quadrupolar Effects on the Circular Orbital Dynamics of Extended Bodies around a Kerr--Bertotti--Robinson Black Hole}

\author{Aiman Azhar}
\email{aimanazhar636@gmail.com }
\affiliation{Department of Physics, Zhejiang Normal University, Jinhua 321004, China}

\author{Shubham Kala}
\email{shubhamkala871@gmail.com}
\affiliation{Centre for Space Research, North-West University, Potchefstroom 2520,
South Africa}

\author{X. Gao}
\email{gaoxl@zjnu.edu.cn}
\affiliation{Department of Physics, Zhejiang Normal University, Jinhua 321004, China}

\author{G. Mustafa}
\email{gmustafa3828@gmail.com }
\affiliation{Department of Physics, Zhejiang Normal University,
Jinhua 321004, China}

%\date{\today}

\begin{abstract}
We study the circular equatorial motion of spinning extended bodies with a spin-induced quadrupole moment in the Kerr--Bertotti--Robinson spacetime, an exact solution describing a rotating black hole immersed in a uniform electromagnetic field. The analysis employs the Mathisson--Papapetrou--Dixon framework in the pole-dipole-quadrupole approximation with the Mathisson--Pirani spin condition. We derive a quartic equation for the orbital frequency and closed-form expressions for the conserved energy and axial angular momentum, without expanding in the spin of the body. The results reduce to the known Kerr expressions when the external field vanishes, and reproduce the exact geodesic innermost stable circular orbit when the body is non-spinning. The turning points of the energy and angular momentum, evaluated at fixed kinematical mass, coincide in the pole-dipole approximation but separate once the quadrupole is included, as in the Kerr case. We therefore use the turning point of the angular momentum to define the innermost stable circular orbit, and compare its radius with the consistently truncated fourth-order spin expansion. The two agree to about one part in a hundred for small and moderate spins. The discrepancy in the orbital radius at the largest spin, used to test convergence rather than to represent realistic bodies, grows to roughly one fifth for aligned spins, almost independently of the field, whereas for anti-aligned spins it increases with field strength and reaches one quarter in the most extreme case. These results show how spin, internal structure, and an external field jointly shape strong-field dynamics near the onset of orbital instability. They delimit the reliability of spin-expanded descriptions and provide an analytic benchmark for modelling compact-object inspirals around magnetised black holes.
\end{abstract}

 \maketitle
\setcounter{tocdepth}{2}
%\tableofcontents

%%%%%%%%%%%%%%%%%%%%%%%%%%%%%%%%%%%%%%%%%%%%%%%%%%%%%%%%%%%%%%%%%%%%%%%%%%%
\section{Introduction} \label{sec:Intro}
%%%%%%%%%%%%%%%%%%%%%%%%%%%%%%%%%%%%%%%%%%%%%%%%%%%%%%%%%%%%%%%%%%%%%%%%%%%

The Kerr--Bertotti--Robinson (KBR) spacetime  describes a rotating black hole immersed in an asymptotically uniform magnetic or electric field aligned with the axis of rotation~\cite{Podolsky:2025tle, Bertotti:1959pf, Robinson:1959ev}. The solution has three parameters: the mass parameter $M$, the rotation parameter $a$, and the external magnetic-field parameter $B$. When the magnetic field is switched off ($B\to0$), the KBR metric reduces to the Kerr metric~\cite{Podolsky:2025tle}. Black holes are often surrounded by magnetic fields in astrophysical environments, and these fields are important for understanding energetic phenomena near them. Here, $M$ denotes the mass parameter of the KBR metric; it does not represent the physical mass, as the spacetime is not asymptotically flat. The values $\hat B=0.05$--$0.15$ considered below correspond to fields far stronger than typical astrophysical ones and should be regarded as a strong-field test of the solution. Exact solutions describing black holes in external magnetic fields include the Schwarzschild--Melvin, Kerr--Melvin, and Kerr--Newman--Melvin spacetimes. These geometries can be interpreted as black holes immersed in the magnetic field of the Melvin universe. The Melvin universe~\cite{Melvin:1963qx} is not asymptotically uniform, and the limitations of Melvin-type solutions as global models motivate the search for alternative exact black hole spacetimes in an external electromagnetic field~\cite{Podolsky:2025tle}. In their investigation of geodesics and black hole shadows in the KBR spacetime, Wang et al.\ showed that null geodesics are separable and can be treated analytically,
whereas timelike geodesics are generally nonseparable~\cite{Wang:2025vsx}. For an uncharged test particle, the innermost stable circular orbit (ISCO) radii for both prograde and retrograde orbits can be expressed in terms of the outer and inner horizon radii, $r_+$ and $r_-$~\cite{Wang:2025bjf}. Circular orbits, quasi-periodic oscillations, and the ringdown of test particles around KBR black holes have also been considered in Ref.~\cite{Mustafa:2026gly}. The motion of spinning test particles in the KBR spacetime has also been studied within the Mathisson--Papapetrou--Dixon  (MPD) framework under the Tulczyjew --Dixon (TD) spin supplementary condition (SSC) and without a quadrupole, showing that the magnetic field modifies the effective potential and orbital stability and that, for prograde orbits at a fixed radius, a stronger field requires a larger orbital angular momentum~\cite{Zhang:2025ole}.
The MPD framework has been used to study the motion of extended test bodies in the Kerr spacetime in the pole--dipole--quadrupole approximation. Under the Mathisson--Pirani (MP) SSC, the momentum--velocity relation for the pole--dipole--quadrupole body was derived, and the orbital frequency was obtained analytically~\cite{Timogiannis:2023pop}. Reference~\cite{Shahzadi:2025ebj} extended the analysis to the TD SSC and compared it with the MP SSC; there, the orbital frequencies of prograde and retrograde orbits were expanded in powers of the spin, and the shifts of the centroid position and of the spin between the two SSCs were taken into account. In the present work, we use only the MP SSC. Quadrupolar effects on the motion of extended bodies in Kerr and Schwarzschild spacetimes have also been studied, including spin-induced and more general quadrupole models, with consequences for quasi-circular motion, effective potentials, ISCO properties, orbital frequencies, and spin evolution~\cite{Bini:2015zya, Bini:2013uwa, Steinhoff:2012rw, Bini:2013rrx}. Other studies have also examined how spin-induced quadrupole moments influence the orbital dynamics of compact bodies~\cite{Rahman:2021eay, Li:2021fyp}.
Hamiltonian formulations have also been developed for extended spinning bodies, including descriptions up to quadratic order in spin and treatments of the relation between SSC changes, shifts of the representative worldline, and transformations of the multipole moments~\cite{Vines:2016unv}. Spin and internal structure influence extreme-mass-ratio inspirals (EMRIs) and other black hole processes, including gravitational-wave observations, geodesic motion, stable circular orbits, and energy-extraction mechanisms~\cite{Rahman:2021eay, Mukherjee:2019keh, Zhang:2022tlk, Sang:2023iyy}. Spin-curvature coupling provides an important correction to the dynamics of rapidly rotating compact objects and the gravitational-wave phase of EMRIs~\cite{Skoupy:2021asz, Piovano:2021iwv,Martin:2023:EPJC:,Shahzadi:2026PhRvD:,Shahzadi:2023PhRvD}.

Alternative Lagrangian and Hamiltonian formulations have also been developed for spinning-body dynamics. Barausse et al.\ constructed a Hamiltonian description at linear order in spin~\cite{Barausse:2009aa}, while Bailey and Israel derived the equations of motion from an effective Lagrangian~\cite{Bailey:1975fe}. Hamiltonian treatments including quadratic spin effects and spin-induced quadrupoles have also been developed~\cite{Vines:2016unv, Ramond:2024ozy}. Comparisons between different SSCs for circular equatorial motion have been carried out in the Schwarzschild and later in the Kerr spacetime, including orbital-frequency expansions, centroid shifts, and the ISCO~\cite{Timogiannis:2021ung, Timogiannis:2022bks}. These studies provide a useful basis for examining SSC dependence in the KBR spacetime.
The influence of the secondary body's spin has also been investigated in gravitational-wave calculations for eccentric equatorial and generic Kerr orbits, including its effects on energy and angular-momentum fluxes and on the resulting waveforms~\cite{Skoupy:2021asz, Piovano:2024yks}. In the Kerr spinning-body problem, the Carter constant can be generalized to include spin effects, with conservation retained through quadratic order in the test-body spin~\cite{Compere:2023alp}. More generally, the internal dynamics of extended bodies can lead to different trajectories~\cite{Harte:2020ols}. Beyond circular-orbit studies, numerical and Hamiltonian analyses have examined integrability, resonances, and chaotic motion in black hole spacetimes, together with their possible gravitational-wave signatures~\cite{Lukes-Gerakopoulos:2014dma, Kunst:2015tla, Zelenka:2019nyp,Singh:2026rbz,Azhar:2026vpk,Kala:2026zuf,Kala:2026big,Kala:2026ino,Kala:2026etg}.
For spinning test bodies in Kerr spacetime, a suitable representative worldline can recover separability to linear order in spin by exploiting the background's hidden symmetry~\cite{Skoupy:2024uan}.
A canonical description of linear-in-spin compact-body motion in Schwarzschild spacetime has also been developed, providing gauge-invariant Hamiltonian frequencies and action-angle coordinates~\cite{Ramond:2024sfp}. The physical interpretation of different SSCs has also been studied in detail, particularly regarding the momentum--velocity relation, the choice of representative centroid, the MP SSC, and different parametrizations of the MPD equations~\cite{CostaNatario2015, Costa:2017kdr, Lukes-Gerakopoulos:2017cru}. For spinning test particles near Kerr black holes, closed-form expressions for the gauge-invariant actions and frequencies were obtained. These results allow the actions of the two systems to be matched, providing a gauge-invariant connection between the two limits~\cite{Witzany:2018ahb}. Circular motion has also been compared under the Tulczyjew, Pirani, and Ohashi--Kyrian--Semerak SSCs. Their predictions agree in the low-frequency regime, but differences become visible closer to the ISCO~\cite{LukesGerakopoulosEtAl2017}. The measurability of the secondary spin has also been examined, showing that it cannot be determined with sufficient precision; moreover, including the secondary spin in the waveform model can reduce the accuracy of other parameter measurements by orders of magnitude because of correlations~\cite{Piovano:2021iwv}. The optical properties of the KBR black hole have also been studied, with the external magnetic field affecting characteristic image scales such as the shadow and Einstein ring~\cite{Zeng:2025tji}. Furthermore, the gravitational deflection of light in this spacetime has been investigated using the material medium approach, providing an optical description of photon propagation in the effective refractive medium~\cite{Roy:2026poj}. For non spinning particles, the external magnetic field shifts the ISCO to larger radii while the ISCO orbital frequency is blue-shifted relative to the Kerr case; retrograde orbits are more sensitive to the field than prograde ones, and the resulting inspiral waveforms show a significant magnetic-field-induced dephasing~\cite{Li:2025rtf}.
In this work, we study extended bodies with a spin-induced quadrupole in the KBR spacetime, using the framework developed for the Kerr spacetime in~\cite{Timogiannis:2023pop, Shahzadi:2025ebj}. We use the MP SSC and the non-helical representative worldline, and derive the equations for circular equatorial orbits. From these, we obtain the momentum and orbital frequency, without expanding in the body's spin. In the limit $B\to0$, the quartic equation for the orbital frequency reduces to that of Ref.~\cite{Timogiannis:2023pop}, and the $\hat B=0$ turning points reproduce those of Ref.~\cite{Shahzadi:2025ebj}. We study how the external magnetic field shifts the energy and angular-momentum minima, and how well the fourth-order spin expansion reproduces the full results. Compared with the Kerr analysis, the KBR background introduces two distinct features. First, because the background is not vacuum, the quadrupole force and torque constructed from the full Riemann tensor include Ricci tensor terms, to which the trace of the spin-induced quadrupole contributes. Reference~\cite{Hu:2026slp} derived the conserved mass, angular momentum, and electric charge of the KBR BH. The conserved mass depends nontrivially on the magnetic field and, in general, differs from the parameter $M$. Reference~\cite{Hu:2026abi} subsequently derived the mass from integrability conditions alone, without invoking thermodynamic arguments. We denote the mass parameter of the KBR black hole by $M$; it coincides with the Kerr mass for $B=0$, and all comparisons at different $\hat B$ are made at fixed $M$. For the extended test body, we distinguish, following Refs.~\cite{CostaNatario2015,Costa:2017kdr}, the dynamical mass
$\mu=\sqrt{-p^{\alpha}p_{\alpha}}$
from the kinematical mass
$m=-u^{\alpha}p_{\alpha}.$
This paper is organized as follows. In Sec.~\ref{sec:MPD}, we review the MPD equations up to quadrupole order and the conserved quantities. Section~\ref{sec:MP} introduces the MP SSC and the non-helical representative worldline. In Sec.~\ref{sec:SBKerr}, we introduce the KBR spacetime and obtain the equations of equatorial circular orbits in the MP SSC, the quartic equation for the orbital frequency, and its expansion in the spin. In Sec.~\ref{sec:ISCO_MP}, we find the ISCO from the turning points of the conserved energy $E$ and angular momentum $J_z$. In Sec.~\ref{sec:ISCOsMP-TD}, we study how the $J_z$-based ISCO radius depends on the spin of the test body and on the magnetic field. In Sec.~\ref{sec:relerr}, we compare the full MP results with the expansion truncated at fourth order in the spin. Section~\ref{sec:Conc} contains our conclusions. The lengthy expressions are collected in Appendices~\ref{app:lengthy}--\ref{app:Omega1} are in the Supplemental Material. Throughout this paper, we use geometric units, $c=G=1$, and the metric signature $(-,+,+,+)$.
Greek indices take the values $0,1,2,3$.

%%%%%%%%%%%%%%%%%%%%%%%%%%%%%%%%%%%%%%%%%%%%%%%%%%%%%%%%%%%%%%%%%%%%%%%%%%%
\section{Mathisson--Papapetrou--Dixon equations} \label{sec:MPD}
%%%%%%%%%%%%%%%%%%%%%%%%%%%%%%%%%%%%%%%%%%%%%%%%%%%%%%%%%%%%%%%%%%%%%%%%%%%

The motion of an extended body in a curved background follows from the conservation of its energy-momentum tensor, $\nabla_{\mu}T^{\mu\nu}=0$, which determines the evolution of its spin, momentum, and higher multipoles. The body is characterized by multipole moments defined as integrals of $T^{\mu\nu}$: its monopole mass is contained in the four-momentum $p^{\alpha}$, its rotation is described by the antisymmetric spin tensor $S^{\alpha\beta}$, and its deformation by the quadrupole tensor $J^{\alpha\beta\gamma\delta}$. In practice, the multipole expansion is truncated at some order; here, we keep terms up to the quadrupole and set all higher multipoles to zero. We assume that the body is a test body moving in the fixed KBR background without modifying it, and we neglect radiation reaction. We further assume that the body is electrically neutral and unmagnetized, so that the magnetic field affects its motion only through the spacetime geometry. In this approximation, the MPD equations read~\cite{Mathisson:1937:Acta:,Prap:1951:proRSPSA:,Dixon:1970:RSPSA:,Dixon:1974:RSPTA:,Steinhoff:2012rw}
\begin{align}
u^{\alpha}
&= \frac{dx^{\alpha}}{d\tau},
\label{eq:spin1}
\\
\frac{D p^{\alpha}}{d\tau}
&=
-\frac{1}{2}R^{\alpha}{}_{\mu\nu\rho}\,u^{\mu}S^{\nu\rho}
-\frac{1}{6}J^{\mu\nu\rho\sigma}\nabla^{\alpha}R_{\mu\nu\rho\sigma},
\label{eq:spin2}
\\
\frac{D S^{\alpha\beta}}{d\tau}
&=
2p^{[\alpha}u^{\beta]}+\frac{4}{3}J^{\mu\nu\rho[\alpha}R^{\beta]}{}_{\rho\mu\nu}.
\label{eq:spin3}
\end{align}
Here, \(D/d\tau\) denotes the covariant derivative along the representative worldline, parametrized by proper time \(\tau\), so that $u^{\alpha}u_{\alpha}=-1$. The four-momentum and four-velocity of the body are denoted by \(p^\alpha\) and \(u^\alpha\), respectively. For a spinning extended body, the momentum and velocity are generally not parallel, and their relation is fixed by the SSC discussed below. The background curvature enters through the Riemann tensor \(R^\alpha{}_{\mu\nu\rho}\). The two terms on the right-hand side of the momentum equation represent the coupling between spin and curvature and the coupling between the quadrupole and the curvature gradient, respectively. In the spin-evolution equation, the square brackets denote antisymmetrization; the last term is the torque that the curvature exerts on the quadrupole.
In particular,
\[2p^{[\alpha}u^{\beta]}=p^{\alpha}u^{\beta}-p^{\beta}u^{\alpha}.\]
The quadrupole tensor \(J^{\alpha\beta\gamma\delta}\)
 has the same algebraic symmetries as the Riemann tensor~\cite{Steinhoff:2012rw},
 \[J^{\alpha\beta\gamma\delta}=J^{[\alpha\beta][\gamma\delta]}=J^{\gamma\delta\alpha\beta},\]
together with the cyclic identity
\[J^{[\alpha\beta\gamma]\delta}=0,\]
or, equivalently,
\[J^{\alpha\beta\gamma\delta}+J^{\beta\gamma\alpha\delta}+J^{\gamma\alpha\beta\delta}=0.\]
 The first relation states that $J^{\alpha\beta\gamma\delta}$ is antisymmetric within each pair of indices and symmetric under the exchange of the two pairs. For $J^{\alpha\beta\gamma\delta}=0$, 
 Eqs.~\eqref{eq:spin2} and \eqref{eq:spin3} reduce to the pole--dipole MPD equations.

The momentum equation thus has two finite-size terms: the spin--curvature coupling, linear in \(S^{\alpha\beta}\), and the quadrupole--curvature-gradient coupling, linear in $J^{\alpha\beta\gamma\delta}$.
The MPD equations do not form a closed system: they do not determine the relation between $u^{\alpha}$ and $p^{\alpha}$, reflecting the freedom to choose the reference worldline about which the multipoles are defined. For an extended relativistic body, the center of mass depends on the observer, so different centroid choices yield different descriptions of the same motion. Fixing the worldline requires an additional condition, the SSC~\cite{CostaNatario2015}, which is expressed as~\cite{Costa:2017kdr, Lukes-Gerakopoulos:2017cru}
\beq
n^\alpha S_{\alpha \beta} = 0.
\eeq
Here, the reference vector $n^{\alpha}$ specifies the observer frame in which the centroid and spin are defined. It is timelike and future-directed, normalized as $n^\alpha n_\alpha = -1$, and different choices of $n^{\alpha}$ give different SSCs. The spin vector is defined as \cite{Hackmann:2014tga,Harms2016PhRvD,Skoupy:2025nie}
\beq\label{eq:spin-vector}
S_\alpha = -\frac{1}{2}\eta_{\alpha\beta\mu\nu} n^{\beta} S^{\mu\nu},
\eeq
and the inverse relation of Eq.~\eqref{eq:spin-vector} is given by
\beq
 S^{\alpha\beta} = -\eta^{\alpha\beta\gamma\delta} S_{\gamma} n_{\delta},\label{eq:spin-tensor}
\eeq
where $\epsilon_{\alpha\beta\mu\nu}$ is the Levi-Civita symbol with $\epsilon_{0123}=+1$, $g=\det g_{\mu\nu}$, and $\eta_{\alpha\beta\mu\nu} = \sqrt{-g} ~ \epsilon_{\alpha\beta\mu\nu}$ is the Levi-Civita tensor, so that $\eta^{0123}=-1/\sqrt{-g}$. Using these duality relations, one obtains~\cite{CostaNatario2015,Costa:2017kdr}
\beq\label{eq:spinTen2SpinV}
S^{\alpha \beta} S_{\beta \mu} = S^\alpha S_\mu - S^2 h^{\alpha}_{\mu},
\eeq
where $S$ is the spin's magnitude and $h^{\alpha}_{\mu} = \delta^{\alpha}_{\mu} + n^{\alpha} n_{\mu}$ is the spatial projector orthogonal to $n^{\alpha}$. The antisymmetric spin tensor and the spin four-vector can both be used to define the invariant magnitude of the spin as~\cite{Suz-Mae:1998:PhRvD:, Hartl:2002ig}
\beq\label{eq:spin_magnitude}
S^2 = S^\alpha S_\alpha = \frac{1}{2} S^{\alpha\beta} S_{\alpha\beta}.
\eeq
At quadrupole order, the internal structure of the body can be decomposed with respect to the reference vector $n^{\alpha}$ as~\cite{Harte:2020ols}
\beq
J^{\mu \nu \rho \sigma} = \tau^{\mu \nu \rho \sigma} - 3 n^{[\mu} Q^{\nu][\rho} n^{\sigma ]} - n^{[\mu} \Pi^{\nu] \rho \sigma} - n^{[\rho} \Pi^{\sigma] \mu \nu}.
\label{eq:Jquadrupole}
\eeq
Here, $\tau^{\mu \nu \rho \sigma}$, $Q^{\alpha \beta}$, and $\Pi^{\alpha \beta \gamma}$ are the stress, mass, and flow quadrupoles, respectively~\cite{Ehlers:1977gyn}. In the present work, we set $\tau^{\mu\nu\rho\sigma}=\Pi^{\alpha\beta\gamma}=0$ and keep only a spin-induced mass quadrupole~\cite{Bini:2015zya,Han-Cheng:2017GReGr:}
\beq \label{eq:SpinQuad}
Q^{\alpha \beta} = k\, S^{\alpha}{}_{\gamma} S^{\beta \gamma}. 
\eeq
Since the KBR spacetime is not a vacuum solution ($R_{\mu\nu}=8\pi T^{\rm EM}_{\mu\nu}\neq0$), the trace of the quadrupole~\eqref{eq:SpinQuad}, $Q^{\alpha}{}_{\alpha}=2kS^2$, couples to the Ricci tensor in Eqs.~\eqref{eq:spin2} and \eqref{eq:spin3}. This coupling is absent in the Kerr spacetime and is therefore not determined by matching to a Kerr black hole ($\hat k=1$). Equation~\eqref{eq:SpinQuad} is adopted as stated; imposing a trace-free $Q^{\alpha\beta}$ would not affect the Kerr results but could alter the large-field, large-spin regime, particularly for $\hat k=6$.
In Eq.~\eqref{eq:SpinQuad}, $k$ is the polarizability constant that characterizes the extended body's internal structure; its value is determined by the object's equation of state. With the sign conventions of Eqs.~\eqref{eq:Jquadrupole} and \eqref{eq:SpinQuad}, $\hat k=1$ corresponds to a secondary with the quadrupole of a Kerr black hole of the same mass and spin, $Q=-S^2/m$~\cite{Steinhoff:2012rw, Timogiannis:2023pop}. For neutron stars, $\hat{k}$ is of order a few and depends on stellar mass and the equation of state~\cite{William-Poisson:1999:ApJ:, Urbanec-etal:2013MNRAS:}; the value $\hat{k} = 6$ used below is representative of neutron-star-like bodies, as in Ref.~\cite{Shahzadi:2025ebj}.
A spacetime symmetry encoded by a Killing vector \(\xi^\alpha\) leads to a conserved quantity for the pole--dipole--quadrupole motion given by~\cite{Ehlers:1977gyn}
\begin{equation}
\mathcal{C}_{\xi}=p^{\alpha}\xi_{\alpha}
-\frac{1}{2}S^{\alpha\beta}\nabla_{\beta}\xi_{\alpha}.
\end{equation}
This quantity is conserved whenever \(\xi^\alpha\) satisfies the Killing equation,
\(\nabla_{(\beta}\xi_{\alpha)}=0\).
The conservation law also holds when higher-multipole contributions are included and is not limited to the pole--dipole--quadrupole truncation. However, other constants of motion may depend on the specific SSC. Contracting the spin-evolution equation~\eqref{eq:spin3} with \(S_{\alpha\beta}\) and using Eq.~\eqref{eq:spin_magnitude} gives~\cite{Steinhoff:2012rw}
\beq\label{eq:spin-evolution}
S \dot{S} = S_{\alpha\beta}\, p^{\alpha} u^{\beta} + \frac{2}{3} S_{\alpha \beta} J^{\mu \nu \rho \alpha} R^{\beta}{}_{\rho \mu \nu}.
\eeq
The evolution of the dynamical mass \(\mu\), defined by $\mu^2=-p^\nu p_\nu$, follows from $\mu\dot\mu=-p_\alpha\dot p^\alpha$; contracting Eq.~\eqref{eq:spin3} with $\dot{p}_{\alpha} p_{\beta}$ and Eq.~\eqref{eq:spin2} with \(u_{\alpha}\) gives~\cite{Timogiannis:2023pop}
\bea\non \label{eq:DynMassEvol}
\dot{\mu} &=&  \frac{\mu}{6m}  J^{\alpha \beta \gamma \eta} \, \dot{R}_{\alpha \beta \gamma \eta}- \frac{4}{3 \mu m} J^{\mu\nu\rho[\alpha} R^{\beta]}{}_{\rho\mu\nu}  \, \dot{p}_{\alpha} p_{\beta} \\\ &+& \frac{1}{\mu m} \dot{S}^{\alpha \beta}\, \dot{p}_{\alpha} p_{\beta}. 
\eea
 For the kinematical mass $m=-u^\alpha p_\alpha$, contracting Eq.~\eqref{eq:spin3} with $\dot{u}_{\alpha} u_{\beta}$ and Eq.~\eqref{eq:spin2} with \(u_{\alpha}\) gives~\cite{Steinhoff:2012rw}
\bea\non \label{eq:KinMassEvol}
\dot{m} &=&  \frac{1}{6}  J^{\alpha \beta \gamma \eta} \, \dot{R}_{\alpha \beta \gamma \eta}-\frac{4}{3} J^{\mu\nu\rho[\alpha} R^{\beta]}{}_{\rho\mu\nu}  \, \dot{u}_{\alpha} u_{\beta} \\\ &+& \dot{S}^{\alpha \beta}\, \dot{u}_{\alpha} u_{\beta}. 
\eea

%%%%%%%%%%%%%%%%%%%%%%%%%%%%%%%%%%%%%%%%%%%%%%%%%%%%%%%%%%%%%%%%%%%%%%%%%%%

\subsection{Mathisson--Pirani Spin Supplementary Condition} \label{sec:MP}
%%%%%%%%%%%%%%%%%%%%%%%%%%%%%%%%%%%%%%%%%%%%%%%%%%%%%%%%%%%%%%%%%%%%%%%%%%%

The MP SSC is defined by taking the timelike reference vector \(n^\alpha\)
 to coincide with the four-velocity, $n^{\alpha}=u^{\alpha}$,
so that the supplementary condition becomes
\beq \label{eq:MPSSC}
u^\alpha S_{\alpha \beta}=0.
\eeq
The MP SSC does not determine a unique representative worldline \cite{Costa:2017kdr}. For a given spinning body, one can therefore select different centroids that satisfy the MP condition, leading to helical and non-helical trajectories. The helical solutions reflect this freedom in the choice of the representative centroid rather than distinct physical motions of the body~\cite{Costa2012Helical, Costa:2017kdr}. For the circular-orbit analysis below, we choose the non-helical representative worldline that satisfies the MP SSC. The orbital quantities calculated below, including energy, angular momentum, and orbital frequency, refer to this representative worldline.

Under the MP SSC, the evolution of the kinematical mass~\eqref{eq:KinMassEvol} simplifies to
\beq\label{eq:MP-mass-Evolution}
\dot{m} =  \frac{1}{6}  J^{\alpha \beta \gamma \eta} \, \dot{R}_{\alpha \beta \gamma \eta}- \frac{4}{3} J^{\mu\nu\rho[\alpha} R^{\beta]}{}_{\rho\mu\nu}  \, \dot{u}_{\alpha} u_{\beta} .
\eeq
At quadrupole order, the kinematical mass $m$ is generally no longer conserved; in the pole--dipole case, it is conserved under the MP SSC, as Eq.~\eqref{eq:MP-mass-Evolution} shows. Along a single circular orbit, $\dot m=0$, so $m$ is constant on each orbit. However, its value need not be the same across different members of the circular-orbit sequence. Hence, $m$ is in general not the same when comparing circular solutions at different radii. Using Eq.~\eqref{eq:MPSSC} together with the mass-quadrupole sector of Eq.~\eqref{eq:Jquadrupole}, Eq.~\eqref{eq:spin-evolution} reduces to
\beq\label{eq:spin_MP1}
S \dot{S} = S^{\alpha\beta} R_{\alpha\gamma\delta\epsilon} u^\gamma u^\epsilon Q^{\delta}{}_{\beta} = X_{\alpha\delta} Y^{\alpha\delta},
\eeq
where \(X_{\alpha\delta}=R_{\alpha\gamma\delta\epsilon}u^\gamma u^\epsilon\) is symmetric in its two indices. We also introduce \(Y^{\alpha\delta}=S^{\alpha\beta}Q^\delta{}_\beta\). For the spin-induced quadrupole of Eq.~\eqref{eq:SpinQuad}, \(Y^{\alpha\delta}\) is antisymmetric. Therefore, the contraction of \(X_{\alpha\delta}\) with \(Y^{\alpha\delta}\) vanishes, and Eq.~\eqref{eq:spin_MP1} reduces to
\beq\label{eq:spin-conservation}
\dot{S}=0.
\eeq
Hence, the spin magnitude \(S\) remains constant for the spin-induced quadrupole considered here under the MP SSC.

%%%%%%%%%%%%%%%%%%%%%%%%%%%%%%%%%%%%%%%%%%%%%%%%%%%%%%%%%%%%%%%%%%%%%%%%%%%
\section{Dynamics of Spinning Bodies in the KBR Spacetime} \label{sec:SBKerr}
%%%%%%%%%%%%%%%%%%%%%%%%%%%%%%%%%%%%%%%%%%%%%%%%%%%%%%%%%%%%%%%%%%%%%%%%%%%

We consider the motion of extended test bodies around a KBR black hole with mass parameter $M$ and external magnetic-field parameter \(B\). All curvature tensors that appear in the MPD equations are computed from the metric given below. No Kerr identities are imposed, and the Kerr limit is recovered as $B\to0$~\cite{Podolsky:2025tle}. The black hole in Ref.~\cite{Podolsky:2025tle} has been shown to carry a special charge, and a genuinely uncharged Kerr black hole in the Bertotti--Robinson field has also been constructed~\cite{Ovcharenko:2026tos}; throughout this work, we use the original KBR metric of Ref.~\cite{Podolsky:2025tle}. Since the test body is neutral, this charge affects its motion only through the geometry. The line element reads
\begin{equation}
\begin{aligned}
    ds^2 = \frac{1}{\mathcal{W}^2} \Biggl[ &-\frac{Q}{\rho^2}(dt - a \sin^2 \theta d\phi)^2 + \frac{\rho^2}{Q} dr^2 + \frac{\rho^2}{P} d\theta^2 \\
    &+ \frac{P}{\rho^2} \sin^2 \theta \bigl(a dt - (r^2 + a^2) d\phi\bigr)^2 \Biggr]
\end{aligned}
\label{eq:KBR_metric}
\end{equation}
where the metric functions are defined as follows:
\begin{align*}
    \rho^2 = r^2 + a^2 \cos^2 \theta,\qquad  Q = (1 + B^2 r^2) \Delta,
    \\ P =1+B^2\left(M^2\frac{I_2}{I_1^2}-a^2\right)\cos^2\theta,\qquad I_1=1-\frac{1}{2}B^2a^2\\
    \mathcal{W}^2  = (1 + B^2 r^2) - B^2 \Delta \cos^2 \theta,\qquad I_2=1-B^2a^2,
\end{align*}

In Boyer--Lindquist-like coordinates, the nonzero components of the metric tensor $g_{\mu\nu}$ take the form
\begin{align}
    g_{tt} &= \frac{a^2 P \sin^2 \theta - Q}{\mathcal{W}^2 \rho^2},g_{rr} = \frac{\rho^2}{\mathcal{W}^2 Q}, 
    g_{\theta\theta} = \frac{\rho^2}{\mathcal{W}^2 P}, \\
    g_{\phi\phi} &= \frac{\sin^2 \theta \left[ P(r^2+a^2)^2 - a^2 Q \sin^2 \theta \right]}{\mathcal{W}^2\rho^2}, \\
    g_{t\phi} &= \frac{a \sin^2 \theta \left[ Q - P(r^2+a^2) \right]}{\mathcal{W}^2 \rho^2},
\end{align}
where
\beq \label{eq:Delta_KBR}
\Delta=\left(1-B^2M^2\frac{I_2}{I_1^2}\right)r^2-2M\frac{I_2}{I_1}\,r+a^2
\eeq
We mark dimensionless variables with a hat; for example, $\hat{r}=r/M$, $\hat{a}=a/M$, and $\hat {B} = BM$, i.e., $B=\hat {B}/M$. Throughout this paper we use units with $M=1$, so that $a=\hat{a}$ and $B=\hat{B}$, following Refs.~\cite{Timogiannis:2023pop,Shahzadi:2025ebj},
\[\sigma=\frac{S}{mM}, \qquad \hat{k}=mk.\]
The outer horizon of the black hole is located at
\beq
r_+=\frac{I_1\left[MI_2+\sqrt{M^2I_2-\hat{a}^2I_1^2}\right]}{I_1^2-\hat{B}^2M^2I_2}.
\eeq

%%%%%%%%%%%%%%%%%%%%%%%%%%%%%%%%%%%%%%%%%%%%%%%%%%%%%%%%%%%%%%%%%%%%%%%%%%%
\subsection{Equatorial circular orbits}\label{sec:CEOs} 
%%%%%%%%%%%%%%%%%%%%%%%%%%%%%%%%%%%%%%%%%%%%%%%%%%%%%%%%%%%%%%%%%%%%%%%%%%%

We restrict our attention to equatorial motion. Under the MP SSC, the spin vector is taken to be orthogonal to the orbital plane, as is common for spinning-body motion in axisymmetric spacetimes~\cite{Steinhoff:2012rw, Timogiannis:2023pop}
\beq\label{eq:spin-vec}
  S^{\alpha} = S^{\theta} \delta_{\theta}^{\alpha}.
\eeq
Using Eq.~\eqref{eq:spin_magnitude} and Eq.~\eqref{eq:spin-vec}, the spin vector can be expressed in terms of its magnitude $S$ as
\beq\label{eq:polar-comp}
    S_{\theta} = - \sqrt{g_{\theta \theta}} ~ {S},
\eeq
with ${S}>0$ (${S}<0$) corresponding to a spin vector (anti-)aligned with the total angular momentum. For the circular equatorial configuration considered here, we set \(p^r=u^r=0\).
The nonzero components of the spin tensor, obtained from
Eqs.~\eqref{eq:spin-tensor} and \eqref{eq:polar-comp}, take the form
\bea
	S^{tr}=-S\sqrt{-\frac{g_{\theta\theta}}{g}}\,u_\phi=-S^{rt}
\eea
\bea
	S^{r\phi}=-S\sqrt{-\frac{g_{\theta\theta}}{g}}\,u_t=-S^{\phi r}.
\eea
The orbital frequency of a spinning test body on a circular orbit is defined as
\beq\label{eq:def_omega}
\Omega = \frac{u^\phi}{u^t}.
\eeq
For circular equatorial motion, the radial and polar components of the four-velocity vanish ($u^r = u^\theta = 0$). Using the normalization condition of the four-velocity, $u^\alpha u_\alpha = -1$, we obtain
\beq\label{eq:utOmega}
u^t = \frac{1}{\sqrt{- g_{tt} - 2 g_{t \phi} \Omega - g_{\phi \phi } \Omega^2}}.
\eeq
The energy $E$ and the $z$ component of the total angular momentum $J_z$ are conserved as a result of the stationarity and axisymmetry of the KBR spacetime, respectively. Since the spacetime is not asymptotically flat, their values at different $\hat B$ are not directly comparable.

For equatorial circular orbits, these quantities are given by~\cite{Timogiannis:2023pop, Shahzadi:2025ebj}
\bea
\label{eq:energy}
E &=& - p_t + \frac{S}{2}\sqrt{-\frac{g_{\theta \theta}}{g}} \left(g_{t \phi,r} u_t - g_{tt,r} u_{\phi} \right),\\\label{eq:Jz}
J_z &=&  p_\phi + \frac{S}{2}\sqrt{-\frac{g_{\theta \theta}}{g}} \left(g_{t \phi,r} u_\phi - g_{\phi \phi,r} u_{t} \right).\eea
%%%%%%%%%%%%%%%%%%%%%%%%%%%%%%%%%%%%%%%%%%%%%%%%%%%%%%%%%%%%%%%%%%%%%%%%%%%
\subsection{Equatorial circular orbits under Mathisson--Pirani Spin Supplementary Condition}\label{ECO_MP} 
%%%%%%%%%%%%%%%%%%%%%%%%%%%%%%%%%%%%%%%%%%%%%%%%%%%%%%%%%%%%%%%%%%%%%%%%%%%
Building on the circular equatorial configuration presented in
Sec.~\ref{sec:CEOs}, the non-trivial MPD equations under the MP SSC
can be written as
\bea
\mathcal{E}^{\mathrm{KBR}}={}&\mathcal{E}_{p_{1}}+\mathcal{E}_{p_2}+\mathcal{E}_{p_3}+\mathcal{E}_{{p_4}}=0,
\label{eq:MP_circular}
\eea
where 
\begin{eqnarray*}
\mathcal{E}_{p_1}&& = -\tfrac14\,(\hat{a}^2\hat{B}^2-2)^2\,(1+\hat{B}^2r^2)\,r^4\,p^{\phi}\,\mathcal{A}_{p_1},\\
\mathcal{E}_{p_2}&& = -\tfrac14\,(\hat{a}^2\hat{B}^2-2)^2\,(1+\hat{B}^2r^2)\,r^4\,p^{t}\,\mathcal{A}_{p_2},
\\
\mathcal{E}_{p_{3}}
&&=-\frac{1}{4}\left(\hat{a}^{2}\hat{B}^{2}-2\right)
\left(1+\hat{B}^{2}r^{2}\right)^{3/2}
Sr^{2}\,
\mathcal{A}_{p_{3}},
\\
\mathcal{E}_{p_{4}}
&&=\frac{1}{4}kS^{2}\,
\mathcal{A}_{p_4}.
\end{eqnarray*}
The factors \(\mathcal{A}_{p_1}\) and \(\mathcal{A}_{p_2}\) are defined as
\begin{align*}
\mathcal{A}_{p_{1}}={}&\hat{B}^{6}(-2\hat{a}^{4}Mr^{4}u^{\phi}+\hat{a}^{6}r^{3}u^{\phi}+2\hat{a}^{3}Mr^{4}u^{t}-\hat{a}^{5}r^{3}
\nonumber\\
&\times u^{t})+
\hat{B}^{4}(2\hat{a}^{2}Mr^{4}u^{\phi}-4\hat{a}^{4}r^{3}u^{\phi}
-4\hat{a}^{4}Mr^{2}u^{\phi}
\\&-2\hat{a}Mr^{4}u^{t}+3\hat{a}^{3}r^{3}u^{t}+4\hat{a}^{3}Mr^{2}u^{t})+
\hat{B}^{2}(5\hat{a}^{2}r^{3}\\
&\times u^{\phi}+4\hat{a}^{2}Mr^{2}u^{\phi}-2\hat{a}^{4}Mu^{\phi}-2\hat{a}r^{3}u^{t}-4\hat{a}M
\\
& \times r^{2}u^{t}+2\hat{a}^{3}Mu^{t})-2r^{3}u^{\phi}+2\hat{a}^{2}Mu^{\phi}-2\hat{a}Mu^{t}.
\end{align*}
\begin{align*}
\mathcal{A}_{p_{2}}
={}&
\hat{B}^{6}(2\hat{a}^{3}Mr^{4}u^{\phi}-\hat{a}^{5}r^{3}u^{\phi}-2\hat{a}^{2}Mr^{4}u^{t}+\hat{a}^{4}r^{3}u^{t})
\nonumber\\
&+
\hat{B}^{4}(-2\hat{a}Mr^{4}u^{\phi}+3\hat{a}^{3}r^{3}u^{\phi}+4\hat{a}^{3}Mr^{2}u^{\phi}+2
\nonumber\\
&
\times Mr^{4}u^{t}-2\hat{a}^{2}r^{3}u^{t}-4\hat{a}^{2}Mr^{2}u^{t})+\hat{B}^{2}(-2\hat{a}r^{3}
\nonumber\\
&
\times u^{\phi}-4\hat{a}Mr^{2}u^{\phi}+2\hat{a}^{3}Mu^{\phi}+4Mr^{2}u^{t}
-2\hat{a}^{2}\nonumber\\
&\times Mu^{t})-2\hat{a}Mu^{\phi}+2Mu^{t}.
\end{align*}
The remaining functions $\mathcal{A}_{p_3}$ and $\mathcal{A}_{p_4} =\mathcal{A}_{p_{4a}}+\mathcal{A}_{p_{4b}}+\mathcal{A}_{p_{4c}}$,
which are lengthy, are given explicitly in
Appendix~\ref{app:lengthy}.
The second non-trivial MPD equation reads
\begin{align}
\mathcal{G}\equiv{}&\frac14\Big[\,b_3^2\,b_1\,r^5\,u^t p^\phi
+4\hat{B}^4kM^2(\hat{a}^2\hat{B}^2-1)\,S^2 r^5\,\nonumber\\
& \times b_1 b_2 b_6+2MS\,b_4\,b_2\,b_5-b_3^2\,r^5\big(S\,b_6^2-k\hat{B}^2S^2\nonumber\\
& \times b_1 u^t b_6+b_1 u^\phi p^t\big)\Big]=0,
\label{eq:MPD2}
\end{align}
where
\begin{align*}
b_1=\sqrt{1+\hat{B}^2r^2}, \qquad b_2=u^t-\hat{a} u^\phi, \qquad b_3=\hat{a}^2\hat{B}^2-2, \nonumber\\
b_4=\hat{a}^4\hat{B}^4-3\hat{a}^2\hat{B}^2+2, \qquad b_6=\hat{a}\hat{B}^2 b_2+u^\phi, \nonumber\\
b_5=r^2[u^t-u^\phi(\hat{a}+3kSb_1(1+\hat{a}^2\hat{B}^2))+3\hat{a}\hat{B}^2kSb_1u^t]\nonumber\\
+\hat{B}^4r^6 b_2+3\hat{a}kSb_1 b_2
+\hat{B}^2r^4[u^t(2-2\hat{a}\hat{B}^2kSb_1)\nonumber\\
+2\hat{a}u^\phi(\hat{a}\hat{B}^2kSb_1-1)-5kSb_1u^\phi].
\end{align*}
In the Kerr limit $B\to0$, Eq.~\eqref{eq:MPD2} becomes equivalent to Eq.~(58) of Ref.~\cite{Shahzadi:2025ebj}.
Using the definition of the kinematical mass,
\(m=-p^\alpha u_\alpha\), together with Eqs.~\eqref{eq:MP_circular} and \eqref{eq:MPD2}, we derive
analytical expressions for the components \(p^t\) and \(p^\phi\):
\begin{align}
p^t_{\rm KBR}&=\frac{\Delta_B^2 m r^5\sqrt{H}\,(c_1+c_2)+r^{-2}S(c_2^t+c_1^t)\mathcal Q}{\Delta_B^2 r^5\sqrt{H}\,(c_1+c_2)^{3/2}}
\label{eq:pt_KBR_compact}
\end{align}
\begin{align*}
\Delta_{B}&=\hat{a}^{2}\hat{B}^{2}-2,
\qquad
H=1+\hat{B}^{2}r^{2},
\\
c_{1}&=\frac{4\hat{B}^{2}(\hat{a}^{2}\hat{B}^{2}-1)M^{2}(\hat{a}\Omega-1)^{2}}{\Delta_{B}^{2}}
\nonumber\\
&-\frac{4(\hat{a}^{2}\hat{B}^{2}-1)M(\hat{a}\Omega-1)^{2}}{\Delta_{B}r},
\nonumber\\
c_{2}&=\frac{1}{H}(\hat{B}^{2}\Omega^{2}\hat{a}^{4}-2\hat{B}^{2}\Omega \hat{a}^{3}+(\hat{B}^{2}(\Omega^{2}r^{2}+1)
\nonumber\\
&-\Omega^{2})\hat{a}^{2}-2\hat{B}^{2}\Omega r^{2}\hat{a}+\hat{B}^{2}r^{2}-\Omega^{2}r^{2}+1),
\end{align*}
\begin{align*}
c_1^t &= \Omega\left[
  \frac{(\hat{a}^2+r^2)^2}{H}-\hat{a}^2\Delta
\right],\\
c_2^t &= \hat{a}\left[
  \Delta-\frac{\hat{a}^2+r^2}{H}
\right],
\end{align*}
where $\Delta$ is the metric function of Eq.~\eqref{eq:Delta_KBR}.
\begin{align}
p_{\rm KBR}^{\phi}
&=\frac{\Delta_{B}^{2}m\Omega r^{5}\sqrt{H}\,(c_{1}+c_{2})-(c_{1}^{\phi}+c_{2}^{\phi})S\,\mathcal{Q}}{\Delta_{B}^{2}r^{5}\sqrt{H}\,(c_{1}+c_{2})^{3/2}}
\label{eq:pphi_KBR_compact}
\end{align}
\begin{align*}
c_{1}^{\phi}&=\frac{4\hat{B}^{2}(\hat{a}^{2}\hat{B}^{2}-1)(\hat{a}\Omega-1)M^{2}}{\Delta_{B}^{2}}-\frac{4(\hat{a}^{2}\hat{B}^{2}-1)(\hat{a}\Omega-1)M}{\Delta_{B}r},
\\
c_{2}^{\phi}&=\frac{\hat{B}^{2}\Omega \hat{a}^{3}-\hat{B}^{2}\hat{a}^{2}+\hat{B}^{2}\Omega r^{2}\hat{a}-\hat{B}^{2}r^{2}-1}{H}.
\end{align*}

The common spin-dependent factor \(\mathcal{Q}\) entering both momentum components is
\begin{align*}
\mathcal{Q} &= \mathcal{Q}_1+\mathcal{Q}_2 ,
\end{align*}
\begin{align*}
\mathcal{Q}_1 &= -4\hat{B}^4(\hat{a}^2\hat{B}^2-1)kM^2(\hat{a}\Omega-1)(-\hat{a}\hat{B}^2+\hat{a}^2\hat{B}^2\Omega\nonumber\\
&-\Omega)\sqrt{H}\,S\,r^5+\Delta_B^2(-\hat{a}\hat{B}^2+\hat{a}^2\hat{B}^2\Omega-\Omega)\,(-\hat{a}\hat{B}^2
\nonumber\\
&+\hat{a}^2\hat{B}^2\Omega+k\hat{B}^2\sqrt{H}\,S-\Omega)\,r^5,
\end{align*}
\begin{align*}
\mathcal{Q}_2 &= -2(\hat{a}^4\hat{B}^4-3\hat{a}^2\hat{B}^2+2)M(\hat{a}\Omega-1)\Big[\hat{B}^4(\hat{a}\Omega-1)r^6 \nonumber\\
& +\hat{B}^2\big(-2\hat{a}^2k\Omega\sqrt{H}\,S\hat{B}^2+5k\Omega\sqrt{H}\,S+2\hat{a}(k\hat{B}^2\sqrt{H}\,S\nonumber\\
& +\Omega)-2\big)r^4+\big(3\hat{a}^2k\Omega\sqrt{H}\,S\hat{B}^2+3k\Omega\sqrt{H}\,S+\hat{a}(\Omega\nonumber\\
&-3\hat{B}^2k\sqrt{H}\,S)-1\big)r^2+3\hat{a}k(\hat{a}\Omega-1)\sqrt{H}\,S\Big].
\end{align*}

After obtaining the $p^t$ and $p^\phi$ expressions, we substitute them into Eq.~\eqref{eq:MP_circular}, which yields a quartic equation for the orbital frequency under the MP SSC,
\beq\label{eq:MP_omega}
\chi_4\, \Omega_{\rm MP}^4 + \chi_3\,\Omega_{\rm MP}^3 + \chi_2\,\Omega_{\rm MP}^2  + \chi_1\,\Omega_{\rm MP} + \chi_0 =0.
\eeq
The coefficients $\chi_4$, $\chi_3$, $\chi_2$, $\chi_1$, and $\chi_0$ depend on $r$, $m$, $M$, $\hat{a}$, $S$, $k$, and $\hat{B}$. The coefficients $\chi_0$ and $\chi_1$ are given in Appendices~\ref{app:chi0} and \ref{app:chi1}; $\chi_2$, $\chi_3$, and $\chi_4$ are given in the Supplemental Material. As a consistency check, we examine the orbital-frequency equation in the Kerr limit, \(\hat{B}\rightarrow0\). There, the KBR geometry reduces exactly to the Kerr spacetime, and the coefficients of the quartic equation reduce to their Kerr counterparts,
\[\chi_i(r, M, \hat{a}, \hat{B}=0,S,k)=\zeta_i(r, M, \hat{a}, S,k),\qquad i=0,1,2,3,4,\]
where the Kerr coefficients \(\zeta_i\) are given in Ref.~\cite{Timogiannis:2023pop}. We have verified this reduction symbolically for all five coefficients of the quartic polynomial, including the geodesic terms, the spin--curvature coupling terms, and the spin-induced quadrupole corrections. Thus, in the absence of an external magnetic field, the KBR orbital frequency equation recovers the Kerr MPD result.
 To obtain the spin corrections to the orbital frequency, we expand the roots of the quartic equation perturbatively in powers of the spin $S$, $\Omega\simeq\Omega_0+\Omega_1S+\Omega_2S^2+\Omega_3S^3+\Omega_4S^4$.
 After substituting the expansion into Eq.~\eqref{eq:MP_omega} and collecting terms of the same power of $S$, we obtain a sequence of equations at successive orders in spin. The zeroth-order term gives the circular-orbit frequency of a non spinning test body in the KBR background, while the higher-order terms describe the corrections due to the spin and the spin-induced quadrupole of the extended body.
The coefficient $\chi_0$ can be written in the compact form
\begin{align}
\chi_0&=\frac{\Delta_B^2 {H}^2}{64}
(m\,\mathcal{P}_0+S\sqrt{H}\,\mathcal{S}_0+kS^2\,\mathcal{N}_0),
\label{eq:chi0KBR}
\end{align}
where
\begin{align*}
\Delta_B=\hat{a}^2\hat{B}^2-2,
\qquad
{H}=1+\hat{B}^2r^2.
\end{align*}
The explicit expressions for $\mathcal{P}_0$, $\mathcal{S}_0$, and
$\mathcal{N}_0$ are given in Appendix~\ref{app:chi0}, and
\begin{align}
\chi_1&=\frac{\Delta_B^2{H}^2}{64}(m\,\mathcal{P}_1+S\sqrt{H}\,\mathcal{S}_1+kS^2\,\mathcal{K}_1).
\label{eq:chi1KBR}
\end{align}
The explicit expressions for $\mathcal{P}_1$, $\mathcal{S}_1$, and
$\mathcal{K}_1$ are given in Appendix~\ref{app:chi1}.
The zeroth-order orbital frequency $\Omega_0$ can be expressed in compact form as

\begin{align}
\Omega_{0,\pm}^{\rm KBR}
&=\frac{\mathcal{F}_0\mp\sqrt{2Mr^{3}(\hat{a}^{4}\hat{B}^{4}-3\hat{a}^{2}\hat{B}^{2}+2)(1+\hat{B}^{2}r^{2})^{2}}}{
\mathcal{D}_0},
\label{eq:Omega0_compact}
\end{align}
where the numerator $\mathcal{F}_0$ and the denominator $\mathcal{D}_0$ are defined as
\begin{align*}
\mathcal{F}_0={}&\hat{a}^{5}\hat{B}^{6}r^{3}-2\hat{a}^{3}\hat{B}^{6}Mr^{4}-4\hat{a}^{3}\hat{B}^{4}Mr^{2}-3\hat{a}^{3}\hat{B}^{4}r^{3}
\nonumber\\
&-2\hat{a}^{3}\hat{B}^{2}M+2\hat{a}\hat{B}^{4}Mr^{4}+4\hat{a}\hat{B}^{2}Mr^{2}+2\hat{a}\hat{B}^{2}r^{3}\nonumber\\
&+2\hat{a}M,
\end{align*}
\begin{align*}
&\mathcal{D}_0=(\hat{a}^2 \hat{B}^2-1)[\hat{a}^4 \hat{B}^4 r^3-2 \hat{a}^2 \hat{B}^4 M r^4-4 \hat{a}^2 \hat{B}^2 M r^2\nonumber\\
&\quad-3 \hat{a}^2 \hat{B}^2 r^3-2 \hat{a}^2 M+2 r^3].
\end{align*}
For notational convenience, we introduce
\begin{align*}
\mathcal{A}&=\hat{a}^{4}\hat{B}^{4}-3\hat{a}^{2}\hat{B}^{2}+2,
\\
\mathcal{R}&=r^3\mathcal{A}-2\hat{a}^{2}M(1+\hat{B}^{2}r^{2})^{2}.
\end{align*}
The coefficient linear in the spin can be written in the compact form
\begin{align}
\Omega_{1,\pm}
={}&\frac{\sqrt{1+\hat{B}^{2}r^{2}}}{2(\hat{a}^{2}\hat{B}^{2}-2)(\hat{a}^{2}\hat{B}^{2}-1)mr\,\mathcal{R}^{2}\mathcal{T}_{\pm}}
\nonumber\\
&\times(\mathcal{P}_{a,\pm}+\sqrt{2}(1+\hat{B}^{2}r^{2})\sqrt{\mathcal{A}Mr^{3}}\,\mathcal{P}_{b,\pm}).
\label{eq:Omega1_compact}
\end{align}
Here, the upper and lower signs label the two circular-orbit
branches, while the branch-dependent functions $\mathcal{T}_\pm$, $\mathcal{P}_{a,\pm}$, and $\mathcal{P}_{b,\pm}$ are given explicitly in Appendix~\ref{app:Omega1}.

The quantity \(\Omega_{0}^{\rm KBR}\) is the zeroth-order orbital
frequency of a circular equatorial orbit in the KBR background. It is
obtained by setting the spin of the extended body to zero in the MPD
construction. Therefore, it contains only the metric effects of \(M\),
\(a\), \(r\), and the KBR parameter \(B\).
The two branches, $\Omega^{\rm KBR}_{0,+}>0$ and
 $\Omega^{\rm KBR}_{0,-}<0$, describe motion in the $+\phi$ and $-\phi$ directions; $\Omega^{\rm KBR}_{0,+}$ is prograde for $\hat a>0$ and retrograde for $\hat a<0$. The higher coefficients
\(\Omega_{1}\), \(\Omega_{2}\), \(\Omega_{3}\), and \(\Omega_{4}\) describe 
the corrections to the zeroth-order orbital frequency due to the body's spin and spin-induced quadrupole.
The lengthy expressions for \(\Omega_{2}\), \(\Omega_{3}\), and \(\Omega_{4}\) are provided in the Supplemental Material.

%%%%%%%%%%%%%%%%%%%%%%%%%%%%%%%%%%%%%%%%%%%%%%%%%%%%%%%%%%%%%%%%%%%%%%%%%%%
\section{Innermost Stable Circular Orbits under the Mathisson–Pirani Spin Supplementary Condition} \label{sec:ISCO_MP} 
%%%%%%%%%%%%%%%%%%%%%%%%%%%%%%%%%%%%%%%%%%%%%%%%%%%%%%%%%%%%%%%%%%%%%%%%%%%

The ISCO is the smallest radius around a compact object, such as a black hole or a neutron star, at which a test particle can remain in a stable circular orbit. The KBR spacetime contains the additional external-field parameter $B$, which changes the background geometry, so the properties of circular orbits can differ from those in the Kerr spacetime. For a non spinning particle in the KBR spacetime, the ISCO radius retains the same functional form as in Kerr when expressed in terms of the outer and inner horizon radii $r_\pm$~\cite{Wang:2025bjf}. For spinning particles under the TD SSC, the MPD equations show that the external magnetic field modifies the structure of the effective potential and thereby the stability of circular motion; for sufficiently strong fields, stable circular orbits may disappear altogether~\cite{Zhang:2025ole}. Here, we determine the corresponding turning points for a pole--dipole--quadrupole body under the MP SSC.

%%%%%%%%%%%%%%%%%%%%%%%%%%%%%%%%%%%%%%%%%%%%%%%%%%%%%%%%%%%%%%%%%%%%%%%%%%%

%%%%%%%%%%%%%%%%%%%%%%%%%%%%%%%%%%%%%%%%%%%%%%%%%%%%%%%%%%%%%%%%%%%%%%%%%%%

To determine the ISCO under the MP SSC, we evaluate the conserved energy $E$ and the $z$ component of the total angular momentum $J_z$ along the circular-orbit sequence.
For the pole--dipole--quadrupole body considered here, $E$ and $J_z$ take the form
\begin{align}
E&=-p_t+\frac{S}{\sqrt{H}}\left[\hat{a}\,\mathcal A(r)\,u_t+\mathcal C(r)\,u_\phi\right],
\label{eq:EMP-KBR}\\
J_z&=p_\phi+\frac{S}{\sqrt{H}}\left[\mathcal D(r)\,u_t+
\hat{a}\,\mathcal A(r)\,u_\phi\right],
\label{eq:JzMP-KBR}
\end{align}
where  
\begin{align*}
H&=1+\hat{B}^2r^2, & \mathcal M_B&=\frac{M I_2}{I_1},\\
\mathcal A(r)&=\frac{\mathcal M_B H^2}{r^3}+\hat{B}^2 I_2, & \mathcal C(r)&=\frac{\mathcal M_B H^2}{r^3}-\hat{a}^2\hat{B}^4,\\
\mathcal D(r)&=\frac{\hat{a}^2\mathcal M_B H^2}{r^3}-I_2^2.
\end{align*}
From Eqs.~\eqref{eq:pt_KBR_compact} and
\eqref{eq:pphi_KBR_compact}, we have already obtained the contravariant time and
azimuthal components of the four-momentum, $p^t$ and $p^\phi$,
together with the corresponding components of the four-velocity,
$u^t$ and $u^\phi$. Since the expressions for $E$ and $J_z$ contain
the covariant components, we relate them through
$p_\alpha=g_{\alpha\beta}p^\beta$ and
$u_\alpha=g_{\alpha\beta}u^\beta$. These relations, together with the definition of the orbital frequency
$\Omega=u^\phi/u^t$ and the normalization condition of the four-velocity,
allow us to express $u^t$ and $u^\phi$ in terms of $r$ and $\Omega$.
The expressions for the covariant time component $p_t$ and azimuthal
component $p_\phi$, obtained previously, are then substituted into the
energy and angular momentum equations. In this way,
$E_{\rm MP}^{\rm KBR}$ and $J_{z,\rm MP}^{\rm KBR}$ can be written as
functions of $r$ and $\Omega$, with $M$, $a$, $B$, $S$, and $k$ specifying
the background and the extended body. The resulting expressions are lengthy, so we give their explicit forms in Appendix~\ref{app:Omega1}, Eqs.~\eqref{eq:app_E}--\eqref{eq:J3_KBR}. The ISCO radius is determined from a sequence of physically admissible circular orbits of varying radius. We fix $M=1$ and $m=1$, and take $\hat a=0.7$, $\sigma=0.7$, $\hat k\in\{1,6\}$ (and $\hat k=0$ for the pole--dipole comparison), and $\hat B\in\{0.05,0.10,0.15\}$. Along each radial sequence, $m$, $S$, $k$, $\hat a$, and $\hat B$ are held fixed. Since $m$ is not conserved between orbits for $\hat k\neq0$ (Sec.~\ref{sec:MP}), $\sigma=S/(mM)$ labels the sequence rather than a spin measured on each orbit. At each radius, the quartic~\eqref{eq:MP_omega} is solved numerically; complex roots are excluded, and only solutions with $\Omega>0$ are kept (corotating for $\hat a>0$, counter-rotating for $\hat a<0$). Timelike motion requires
\begin{equation}
\mathcal{N}\equiv-g_{tt}-2g_{t\phi}\Omega-g_{\phi\phi}\Omega^2>0,
\label{eq:Ncond}
\end{equation}
which ensures a real temporal component \(u^t\) and therefore a physically acceptable trajectory of a massive body.
The selection of the non-helical branch and the determination of the turning points are described in Sec.~\ref{sec:ISCOsE-Jz}.

\subsection{Determination of the Innermost Stable Circular Orbit from Energy and Angular Momentum}
\label{sec:ISCOsE-Jz}
To determine the ISCO under the MP SSC, we consider the circular-orbit sequence of the MP centroid characterized by the energy $E$ and the $z$-component of the total angular momentum $J_z$. For each radius $r$, the orbital frequency $\Omega$ is obtained from the quartic equation~\eqref{eq:MP_omega}. We keep the real roots with $\Omega>0$ that satisfy the timelike condition~\eqref{eq:Ncond}. Since more than one root can pass these tests, the non-helical branch is identified by continuity. Each sequence starts, at a radius inside the region where $\Omega>0$ timelike circular orbits exist, from the KBR geodesic frequency at that radius; because the KBR spacetime is not asymptotically flat, this frequency departs strongly from its Kerr counterpart at large $r$. The spin is then increased in small steps, and the sequence continues inward, choosing at each step the admissible root closest to the previous one. The starting radius has to be within the region where spinning circular orbits are possible. For $\sigma>0$ at $\hat B=0.15$, this domain ends well inside the geodesic one (near $\hat r\approx11$--$19$, compared with $\approx31$--$51$ for geodesics), and the starting radius is reduced accordingly. The root obtained this way reduces continuously to the geodesic frequency as $\sigma\to0$, identifying it as the non-helical MP solution.  Substituting this frequency into Eqs.~\eqref{eq:EMP-KBR} and \eqref{eq:JzMP-KBR} gives $E$ and $J_z$ along the sequence. The corresponding turning-point radii are then determined from
\begin{equation}
\frac{dE}{dr}=0,
\qquad
\frac{dJ_z}{dr}=0.
\end{equation}
Scanning inward, $\hat r_{J_z}$ is taken as the first outermost local minimum of $J_z$ on the branch connected to large radius. At $\hat B=0.15$ and large negative $\sigma$, the circular-orbit sequence is interrupted by a radial gap in which no admissible root exists and a second, inner minimum of $J_z$ lies on the disconnected inner segment (Sec.~\ref{sec:ISCOsMP-TD}). This occurs for $\hat k=6$ with $\hat a=-0.7$ ($\sigma=-0.9,-0.95,-1$) and $\hat a=-0.5$ ($\sigma=-0.95,-1$), and for $\hat k=1$ with $\hat a=-0.7$ and $-0.5$ at $\sigma=-1$. In all these cases, we retain the outermost minimum. 
 We use the condition \(dJ_z/dr=0\) to locate the angular-momentum turning point along the circular-orbit sequence, keeping \(m\), \(S\) and \(k\) fixed. The condition $d^2 J_z/dr^2>0$ confirms that the stationary point is a minimum of the angular momentum, but it does not guarantee radial stability. In the geodesic and pole--dipole cases, the extrema of $E$ and $J_z$ coincide; once the spin-induced quadrupole is included, they need not coincide. We denote by $\hat r_{J_z}$ the radius of the angular-momentum turning point.
For $\hat a=0.7$, $\sigma=0.7$ and $\hat B=0.05$, the energy and angular momentum minima of a body with $\hat k=1$ occur at $\hat r_E\simeq2.83389$ and $\hat r_{J_z}\simeq2.69879$, a separation of $0.13510$, whereas for a pole--dipole body ($\hat k=0$) they coincide within numerical accuracy at 
\(\hat{r}_{E}\simeq\hat{r}_{J_z}\simeq 2.34516\).
In all sequences computed, the separation appears only for $\hat k\neq0$, so it arises from the spin-induced quadrupole rather than by spin--curvature coupling alone. At the geodesic level, the circumferential radius $\sqrt{g_{\phi\phi}}$ of the ISCO, compared at fixed mass parameter $M$, decreases with $\hat B$.
For $\hat k=0$, the minima of $E$ and $J_z$ coincide and mark the marginally stable orbit, consistent with the behavior of pole--dipole bodies in Kerr~\cite{Jefremov2015PhRvD, LukesGerakopoulosEtAl2017}. When $\hat k\neq0$, the kinematical mass $m$ varies between orbits, so the sequence of circular orbits at fixed $m$ does not satisfy $dE=\Omega\,dJ_z$ and the minima of $E$ and $J_z$ differ. Following Ref.~\cite{Shahzadi:2025ebj}, the ISCO is defined by $dJ_z/dr=0$, and $\hat r_{J_z}$ is referred to as the $J_z$-based ISCO radius. A fully self-consistent ISCO for $\hat k\neq0$ would require a conserved mass-like quantity. The radii in Tab.{tab:turning} represent values of the coordinate $r$, which is defined independently in each spacetime; therefore, changes with $\hat B$ should be understood as changes in coordinate radius only.
\begin{table*}[!t]
\caption{Turning-point radii and extremal values of the circular-orbit
sequences shown in Figs.~\ref{fig 1}--\ref{fig:energy_jz_B015} ($\hat a=0.7$, $\sigma=0.7$).
$\hat r_E$ and $\hat r_{J_z}$ follow from $d\hat E/d\hat r=0$ and
$d\hat J_z/d\hat r=0$ at fixed $m$, $S$, and $\hat k$;
$\hat E_{\min}=\hat E(\hat r_E)$ (the conserved Killing energy; since the KBR
spacetime is not asymptotically flat, this quantity does not represent energy
at infinity) and $\hat J_{z,\min}=\hat J_z(\hat r_{J_z})$ (not rescaled);
$\delta\hat r_{J_z}=\hat r_{J_z}(\hat B)-\hat r_{J_z}(0)$ is the shift of the
coordinate radius relative to the Kerr case. The value $\sigma=0.7$ illustrates
the trends; physical secondaries have $\sigma\ll1$. The $\hat B=0$ row for
$\hat k=1$ agrees with Fig.~3 of Ref.~\cite{Shahzadi:2025ebj}.}
\label{tab:turning}
\renewcommand{\arraystretch}{1.25}
\begin{ruledtabular}
\begin{tabular}{cccccccc}
$\hat k$ & $\hat B$ & $\hat r_E$ & $\hat r_{J_z}$ &
$\hat r_E-\hat r_{J_z}$ & $\hat E_{\min}$ & $\hat J_{z,\min}$ &
$\delta\hat r_{J_z}$ \\
\hline
1 & 0    & 2.82679 & 2.68998 & 0.13681 & 0.87161 & 2.77314 & ---          \\
1 & 0.05 & 2.83389 & 2.69879 & 0.13510 & 0.87467 & 2.78700 & $+0.00882$   \\
1 & 0.10 & 2.85326 & 2.72400 & 0.12926 & 0.88462 & 2.83138 & $+0.03402$   \\
1 & 0.15 & 2.88015 & 2.76215 & 0.11800 & 0.90397 & 2.91573 & $+0.07217$   \\
\hline
6 & 0    & 5.00958 & 4.06247 & 0.94711 & 0.93284 & 3.43498 & ---          \\
6 & 0.05 & 4.98132 & 4.07392 & 0.90740 & 0.93954 & 3.46637 & $+0.01145$   \\
6 & 0.10 & 4.87886 & 4.08576 & 0.79310 & 0.96266 & 3.57391 & $+0.02329$   \\
6 & 0.15 & 4.67494 & 4.04154 & 0.63340 & 1.01331 & 3.80543 & $-0.02093$   \\
\end{tabular}
\end{ruledtabular}
\end{table*}

\begin{figure*}                   
    \centering
    \includegraphics[width=170mm,height=75mm]{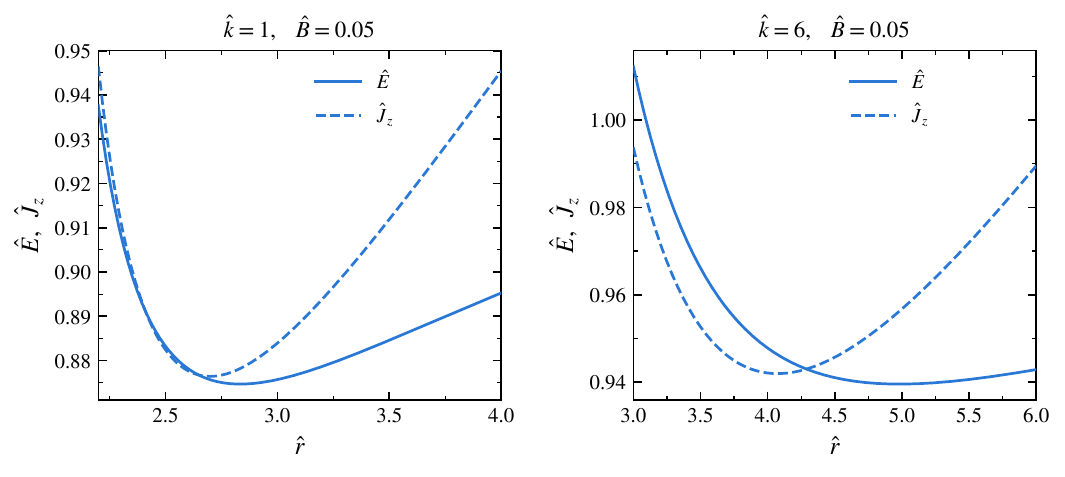}
   \caption{Energy $\hat E$ (solid) and rescaled angular momentum $\hat J_z$ (dashed) along the circular-orbit sequence (MP SSC) for $\hat a=0.7$, $\sigma=0.7$, $\hat B=0.05$. The left panel corresponds to $\hat k=1$, and the right to $\hat k=6$. $\hat J_z$ is divided by 3.18 ($\hat k=1$) and by 3.68 ($\hat k=6$); the radii at the minima are listed in Tab.{tab:turning}.}
\label{fig 1}    
\vspace{2pt}
    \includegraphics[width=170mm,height=75mm]{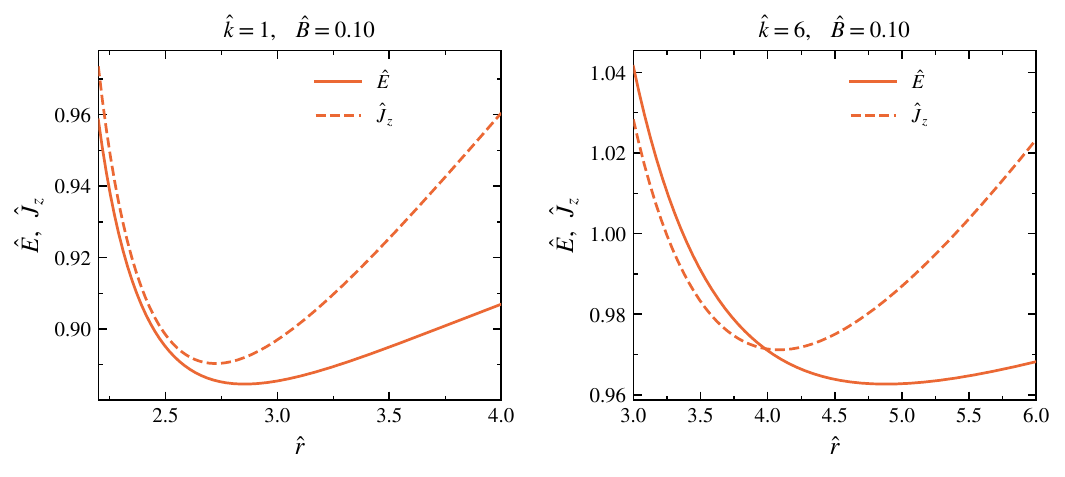}
  \caption{Energy $\hat E$ (solid) and rescaled $\hat J_z$ (dashed; divided by 3.18 and 3.68 as in Fig.~\ref{fig 1}) for $\hat a=0.7$, $\sigma=0.7$, $\hat B=0.10$; left $\hat k=1$, right $\hat k=6$. For $\hat k=6$ the energy minimum moves inward to $\hat r_E=4.879$ and the separation of the two minima drops to 0.793.}
\label{fig 2}
\vspace{2pt}
    \includegraphics[width=170mm,height=75mm]{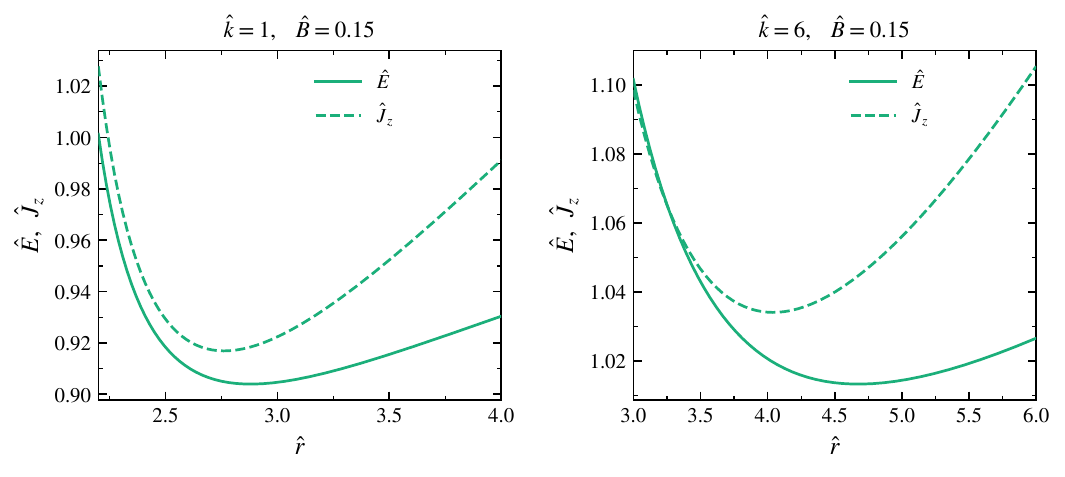}      
    \caption{Energy $\hat E$ (solid) and rescaled $\hat J_z$ (dashed; divided by 3.18 and 3.68) for $\hat a=0.7$, $\sigma=0.7$, $\hat B=0.15$; left $\hat k=1$, right $\hat k=6$. For $\hat k=6$ the separation of the minima falls to 0.633 (0.947 at $\hat B=0$), so the quadrupole term enhances the field dependence.}
 \label{fig:energy_jz_B015}
\end{figure*}
        
\section{Dependence of Innermost Stable Circular Orbits on Spin under the Mathisson–Pirani Spin Supplementary Condition}\label{sec:ISCOsMP-TD}
%%%%%%%%%%%%%%%%%%%%%%%%%%%%%%%%%%%%%%%%%%%%%%%%%%%%%%%%%%%%%%%%%%%%%%%%%%%
We investigate how the dimensionless spin parameter $\sigma$ affects the $J_z$-based ISCO radius. The ISCO is calculated from the condition \( \frac{dJ_z}{dr}=0 \) using the non-helical MP branch discussed above. We compare the perturbative MP result consistently expanded and truncated at fourth order in spin, $\mathcal{O}(\sigma^4)$, with the complete MP result obtained from the full orbital frequency equation together with the untruncated expression for $J_z$. Through this comparison, we can evaluate the range of spin values over which the full MP prediction for the ISCO radius is accurately reproduced by the fourth-order approximation.

\begin{figure*}[p]
    \includegraphics[width=170mm,height=75mm]{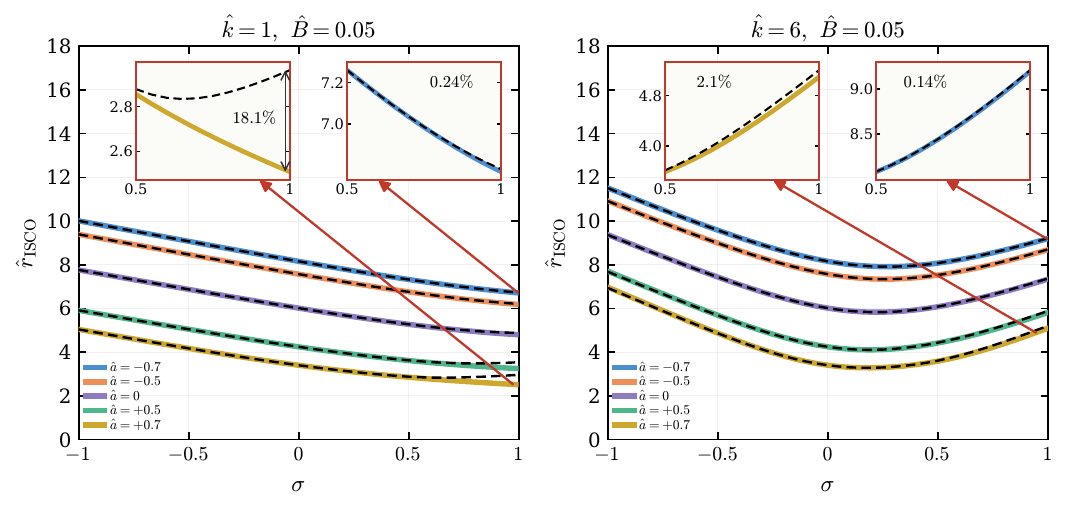}
\caption{ISCO radius $\hat r_{\rm ISCO}\equiv\hat r_{J_z}$ versus $\sigma$ for $\hat B=0.05$; left $\hat k=1$, right $\hat k=6$; colors denote $\hat a$ with full MP (Solid) and  $\mathcal{O}(\sigma^4)$ (Dashed). The arrows point to insets magnifying $0.5\le\sigma\le1$; the largest deviation is $18.1\%$ ($\hat k=1$, $\hat a=+0.7$, $\sigma=1$).}
\label{fig:isco_spin_mp}
\vspace{4pt}
    \includegraphics[width=170mm,height=75mm]{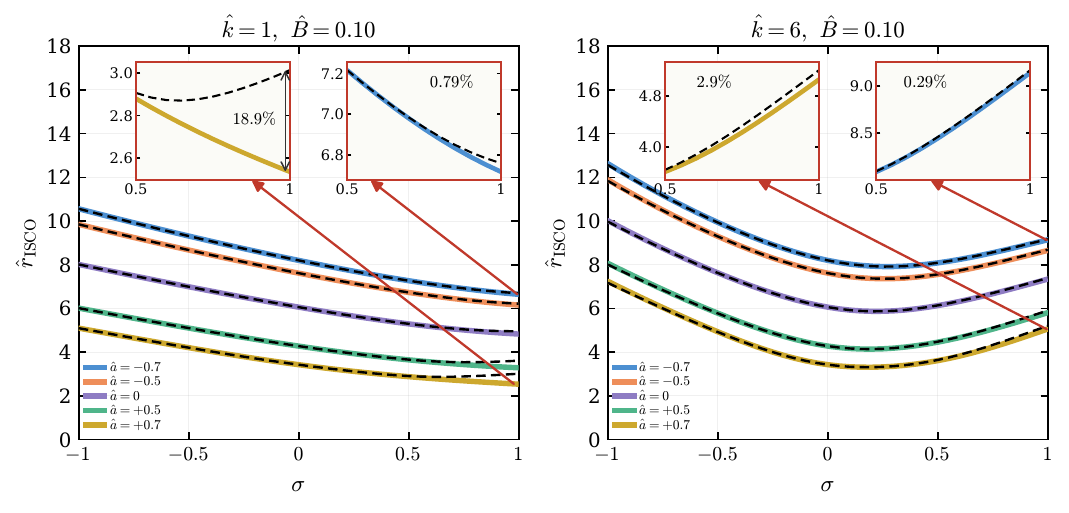}
\caption{ISCO radius $\hat r_{\rm ISCO}\equiv\hat r_{J_z}$ versus $\sigma$ for $\hat B=0.10$; left $\hat k=1$, right $\hat k=6$; colours denote $\hat a$, with full MP (solid) and $\mathcal{O}(\sigma^4)$ (dashed). The arrows point to insets magnifying $0.5\le\sigma\le1$; the largest deviation is $18.9\%$ ($\hat k=1$, $\hat a=+0.7$, $\sigma=1$).}
\label{fig:isco_B010}
\vspace{4pt}
    \includegraphics[width=170mm,height=75mm]{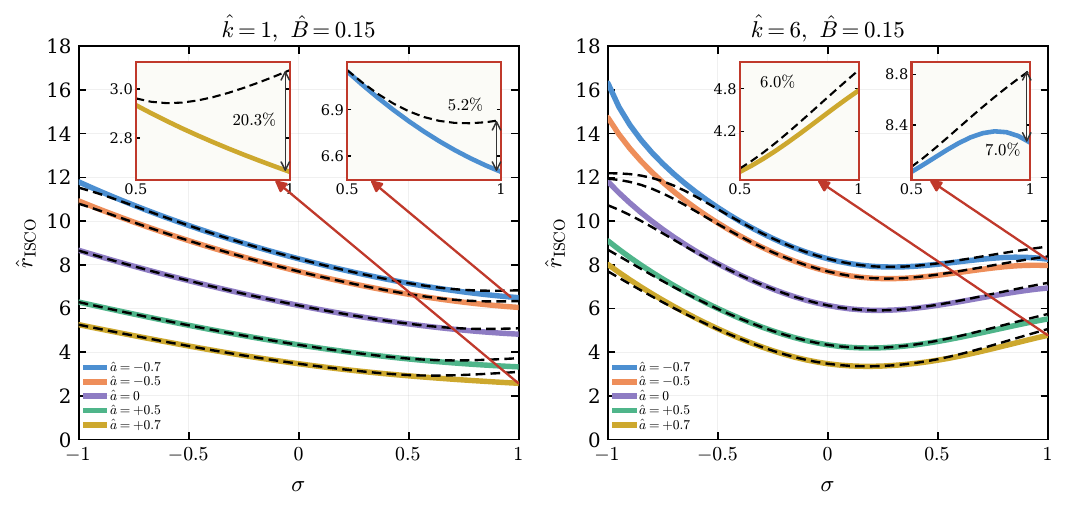}
\caption{ISCO radius $\hat r_{\rm ISCO}\equiv\hat r_{J_z}$ versus $\sigma$ for $\hat B=0.15$; left $\hat k=1$, right $\hat k=6$; colours denote $\hat a$, with full MP (solid) and $\mathcal{O}(\sigma^4)$ (dashed). The arrows point to insets magnifying $0.5\le\sigma\le1$; the largest deviation is $20.3\%$ ($\hat k=1$, $\hat a=+0.7$, $\sigma=1$)}
\label{fig:isco_B015}
\end{figure*}

The fourth-order result is obtained by (i) expanding the $\Omega>0$ root of Eq.~\eqref{eq:MP_omega} as $\Omega=\sum_{n=0}^{4}\omega_n(r)\,\sigma^n$, where $\omega_n=(mM)^n\,\Omega_n$ and $\Omega_n$ are the coefficients of the expansion in $S$ introduced in Sec.~\ref{ECO_MP}; (ii) substituting it into Eq.~\eqref{eq:JzMP-KBR}; (iii) re-expanding $J_z$ in $\sigma$ and discarding terms beyond $\sigma^4$; and (iv) locating the minimum of the truncated function at each $\sigma$:
\begin{align}
J_z^{(4)}(r,\sigma)&=\sum_{n=0}^{4}\frac{\sigma^n}{n!}\,
\frac{d^n}{d\sigma^n}J_z\bigl(r,\Omega(r,\sigma),\sigma\bigr)\Big|_{\sigma=0},
\label{eq:Jz4}
\end{align}
\begin{align}
\partial_r J_z^{(4)}\bigl(\hat r^{(4)},\sigma\bigr)=0 .
\label{eq:r4}
\end{align}
Because step (iv) minimizes a truncated function rather than truncating the radius itself, $\hat r^{(4)}$ agrees with the exact $\hat r_{J_z}$ through $\mathcal{O}(\sigma^4)$ but contains all higher powers of $\sigma$. The results are shown in Figs.~\ref{fig:isco_spin_mp}--\ref{fig:isco_B015} and Tabs.~\ref{tab:isco_B005}--\ref{tab:isco_B015}.

\begin{figure*}[p]
\centering
\includegraphics[width=170mm,height=75mm]{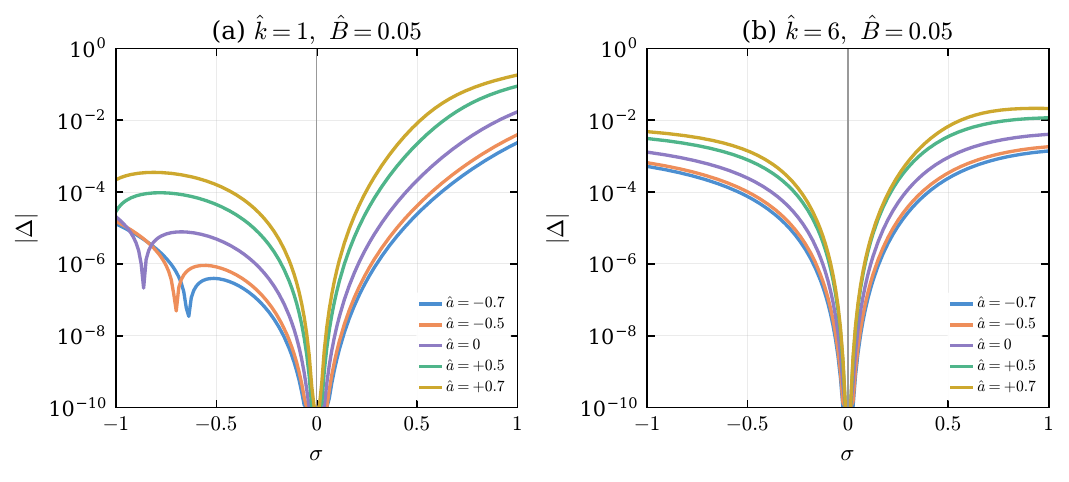}
\caption{Absolute relative difference $|\Delta|$, Eq.~\eqref{eq:relerr}, between the ISCO radius from the truncated $J_z^{(4)}$ and from the full MP solution, for $\hat B=0.05$; left $\hat k=1$, right $\hat k=6$; colors as in Fig.~\ref{fig:isco_spin_mp}. $|\Delta|$ is plotted as a fraction, where $10^{-2}$ represents $1\%$. Dips at negative $\sigma$ indicate sign changes in $\Delta$. For $|\sigma|\le0.5$, $|\Delta|<0.9\%$.}
\label{fig:relerr_B005}
    \centering
    \includegraphics[width=170mm,height=75mm]{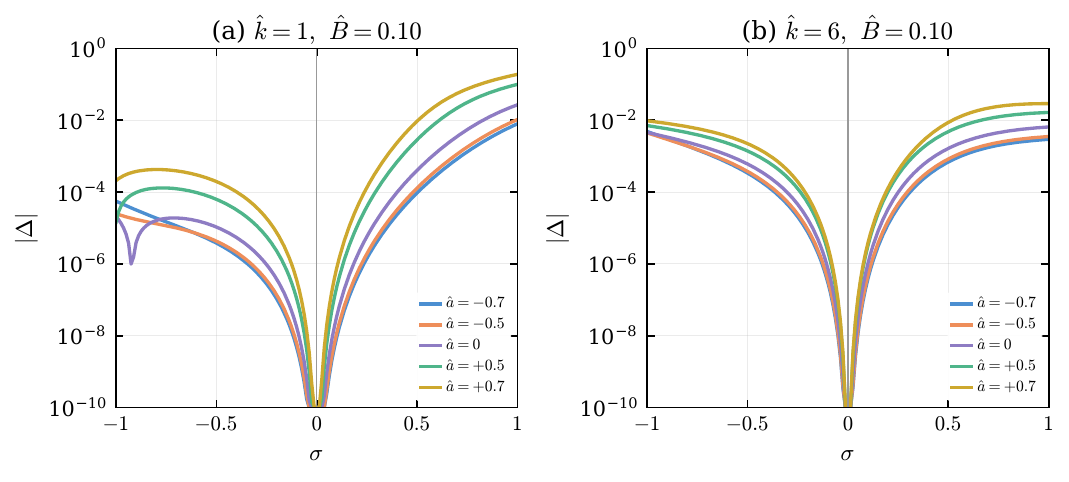}
\caption{Same as Fig.~\ref{fig:relerr_B005} for $\hat B=0.10$. The largest difference is $18.9\%$ ($\hat k=1$, $\hat a=+0.7$, $\sigma=1$); for $|\sigma|\le0.5$, $|\Delta|<1.0\%$.}
\label{fig:relerr_B010}
    \centering
    \includegraphics[width=170mm,height=75mm]{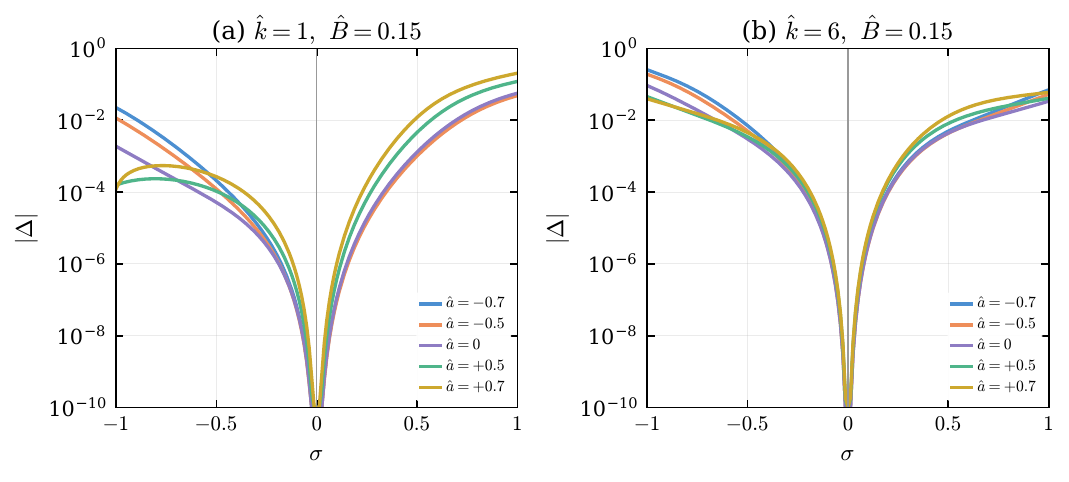}
\caption{Same as Fig.~\ref{fig:relerr_B005} for $\hat B=0.15$. The difference grows most for anti-aligned spin on retrograde orbits ($\hat a<0$, $\sigma<0$), reaching $25.3\%$ for $\hat k=6$, $\hat a=-0.7$, $\sigma=-1$; for $|\sigma|\le0.5$, $|\Delta|<1.3\%$.}
\label{fig:relerr_B015}
\end{figure*}
Fig.~\ref{fig 1} shows the conserved energy $\hat E$ and the rescaled angular momentum $\hat J_z$ along the circular-orbit sequence for $\hat a=0.7$, $\sigma=0.7$ and the weakest field, $\hat B=0.05$. The two charges are plotted together so that their minima can be compared directly. For a geodesic and for a pole--dipole body, the minima of $\hat E$ and $\hat J_z$ coincide at the ISCO; for a body with a spin-induced quadrupole ($\hat k\neq0$), they separate because $m$ is not conserved from one orbit to the next. The divisors 3.18 ($\hat k=1$) and 3.68 ($\hat k=6$) equal $\hat J_{z,\min}/\hat E_{\min}$ at $\hat B=0$. They rescale the dashed curve vertically and leave the radii of the minima unchanged.
In the left panel ($\hat k=1$), both curves decrease rapidly toward small $\hat r$, reach a minimum and then increase. The rise is quite slow for $\hat E$ and noticeably faster for $\hat J_z$. The angular-momentum minimum lies farther in, at $\hat r_{J_z}=2.69879$, with $\hat J_{z,\min}=2.78700$. The energy minimum lies farther out, at $\hat r_E=2.83389$ with $\hat E_{\min}=0.87467$, so the separation of the two turning points is $\delta\hat r=0.13510$. Since the turning point of $\hat J_z$ is the ISCO criterion used in this work, $\hat r_{J_z}$ is the relevant radius, and the energy minimum lies outside it. Compared with the Kerr case ($\hat B=0$: $\hat r_{J_z}=2.68998$, $\hat r_E=2.82679$), both minima are shifted outward by less than $0.01$, and $\delta\hat r$ decreases from 0.13681 to 0.13510. The minimum values increase as well: $\hat E_{\min}$ from 0.87161 to 0.87467 and $\hat J_{z,\min}$ from 2.77314 to 2.78700. After rescaling, the two minima are at almost the same height ($0.8747$ versus $2.78700/3.18\simeq0.8764$), and the solid and dashed curves stay very close and cross twice, at $\hat r\simeq2.41$ and $\hat r\simeq2.65$.
In the right panel ($\hat k=6$), the spin-induced quadrupole changes the picture considerably. The quadrupole contribution enters through $\hat k\sigma^{2}$, which is six times larger for $\hat k=6$ ($\simeq2.9$) than for $\hat k=1$ ($\simeq0.49$). This is consistent with the much larger shift and the increased separation of the minima. Both minima move far outward to $\hat r_{J_z}=4.07392$ and $\hat r_E=4.98132$, so the right panel covers $3\le\hat r\le6$ instead of $2.2\le\hat r\le4$. The minimum of $\hat E$ is now very shallow, and the energy changes by only $3\times10^{-3}$ over $4.5\le\hat r\le6$. $\hat J_z$, by contrast, has a well-defined minimum and increases clearly on both sides. The separation of the minima is therefore almost seven times larger than for $\hat k=1$, $\delta\hat r=0.90740$, and the solid and dashed curves now cross between the two minima rather than nearly touching. The extremal values, $\hat E_{\min}=0.93954$ and $\hat J_{z,\min}=3.46637$, are both higher than for $\hat k=1$. Compared to $\hat B=0$, the field shifts $\hat r_{J_z}$ outward by $0.01145$, but moves $\hat r_E$ inward by $0.02826$ (from 5.00958). The gap therefore shrinks from 0.94711 to 0.90740. Even at $\hat B=0.05$, the field changes $\delta\hat r$ for $\hat k=6$ by about $4\%$, compared with about $1\%$ for $\hat k=1$. This stronger field dependence of the quadrupolar case grows with $\hat B$, as shown in Figs.~\ref{fig 2} and~\ref{fig:energy_jz_B015}.

Fig.~\ref{fig 2} presents the energy and rescaled angular momentum for the intermediate field, $\hat B=0.10$, with the same spin parameters as in Fig.~\ref{fig 1}.
In the left panel ($\hat k=1$), the curves again decrease rapidly toward the inner edge. The minima shift further outward, to $\hat r_{J_z}=2.72400$ and $\hat r_E=2.85326$, and their separation decreases to $\delta\hat r=0.12926$. Compared with the Kerr case, $\hat r_{J_z}$ shifts outward by $0.03402$, about four times the shift at $\hat B=0.05$, and $\delta\hat r$ decreases by approximately $5.5\%$. The extremal values increase to $\hat E_{\min}=0.88462$ and $\hat J_{z,\min}=2.83138$. In contrast to $\hat B=0.05$, the solid and dashed curves no longer cross: the rescaled $\hat J_z$ remains above $\hat E$ throughout the plotted range, with a minimum difference of $3.2\times10^{-3}$ near $\hat r\simeq2.55$. This occurs because $\hat J_{z,\min}$ increases more rapidly with the field than $\hat E_{\min}$ (rescaled minima $0.8904$ versus $0.8846$).
In the right panel ($\hat k=6$), the two minima respond to the field in opposite directions. For $\hat k\neq0$, the two charges need not be extremal on the same orbit (Sec.~\ref{sec:ISCOsE-Jz}); therefore, the field can move them independently. $\hat r_{J_z}$ shifts slightly outward, to $4.08576$, while $\hat r_E$ shifts inward, to $4.87886$. The inward shift of $\hat r_E$ between $\hat B=0.05$ and $0.10$ is $0.10246$, which is approximately $3.6$ times the shift observed between $\hat B=0$ and $0.05$. Consequently, the separation decreases to $\delta\hat r=0.79310$, a reduction of about $16\%$ relative to its Kerr value of 0.94711, compared with approximately $5.5\%$ for $\hat k=1$. The energy minimum remains shallow, with $\hat E$ varying by $5.6\times10^{-3}$ over the range $4.5\le\hat r\le6$, and $\hat J_z$ continues to exhibit a well-defined minimum. The intersection of the solid and dashed curves moves inward, from $\hat r\simeq4.29$ at $\hat B=0.05$ to $\hat r\simeq3.98$, which now lies inside both minima. The extremal values increase to $\hat E_{\min}=0.96266$ and $\hat J_{z,\min}=3.57391$. The region where $\hat E>1$ grows from $\hat r<3.09$ at $\hat B=0.05$ to $\hat r<3.37$.

The results for the strongest field considered, $\hat B=0.15$, are presented in Fig.~\ref{fig:energy_jz_B015}. In the left panel ($\hat k=1$), the curves retain the same overall form as for the weaker fields: both decrease rapidly toward small $\hat r$, reach a minimum, and then increase. The minima are located at $\hat r_{J_z}=2.76215$ and $\hat r_E=2.88015$, resulting in $\delta\hat r=0.11800$. Relative to the Kerr case, $\hat r_{J_z}$ is shifted outward by $0.07217$ and $\hat r_E$ by $0.05336$, and $\delta\hat r$ is reduced by approximately $14\%$. The outward shift of $\hat r_{J_z}$ increases from $0.00882$ at $\hat B=0.05$ to $0.03402$ at $\hat B=0.10$ and to $0.07217$ at $\hat B=0.15$. The minimum values also increase further, reaching $\hat E_{\min}=0.90397$ and $\hat J_{z,\min}=2.91573$, which are $3.7\%$ and $5.1\%$ above their Kerr values, respectively. Since $\hat J_{z,\min}$ increases more rapidly than $\hat E_{\min}$, the rescaled minima become more widely separated (0.9169 compared to 0.9040). As for $\hat B=0.10$, the solid and dashed curves do not cross, and the minimum difference between them increases to $1.0\times10^{-2}$ near $\hat r\simeq2.59$. Toward the inner edge, $\hat E$ approaches and slightly exceeds unity, with $\hat E=1.0013$ at $\hat r=2.2$.

In the right panel ($\hat k=6$), the field effect is significantly stronger. The energy minimum continues to shift inward, reaching $\hat r_E=4.67494$; the shift between $\hat B=0.10$ and $0.15$ alone is $0.20392$, and the total shift relative to the Kerr value is $0.33464$. The angular-momentum minimum, which moved slightly outward for the weaker fields (4.06247, 4.07392, 4.08576), now shifts back inward to $\hat r_{J_z}=4.04154$, corresponding to $0.02093$ inside its Kerr value. Thus, the response of $\hat r_{J_z}$ to the field is not monotonic for $\hat k=6$. Consequently, the separation of the minima decreases to $\delta\hat r=0.63340$, about $33\%$ below its Kerr value, compared with $14\%$ for $\hat k=1$. The energy minimum remains shallow but is less flat than before: $\hat E$ varies by $1.3\times10^{-2}$ over $4.5\le\hat r\le6$, compared with $3\times10^{-3}$ at $\hat B=0.05$ and $5.6\times10^{-3}$ at $\hat B=0.10$. The minimum values increase to $\hat E_{\min}=1.01331$ and $\hat J_{z,\min}=3.80543$, that is, $8.6\%$ and $10.8\%$ above their Kerr values, more than twice the corresponding increases for $\hat k=1$. Since $\hat E_{\min}>1$, the energy now exceeds unity throughout the entire plotted sequence. Because the KBR spacetime is not asymptotically flat, $\hat E>1$ does not indicate that these circular orbits are unbound. The intersection of the solid and dashed curves shifts further inward, from $\hat r\simeq4.29$ ($\hat B=0.05$) and $3.98$ ($\hat B=0.10$) to $\hat r\simeq3.26$.

Collectively, Figs.~\ref{fig 1}--\ref{fig:energy_jz_B015} show that for this configuration, the spin-induced quadrupole strongly enhances the magnetic-field effect. For $\hat k=1$, the field shifts both minima outward, by at most $0.072$ at $\hat B=0.15$, and reduces $\delta\hat r$ by $14\%$. For $\hat k=6$, the energy minimum instead moves inward by $0.335$, about six times the shift of the $\hat k=1$ energy minimum and in the opposite direction, and the angular-momentum minimum moves outward and then back again, so that $\delta\hat r$ is reduced by one third.

Fig.~\ref{fig:isco_spin_mp} presents the ISCO radius as a function of the body spin $\sigma$ for the weakest field, $\hat B=0.05$, and for five black hole spins $\hat a=-0.7,-0.5,0,0.5,0.7$. Solid curves represent results from the full MP equations, while dashed curves correspond to the consistently truncated $\mathcal{O}(\sigma^4)$ expansion. The left panel corresponds to $\hat k=1$ and the right panel corresponds to $\hat k=6$. At $\sigma=0$ both panels give the same radii, $\hat r_{\rm ISCO}=8.157$, $7.570$, $6.015$, $4.244$ and $3.402$ for $\hat a=-0.7$ to $0.7$.

In the left panel ($\hat k=1$), the ISCO radius decreases monotonically with $\sigma$ for every $\hat a$. This behavior reflects spin--orbit coupling: when the spin is parallel to the orbital angular momentum ($\sigma>0$), the spin-orbit force is repulsive, which allows circular orbits closer to the black hole and moves the turning point inward. In contrast, antiparallel spin ($\sigma<0$) moves the ISCO outward. Because the quadrupole contribution is weak for $\hat k=1$, this trend persists, and the curves remain monotonic throughout the range of $\sigma$. As expected, the black hole spin also affects the ISCO: co-rotating holes ($\hat a>0$) allow the innermost orbits and counter-rotating holes ($\hat a<0$) the outermost. For $\hat a=0$, the slope near $\sigma=0$ is $d\hat r_{J_z}/d\sigma\simeq-1.64$, which is close to the Schwarzschild value $-2\sqrt{2/3}\simeq-1.63$ of a spinning particle~\cite{Jefremov2015PhRvD}. For $\hat a=-0.7$, the radius decreases from $10.010$ at $\sigma=-1$ to $8.157$ at $\sigma=0$ and $6.712$ at $\sigma=+1$, and for $\hat a=0.7$ it decreases from $5.043$ to $3.402$ and $2.509$. The total change across the spin range is therefore larger for retrograde than for prograde black hole rotation, $3.30$ for $\hat a=-0.7$ compared with $2.53$ for $\hat a=0.7$. The curves for different $\hat a$ remain well separated: the difference between $\hat a=-0.7$ and $0.7$ decreases from $4.97$ at $\sigma=-1$ to $4.20$ at $\sigma=+1$. The $\mathcal{O}(\sigma^4)$ result closely reproduces the full MP radius for anti-aligned spin, with $|\Delta|\le0.022\%$ at $\sigma=-1$ for all $\hat a$. For $|\sigma|\le0.5$, the largest difference is $0.82\%$ ($\hat a=0.7$). For aligned spin, the truncated result exceeds the full one, and the difference increases with both $\sigma$ and $\hat a$. At $\sigma=+1$ it is $0.24\%$ for $\hat a=-0.7$, $1.70\%$ for $\hat a=0$ and $18.1\%$ for $\hat a=0.7$, where the full MP value of $2.509$ is compared with the truncated value of $2.962$. The two insets magnify $0.5\le\sigma\le1$ for $\hat a=-0.7$ and $0.7$ and illustrate these largest differences.

In the right panel ($\hat k=6$), the stronger quadrupole qualitatively alters the spin dependence. The ISCO radius is no longer monotonic in $\sigma$; instead, it exhibits a minimum near $\sigma\simeq0.18$--$0.27$, with $\hat r_{\rm ISCO}=7.913$ for $\hat a=-0.7$ and $3.285$ for $\hat a=0.7$. The radius then increases toward $\sigma=+1$, reaching $9.198$ and $5.095$. The spin-induced quadrupole enters through $\hat k\sigma^{2}$ and shifts $\hat r_{J_z}$ outward for both spin orientations, whereas the linear spin--orbit term shifts it inward for $\sigma>0$. For $\hat a=0$, the full curve near $\sigma=0$ follows $\hat r_{J_z}\simeq6.015-1.64\,\sigma+3.36\,\sigma^{2}$, with a minimum at $\sigma\simeq0.24$ consistent with the figure. For every $\hat a$ and every $\sigma\neq0$, the radius is larger than for $\hat k=1$. The difference is smallest near $\sigma=0$ and largest at $\sigma=+1$, where it is approximately $2.5$ for all five spins. The $\mathcal{O}(\sigma^4)$ result behaves differently from the $\hat k=1$ case. It now lies slightly below the full result at $\sigma=-1$, by up to $0.48\%$ ($\hat a=0.7$), and above it at large positive $\sigma$. However, the deviation remains small over the entire range: the largest value is $2.14\%$ ($\hat a=0.7$, $\sigma=0.95$), and for $\hat a=-0.7$ it does not exceed $0.14\%$. For $|\sigma|\le0.5$, the largest difference is $0.68\%$. Therefore, for large aligned spin the truncated expansion is considerably more accurate for $\hat k=6$ than for $\hat k=1$, while for small $|\sigma|$ the two cases are comparable.

The results for $\hat B=0.10$ are given in Fig.~\ref{fig:isco_B010} and Tab~\ref{tab:isco_B010}.
The left panel of Fig.~\ref{fig:isco_B010} ($\hat k=1$) shows that the ISCO shifts steadily inward as $\sigma$ increases, regardless of black hole spin. Relative to $\hat B=0.05$, the field shifts the anti-aligned turning points outward, most strongly where the orbit is farthest from the hole and the field terms, which increase with radius, are most significant. For $\hat a<0$ at large aligned spin, the shift is small and directed inward. The $\mathcal{O}(\sigma^{4})$ result closely follows the full MP curve throughout most of the range, deviating noticeably only in the region $\sigma\to1$, $\hat a=+0.7$, where the ISCO approaches the horizon and higher-order spin effects become significant; in this regime the truncated radius is $18.9\%$ too large.

In the right panel ($\hat k=6$), each curve exhibits a minimum near $\sigma\simeq0.2$. On the anti-aligned side, the spin--orbit and quadrupole terms both act outward, causing the radius to increase sharply as $\sigma\to-1$, and $\hat r_{J_z}$ for $\hat k=6$ exceeds the $\hat k=1$ value at every $\sigma\neq0$, by about $2$--$2.5$ at $|\sigma|=1$. The field again acts mainly on the outer turning points: for $\hat a=-0.7$ at $\sigma=-1$, the radius increases from $11.51$ at $\hat B=0.05$ to $12.63$, whereas at $\sigma=+1$ it changes by less than $0.06$. The $\mathcal{O}(\sigma^{4})$ result remains within $3\%$ of the full value across the entire range, lying below it for $\sigma<0$ and above it for $\sigma>0$. Thus, for large aligned spin, the truncated expansion is significantly more accurate for $\hat k=6$ than for $\hat k=1$.

Fig.~\ref{fig:isco_B015} shows the results for the strongest field considered, $\hat B=0.15$. In the left panel ($\hat k=1$), the spin dependence still has the same form as for the weaker fields: $\hat r_{J_z}$ decreases monotonically with $\sigma$ for all $\hat a$, as expected from spin--orbit coupling, and the smallest radii are again found for co-rotating holes. The field effect is now quite different on the two sides of the panel. For anti-aligned spin, the turning points are very far from the hole, where $\hat B\hat r$ is of order unity, and the coordinate radius increases greatly. For $\hat a=-0.7$ at $\sigma=-1$, it increases from $10.56$ at $\hat B=0.10$ to $11.79$. For aligned spin, the turning points are much closer in, and the field has little effect; for $\hat a<0$, the radius even decreases slightly ($6.65\to6.50$ for $\hat a=-0.7$ at $\sigma=+1$). The accuracy of the $\mathcal{O}(\sigma^{4})$ expansion again follows the same division. On the aligned side, the largest deviation, $20.3\%$ for $\hat a=+0.7$ at $\sigma=1$, is only slightly above the values at $\hat B=0.05$ and $0.10$ ($18.1\%$ and $18.9\%$), and is nearly independent of $\hat B$, consistent with its origin in the strong gravitational field near the horizon. On the anti-aligned side, where the two curves agreed to better than $0.03\%$ at the weaker fields, the difference is now $2.2\%$ for $\hat a=-0.7$ at $\sigma=-1$, as the field significantly affects the geometry over such a large orbit. For $|\sigma|\le0.5$, the two methods still agree to within $1.2\%$.

In the right panel ($\hat k=6$), the quadrupole again produces a minimum, now at $\sigma\simeq0.2$--$0.3$, but the anti-aligned side shows a qualitative change. For $\sigma<0$, the spin--orbit and quadrupole terms both push $\hat r_{J_z}$ outward, so the turning point is farthest from the hole. At $\hat B=0.15$, this point falls into the region where the field strongly distorts the circular-orbit family ($\hat B\hat r\simeq1.8$--$2.5$). For $\hat a=-0.7$ and $-0.5$ at the most negative spins, the sequence of circular orbits is interrupted by a radial gap in which no admissible root $\Omega>0$ exists (for $\hat a=-0.7$, $\sigma=-1$, it spans $7.5\lesssim\hat r\lesssim11$; the family is continuous again at $\sigma=-0.8$). The outermost minimum of $\hat J_z$ is now on the outer segment, at $\hat r_{J_z}=16.31$ for $\hat a=-0.7$ and $\sigma=-1$ compared with $12.63$ at $\hat B=0.10$. A finite polynomial in $\sigma$ cannot reproduce this discontinuity: the $\mathcal{O}(\sigma^{4})$ radius remains at $12.19$, $25.3\%$ below the full value. The deviation at $\sigma=-1$ decreases steadily toward co-rotating holes, dropping to $3.9\%$ for $\hat a=+0.7$. On the aligned side, the field acts in the opposite direction for $\hat a<0$, moving the turning points inward (from $9.14$ to $8.26$ for $\hat a=-0.7$ at $\sigma=+1$), so that this curve becomes almost flat beyond $\sigma\simeq0.7$. There the $\mathcal{O}(\sigma^{4})$ result exceeds the full one by $7.0\%$ for $\hat a=-0.7$ and $6.0\%$ for $\hat a=+0.7$ at $\sigma=1$ (insets). Large deviations thus appear only for $|\sigma|>0.5$; within $|\sigma|\le0.5$, the agreement remains within $1.3\%$, and for realistic secondaries with $\sigma\ll1$ the two results coincide. The large-spin values therefore probe the convergence of the spin expansion rather than physical configurations. Comparing Tabs.~\ref{tab:isco_B005}--\ref{tab:isco_B015}, the full MP radius $\hat r_{J_z}$ at $\hat B=0.15$ is larger than at $\hat B=0.05$ in 73 of the 90 configurations. All configurations with $\sigma\le0.1$ follow this trend. The 17 exceptions all have aligned spin, $\sigma\ge0.5$: for $\hat k=1$, they are the retrograde orbits ($\hat a=-0.7,-0.5$) at $\sigma=0.5$, $0.7$ and $1$, and for $\hat k=6$, they include all $\hat a<0$ cases with $\sigma\ge0.5$ and most cases at $\sigma=0.7$ and $1$. In 11 configurations, the change is not monotonic across the three field values. These statements refer to the coordinate radius defined separately for each $\hat B$ (Sec.~\ref{sec:ISCOsE-Jz}); at the geodesic level, the circumferential radius of the ISCO decreases with $\hat B$.
%-------------------------------------------------------------------------%

% Table for B=0.05 (generated from KBR_FIG4_CORRECTED_JZ_O4_B005_OUTERMOST_RESULTS.pkl)
\begin{table*}
\caption{
Comparison of the $J_z$-based ISCO radii obtained from the full MP solution and from the consistently truncated fourth-order spin expansion for $\hat B=0.05$, for $\hat k=1$ (upper block) and $\hat k=6$ (lower block). The values correspond to the configurations shown in Fig.~\ref{fig:isco_spin_mp}. The radii are $J_z$-based ISCO radii as defined in Sec.~\ref{sec:ISCOsE-Jz}.
}
\label{tab:isco_B005}
\begin{ruledtabular}
\begin{tabular}{c cc cc cc cc cc}
 & \multicolumn{2}{c}{$\hat a=-0.7$} & \multicolumn{2}{c}{$\hat a=-0.5$} & \multicolumn{2}{c}{$\hat a=0$} & \multicolumn{2}{c}{$\hat a=+0.5$} & \multicolumn{2}{c}{$\hat a=+0.7$} \\
\cline{2-3}\cline{4-5}\cline{6-7}\cline{8-9}\cline{10-11}
$\sigma$ & Full MP & $\mathcal{O}(\sigma^4)$ & Full MP & $\mathcal{O}(\sigma^4)$ & Full MP & $\mathcal{O}(\sigma^4)$ & Full MP & $\mathcal{O}(\sigma^4)$ & Full MP & $\mathcal{O}(\sigma^4)$ \\
\hline
\multicolumn{11}{c}{$\hat k=1$} \\
\hline
$-1$ & 10.00972 & 10.00985 & 9.39200 & 9.39215 & 7.76276 & 7.76292 & 5.91446 & 5.91429 & 5.04284 & 5.04172 \\
$-0.7$ & 9.44698 & 9.44699 & 8.83821 & 8.83821 & 7.22857 & 7.22851 & 5.39248 & 5.39200 & 4.51747 & 4.51603 \\
$-0.5$ & 9.07285 & 9.07285 & 8.46991 & 8.46990 & 6.87373 & 6.87369 & 5.04836 & 5.04813 & 4.17365 & 4.17298 \\
$-0.1$ & 8.33635 & 8.33635 & 7.74563 & 7.74563 & 6.18113 & 6.18113 & 4.39476 & 4.39476 & 3.54088 & 3.54088 \\
$0$ & 8.15707 & 8.15707 & 7.56975 & 7.56975 & 6.01504 & 6.01504 & 4.24413 & 4.24413 & 3.40159 & 3.40159 \\
$+0.1$ & 7.98090 & 7.98090 & 7.39722 & 7.39722 & 5.85340 & 5.85340 & 4.10073 & 4.10073 & 3.27199 & 3.27199 \\
$+0.5$ & 7.32535 & 7.32553 & 6.76001 & 6.76029 & 5.27407 & 5.27519 & 3.61794 & 3.62589 & 2.85438 & 2.87774 \\
$+0.7$ & 7.04380 & 7.04536 & 6.49080 & 6.49327 & 5.04310 & 5.05288 & 3.43887 & 3.50012 & 2.69879 & 2.83679 \\
$+1$ & 6.71179 & 6.72770 & 6.18162 & 6.20606 & 4.79798 & 4.87974 & 3.24925 & 3.53774 & 2.50895 & 2.96206 \\
\hline
\multicolumn{11}{c}{$\hat k=6$} \\
\hline
$-1$ & 11.51325 & 11.50729 & 10.91863 & 10.91148 & 9.37567 & 9.36357 & 7.70338 & 7.67959 & 6.97172 & 6.93828 \\
$-0.7$ & 10.32285 & 10.32064 & 9.73202 & 9.72930 & 8.18546 & 8.18045 & 6.47070 & 6.45958 & 5.69262 & 5.67598 \\
$-0.5$ & 9.58032 & 9.57960 & 8.98979 & 8.98888 & 7.43572 & 7.43391 & 5.68650 & 5.68205 & 4.87008 & 4.86326 \\
$-0.1$ & 8.36260 & 8.36260 & 7.77273 & 7.77273 & 6.21087 & 6.21087 & 4.42802 & 4.42802 & 3.57540 & 3.57539 \\
$0$ & 8.15707 & 8.15707 & 7.56975 & 7.56975 & 6.01504 & 6.01504 & 4.24413 & 4.24413 & 3.40159 & 3.40159 \\
$+0.1$ & 8.00983 & 8.00983 & 7.42711 & 7.42711 & 5.88607 & 5.88607 & 4.13585 & 4.13586 & 3.30624 & 3.30625 \\
$+0.5$ & 8.07551 & 8.07748 & 7.52728 & 7.52985 & 6.08002 & 6.08566 & 4.41931 & 4.43485 & 3.58919 & 3.61346 \\
$+0.7$ & 8.43444 & 8.44046 & 7.90360 & 7.91126 & 6.50040 & 6.51579 & 4.88424 & 4.92392 & 4.07392 & 4.14301 \\
$+1$ & 9.19769 & 9.21045 & 8.68745 & 8.70334 & 7.34031 & 7.36995 & 5.81424 & 5.88200 & 5.09528 & 5.20325 \\
\end{tabular}
\end{ruledtabular}
\end{table*}
% Table for B=0.10 (generated from KBR_FIG4_CORRECTED_JZ_O4_B010_OUTERMOST_RESULTS.pkl)
\begin{table*}
\caption{
Comparison of the $J_z$-based ISCO radii obtained from the full MP solution and from the consistently truncated fourth-order spin expansion for $\hat B=0.10$, for $\hat k=1$ (upper block) and $\hat k=6$ (lower block). The values correspond to the configurations shown in Fig.~\ref{fig:isco_B010}.
}
\label{tab:isco_B010}
\begin{ruledtabular}
\begin{tabular}{c cc cc cc cc cc}
 & \multicolumn{2}{c}{$\hat a=-0.7$} & \multicolumn{2}{c}{$\hat a=-0.5$} & \multicolumn{2}{c}{$\hat a=0$} & \multicolumn{2}{c}{$\hat a=+0.5$} & \multicolumn{2}{c}{$\hat a=+0.7$} \\
\cline{2-3}\cline{4-5}\cline{6-7}\cline{8-9}\cline{10-11}
$\sigma$ & Full MP & $\mathcal{O}(\sigma^4)$ & Full MP & $\mathcal{O}(\sigma^4)$ & Full MP & $\mathcal{O}(\sigma^4)$ & Full MP & $\mathcal{O}(\sigma^4)$ & Full MP & $\mathcal{O}(\sigma^4)$ \\
\hline
\multicolumn{11}{c}{$\hat k=1$} \\
\hline
$-1$ & 10.56196 & 10.56137 & 9.84954 & 9.84929 & 8.01508 & 8.01525 & 6.01571 & 6.01562 & 5.09926 & 5.09820 \\
$-0.7$ & 9.79831 & 9.79820 & 9.13176 & 9.13167 & 7.39459 & 7.39445 & 5.46233 & 5.46165 & 4.55817 & 4.55639 \\
$-0.5$ & 9.31393 & 9.31389 & 8.67396 & 8.67392 & 6.99396 & 6.99389 & 5.10275 & 5.10243 & 4.20710 & 4.20627 \\
$-0.1$ & 8.41031 & 8.41031 & 7.81600 & 7.81600 & 6.23731 & 6.23731 & 4.43081 & 4.43081 & 3.56717 & 3.56717 \\
$0$ & 8.19976 & 8.19976 & 7.61568 & 7.61568 & 6.06061 & 6.06061 & 4.27784 & 4.27784 & 3.42723 & 3.42723 \\
$+0.1$ & 7.99635 & 7.99635 & 7.42213 & 7.42213 & 5.89038 & 5.89038 & 4.13283 & 4.13283 & 3.29724 & 3.29724 \\
$+0.5$ & 7.27037 & 7.27106 & 6.73347 & 6.73434 & 5.29475 & 5.29688 & 3.64873 & 3.65915 & 2.87938 & 2.90643 \\
$+0.7$ & 6.97546 & 6.98132 & 6.45667 & 6.46407 & 5.06475 & 5.08270 & 3.47095 & 3.54694 & 2.72400 & 2.87617 \\
$+1$ & 6.64676 & 6.69943 & 6.15455 & 6.21871 & 4.82879 & 4.95805 & 3.28464 & 3.61035 & 2.53496 & 3.01360 \\
\hline
\multicolumn{11}{c}{$\hat k=6$} \\
\hline
$-1$ & 12.62621 & 12.56529 & 11.88946 & 11.83678 & 10.01672 & 9.97104 & 8.06634 & 8.00932 & 7.24061 & 7.17094 \\
$-0.7$ & 10.91430 & 10.90165 & 10.24375 & 10.23135 & 8.51148 & 8.49717 & 6.63945 & 6.61720 & 5.80735 & 5.77790 \\
$-0.5$ & 9.93626 & 9.93291 & 9.29741 & 9.29392 & 7.62955 & 7.62495 & 5.78243 & 5.77440 & 4.93138 & 4.92041 \\
$-0.1$ & 8.44085 & 8.44085 & 7.84691 & 7.84691 & 6.26957 & 6.26957 & 4.46522 & 4.46521 & 3.60227 & 3.60226 \\
$0$ & 8.19976 & 8.19976 & 7.61568 & 7.61568 & 6.06061 & 6.06061 & 4.27784 & 4.27784 & 3.42723 & 3.42723 \\
$+0.1$ & 8.02938 & 8.02938 & 7.45561 & 7.45562 & 5.92534 & 5.92535 & 4.16892 & 4.16893 & 3.33194 & 3.33195 \\
$+0.5$ & 8.08612 & 8.09167 & 7.55583 & 7.56212 & 6.13196 & 6.14203 & 4.45955 & 4.48108 & 3.61336 & 3.64475 \\
$+0.7$ & 8.44391 & 8.45871 & 7.93192 & 7.94860 & 6.55310 & 6.57905 & 4.92034 & 4.97491 & 4.08576 & 4.17476 \\
$+1$ & 9.14453 & 9.17146 & 8.65727 & 8.68775 & 7.34593 & 7.39355 & 5.81009 & 5.90577 & 5.06363 & 5.21023 \\
\end{tabular}
\end{ruledtabular}
\end{table*}

% Table for B=0.15 (new)
\begin{table*}
\caption{
Comparison of the $J_z$-based ISCO radii obtained from the full MP solution and from the consistently truncated fourth-order spin expansion for $\hat B=0.15$, for $\hat k=1$ (upper block) and $\hat k=6$ (lower block). The values correspond to the configurations shown in Fig.~\ref{fig:isco_B015}. For $\hat k=6$, $\hat a=-0.7$ and $\sigma=-1$, the truncated radius differs from the full result by $25.3\%$; within the adopted quadrupole model, this configuration lies on a disconnected family of circular orbits (Sec.~\ref{sec:ISCOsMP-TD}).}
\label{tab:isco_B015}
\begin{ruledtabular}
\begin{tabular}{c cc cc cc cc cc}
 & \multicolumn{2}{c}{$\hat a=-0.7$} & \multicolumn{2}{c}{$\hat a=-0.5$} & \multicolumn{2}{c}{$\hat a=0$} & \multicolumn{2}{c}{$\hat a=+0.5$} & \multicolumn{2}{c}{$\hat a=+0.7$} \\
\cline{2-3}\cline{4-5}\cline{6-7}\cline{8-9}\cline{10-11}
$\sigma$ & Full MP & $\mathcal{O}(\sigma^4)$ & Full MP & $\mathcal{O}(\sigma^4)$ & Full MP & $\mathcal{O}(\sigma^4)$ & Full MP & $\mathcal{O}(\sigma^4)$ & Full MP & $\mathcal{O}(\sigma^4)$ \\
\hline
\multicolumn{11}{c}{$\hat k=1$} \\
\hline
$-1$ & 11.79125 & 11.52780 & 10.91925 & 10.79450 & 8.66325 & 8.64702 & 6.29199 & 6.29100 & 5.25716 & 5.25651 \\
$-0.7$ & 10.53023 & 10.51162 & 9.77596 & 9.76696 & 7.79678 & 7.79507 & 5.63854 & 5.63734 & 4.66000 & 4.65759 \\
$-0.5$ & 9.79734 & 9.79529 & 9.10434 & 9.10323 & 7.27131 & 7.27093 & 5.22957 & 5.22902 & 4.28251 & 4.28136 \\
$-0.1$ & 8.54499 & 8.54499 & 7.94699 & 7.94699 & 6.34358 & 6.34358 & 4.49675 & 4.49675 & 3.61403 & 3.61403 \\
$0$ & 8.27221 & 8.27221 & 7.69372 & 7.69372 & 6.13811 & 6.13811 & 4.33521 & 4.33521 & 3.47083 & 3.47083 \\
$+0.1$ & 8.01503 & 8.01503 & 7.45471 & 7.45471 & 5.94392 & 5.94392 & 4.18372 & 4.18372 & 3.33858 & 3.33858 \\
$+0.5$ & 7.14925 & 7.15730 & 6.65023 & 6.65694 & 5.29349 & 5.30035 & 3.68876 & 3.70558 & 2.91746 & 2.95239 \\
$+0.7$ & 6.82523 & 6.88950 & 6.35038 & 6.40403 & 5.05568 & 5.10898 & 3.51109 & 3.62115 & 2.76215 & 2.94163 \\
$+1$ & 6.49509 & 6.83204 & 6.04742 & 6.33968 & 4.82288 & 5.09475 & 3.32797 & 3.72671 & 2.57464 & 3.09785 \\
\hline
\multicolumn{11}{c}{$\hat k=6$} \\
\hline
$-1$ & 16.31373 & 12.18884 & 14.73455 & 11.94014 & 11.80375 & 10.72314 & 9.09526 & 8.68613 & 8.01361 & 7.69875 \\
$-0.7$ & 12.15133 & 11.62181 & 11.34481 & 11.01073 & 9.26463 & 9.14078 & 7.04985 & 6.97479 & 6.09186 & 6.01621 \\
$-0.5$ & 10.61741 & 10.54251 & 9.91061 & 9.86122 & 8.04796 & 8.02381 & 5.99722 & 5.97659 & 5.06923 & 5.04633 \\
$-0.1$ & 8.58203 & 8.58201 & 7.98373 & 7.98371 & 6.37988 & 6.37987 & 4.53311 & 4.53309 & 3.65012 & 3.65010 \\
$0$ & 8.27221 & 8.27221 & 7.69372 & 7.69372 & 6.13811 & 6.13811 & 4.33521 & 4.33521 & 3.47083 & 3.47083 \\
$+0.1$ & 8.05413 & 8.05416 & 7.49350 & 7.49353 & 5.98224 & 5.98226 & 4.22117 & 4.22120 & 3.37388 & 3.37390 \\
$+0.5$ & 8.02531 & 8.06512 & 7.52059 & 7.55312 & 6.14650 & 6.17357 & 4.49019 & 4.52671 & 3.63310 & 3.67997 \\
$+0.7$ & 8.25468 & 8.37792 & 7.79008 & 7.88623 & 6.49070 & 6.56364 & 4.88988 & 4.98518 & 4.04154 & 4.17700 \\
$+1$ & 8.25752 & 8.83381 & 7.96509 & 8.38455 & 6.93806 & 7.17298 & 5.52288 & 5.74770 & 4.77411 & 5.05873 \\
\end{tabular}
\end{ruledtabular}
\end{table*}

\section{Relative difference between the full Mathisson--Pirani Spin Supplementary Condition and fourth-order results}\label{sec:relerr}
% Delta table for B=0.05
% Delta table for B=0.05 and B=0.10 (combined)
\begin{table*}[!t]
\caption{Signed relative differences $\Delta=(\hat r^{(4)}_{J_z}-\hat r_{J_z})/\hat r_{J_z}$, Eq.~\eqref{eq:relerr}, in percent, between the $J_z$-based ISCO radius from the truncated $J_z^{(4)}$ and from the full MP solution. Upper half: $\hat B=0.05$ (see Fig.~\ref{fig:relerr_B005}); lower half: $\hat B=0.10$ (see Fig.~\ref{fig:relerr_B010}). Positive values mean the truncated radius lies outside the full one. At $\sigma=0$, $\Delta=0$ by construction.}
\label{tab:relerr_B005}
\label{tab:relerr_B010}
\begin{ruledtabular}
\begin{tabular}{ccrrrrrrrr}
$\hat k$ & $\hat a$ & $\sigma=-1$ & $\sigma=-0.7$ & $\sigma=-0.5$ & $\sigma=-0.1$ & $\sigma=+0.1$ & $\sigma=+0.5$ & $\sigma=+0.7$ & $\sigma=+1$ \\
\hline
\multicolumn{10}{c}{$\hat B=0.05$} \\
\hline
1 & $-0.7$ & $+1.3\!\times\!10^{-3}$ & $+5.9\!\times\!10^{-5}$ & $-3.9\!\times\!10^{-5}$ & $-1.1\!\times\!10^{-7}$ & $+2.2\!\times\!10^{-7}$ & $+2.4\!\times\!10^{-3}$ & $+0.022$ & $+0.237$ \\
1 & $-0.5$ & $+1.5\!\times\!10^{-3}$ & $-4.9\!\times\!10^{-6}$ & $-8.3\!\times\!10^{-5}$ & $-1.8\!\times\!10^{-7}$ & $+3.7\!\times\!10^{-7}$ & $+4.1\!\times\!10^{-3}$ & $+0.038$ & $+0.395$ \\
1 & $0$ & $+2.0\!\times\!10^{-3}$ & $-7.7\!\times\!10^{-4}$ & $-4.9\!\times\!10^{-4}$ & $-8.6\!\times\!10^{-7}$ & $+1.8\!\times\!10^{-6}$ & $+0.021$ & $+0.194$ & $+1.704$ \\
1 & $+0.5$ & $-2.9\!\times\!10^{-3}$ & $-9.0\!\times\!10^{-3}$ & $-4.5\!\times\!10^{-3}$ & $-7.9\!\times\!10^{-6}$ & $+1.7\!\times\!10^{-5}$ & $+0.220$ & $+1.781$ & $+8.879$ \\
1 & $+0.7$ & $-0.022$ & $-0.032$ & $-0.016$ & $-3.0\!\times\!10^{-5}$ & $+6.6\!\times\!10^{-5}$ & $+0.818$ & $+5.113$ & $+18.060$ \\
\hline
6 & $-0.7$ & $-0.052$ & $-0.021$ & $-7.5\!\times\!10^{-3}$ & $-7.9\!\times\!10^{-6}$ & $+1.1\!\times\!10^{-5}$ & $+0.024$ & $+0.071$ & $+0.139$ \\
6 & $-0.5$ & $-0.066$ & $-0.028$ & $-0.010$ & $-1.1\!\times\!10^{-5}$ & $+1.7\!\times\!10^{-5}$ & $+0.034$ & $+0.097$ & $+0.183$ \\
6 & $0$ & $-0.129$ & $-0.061$ & $-0.024$ & $-3.5\!\times\!10^{-5}$ & $+5.3\!\times\!10^{-5}$ & $+0.093$ & $+0.237$ & $+0.404$ \\
6 & $+0.5$ & $-0.309$ & $-0.172$ & $-0.078$ & $-1.4\!\times\!10^{-4}$ & $+2.2\!\times\!10^{-4}$ & $+0.352$ & $+0.812$ & $+1.166$ \\
6 & $+0.7$ & $-0.480$ & $-0.292$ & $-0.140$ & $-2.1\!\times\!10^{-4}$ & $+2.7\!\times\!10^{-4}$ & $+0.676$ & $+1.696$ & $+2.119$ \\
\hline
\multicolumn{10}{c}{$\hat B=0.10$} \\
\hline
1 & $-0.7$ & $-5.6\!\times\!10^{-3}$ & $-1.2\!\times\!10^{-3}$ & $-3.8\!\times\!10^{-4}$ & $-4.8\!\times\!10^{-7}$ & $+9.2\!\times\!10^{-7}$ & $+9.5\!\times\!10^{-3}$ & $+0.084$ & $+0.792$ \\
1 & $-0.5$ & $-2.5\!\times\!10^{-3}$ & $-1.0\!\times\!10^{-3}$ & $-4.3\!\times\!10^{-4}$ & $-6.2\!\times\!10^{-7}$ & $+1.2\!\times\!10^{-6}$ & $+0.013$ & $+0.115$ & $+1.043$ \\
1 & $0$ & $+2.1\!\times\!10^{-3}$ & $-1.9\!\times\!10^{-3}$ & $-1.1\!\times\!10^{-3}$ & $-1.7\!\times\!10^{-6}$ & $+3.6\!\times\!10^{-6}$ & $+0.040$ & $+0.354$ & $+2.677$ \\
1 & $+0.5$ & $-1.4\!\times\!10^{-3}$ & $-0.012$ & $-6.3\!\times\!10^{-3}$ & $-1.1\!\times\!10^{-5}$ & $+2.3\!\times\!10^{-5}$ & $+0.285$ & $+2.189$ & $+9.916$ \\
1 & $+0.7$ & $-0.021$ & $-0.039$ & $-0.020$ & $-3.6\!\times\!10^{-5}$ & $+7.8\!\times\!10^{-5}$ & $+0.939$ & $+5.586$ & $+18.882$ \\
\hline
6 & $-0.7$ & $-0.482$ & $-0.116$ & $-0.034$ & $-3.0\!\times\!10^{-5}$ & $+4.0\!\times\!10^{-5}$ & $+0.069$ & $+0.175$ & $+0.294$ \\
6 & $-0.5$ & $-0.443$ & $-0.121$ & $-0.037$ & $-3.6\!\times\!10^{-5}$ & $+4.9\!\times\!10^{-5}$ & $+0.083$ & $+0.210$ & $+0.352$ \\
6 & $0$ & $-0.456$ & $-0.168$ & $-0.060$ & $-7.4\!\times\!10^{-5}$ & $+1.1\!\times\!10^{-4}$ & $+0.164$ & $+0.396$ & $+0.648$ \\
6 & $+0.5$ & $-0.707$ & $-0.335$ & $-0.139$ & $-2.2\!\times\!10^{-4}$ & $+3.3\!\times\!10^{-4}$ & $+0.483$ & $+1.109$ & $+1.647$ \\
6 & $+0.7$ & $-0.962$ & $-0.507$ & $-0.222$ & $-3.0\!\times\!10^{-4}$ & $+3.9\!\times\!10^{-4}$ & $+0.869$ & $+2.178$ & $+2.895$ \\
\end{tabular}
\end{ruledtabular}
\end{table*}
% Delta table for B=0.15
\begin{table*}[!t]
\caption{Signed relative differences $\Delta=(\hat r^{(4)}_{J_z}-\hat r_{J_z})/\hat r_{J_z}$, Eq.~\eqref{eq:relerr}, in percent, between the $J_z$-based ISCO radius from the truncated $J_z^{(4)}$ and from the full MP solution, for $\hat B=0.15$ (see Fig.~\ref{fig:relerr_B015}). Positive values mean the truncated radius lies outside the full one. At $\sigma=0$, $\Delta=0$ by construction.}
\label{tab:relerr_B015}
\begin{ruledtabular}
\begin{tabular}{ccrrrrrrrr}
$\hat k$ & $\hat a$ & $\sigma=-1$ & $\sigma=-0.7$ & $\sigma=-0.5$ & $\sigma=-0.1$ & $\sigma=+0.1$ & $\sigma=+0.5$ & $\sigma=+0.7$ & $\sigma=+1$ \\
\hline
1 & $-0.7$ & $-2.235$ & $-0.177$ & $-0.021$ & $-6.6\!\times\!10^{-6}$ & $+1.1\!\times\!10^{-5}$ & $+0.113$ & $+0.942$ & $+5.188$ \\
1 & $-0.5$ & $-1.143$ & $-0.092$ & $-0.012$ & $-5.3\!\times\!10^{-6}$ & $+9.3\!\times\!10^{-6}$ & $+0.101$ & $+0.845$ & $+4.833$ \\
1 & $0$ & $-0.187$ & $-0.022$ & $-5.2\!\times\!10^{-3}$ & $-5.6\!\times\!10^{-6}$ & $+1.1\!\times\!10^{-5}$ & $+0.130$ & $+1.054$ & $+5.637$ \\
1 & $+0.5$ & $-0.016$ & $-0.021$ & $-0.011$ & $-1.8\!\times\!10^{-5}$ & $+3.8\!\times\!10^{-5}$ & $+0.456$ & $+3.135$ & $+11.982$ \\
1 & $+0.7$ & $-0.012$ & $-0.052$ & $-0.027$ & $-4.8\!\times\!10^{-5}$ & $+1.0\!\times\!10^{-4}$ & $+1.197$ & $+6.498$ & $+20.321$ \\
\hline
6 & $-0.7$ & $-25.285$ & $-4.358$ & $-0.705$ & $-3.1\!\times\!10^{-4}$ & $+3.7\!\times\!10^{-4}$ & $+0.496$ & $+1.493$ & $+6.979$ \\
6 & $-0.5$ & $-18.965$ & $-2.945$ & $-0.498$ & $-2.6\!\times\!10^{-4}$ & $+3.2\!\times\!10^{-4}$ & $+0.433$ & $+1.234$ & $+5.266$ \\
6 & $0$ & $-9.155$ & $-1.337$ & $-0.300$ & $-2.5\!\times\!10^{-4}$ & $+3.3\!\times\!10^{-4}$ & $+0.441$ & $+1.124$ & $+3.386$ \\
6 & $+0.5$ & $-4.498$ & $-1.065$ & $-0.344$ & $-4.3\!\times\!10^{-4}$ & $+6.1\!\times\!10^{-4}$ & $+0.813$ & $+1.949$ & $+4.071$ \\
6 & $+0.7$ & $-3.929$ & $-1.242$ & $-0.452$ & $-5.3\!\times\!10^{-4}$ & $+6.8\!\times\!10^{-4}$ & $+1.290$ & $+3.352$ & $+5.962$ \\
\end{tabular}
\end{ruledtabular}
\end{table*}
To quantify how well the truncated expansion reproduces the full MP result, we define the relative difference
\begin{equation}
\Delta(\sigma)=\frac{\hat r^{(4)}_{J_z}(\sigma)-\hat r_{J_z}(\sigma)}{\hat r_{J_z}(\sigma)},
\label{eq:relerr}
\end{equation}
where $\hat r_{J_z}$ is the full MP radius and $\hat r^{(4)}_{J_z}$ is the radius obtained from $J_z^{(4)}$ in Eq.~\eqref{eq:Jz4}. Figs~\ref{fig:relerr_B005}--\ref{fig:relerr_B015} show $|\Delta|$ on a logarithmic scale for $\hat B=0.05$, $0.10$ and $0.15$, and Tabs.~\ref{tab:relerr_B005} and \ref{tab:relerr_B015} list the signed values. At $\sigma=0$, the two methods coincide. Close to $\sigma=0$, $|\Delta|$ rises with a logarithmic slope close to $5$, i.e., $|\Delta|\propto|\sigma|^{5}$. This is the behavior expected from a consistent fourth-order truncation, since $\hat r^{(4)}_{J_z}$ agrees with $\hat r_{J_z}$ through $\mathcal{O}(\sigma^{4})$, and it confirms that the expansion is complete to that order. The leading error therefore has the form $\Delta\simeq c_5\sigma^{5}+c_6\sigma^{6}$. Near $\sigma=0$, when $c_5$ and $c_6$ share the same sign, the two terms add for aligned spins ($\sigma>0$) and partially cancel for anti-aligned spins. This behavior leads to larger deviations on the aligned side at $\hat B=0.05$ and $0.10$, and permits $\Delta$ to cross zero at negative $\sigma$. The sharp dips for $\hat k=1$ at $\hat B=0.05$ and $0.10$ are such sign changes; they mark a crossing of the two curves, not an improvement in accuracy, and they disappear at $\hat B=0.15$.
On the aligned side, the largest deviation occurs for $\hat k=1$, $\hat a=+0.7$, $\sigma=+1$, where the full MP radius is smallest and the spin corrections are largest; it is almost independent of the field, $18.1\%$, $18.9\%$ and $20.3\%$ for the three values of $\hat B$.

On the anti-aligned side, the field has a much stronger effect, and the loss of accuracy is largest for retrograde orbits. For $\hat k=1$, $\hat a=-0.7$, $\sigma=-1$, $|\Delta|$ increases from about $0.001\%$ at $\hat B=0.05$ to $0.006\%$ at $\hat B=0.10$ and $2.2\%$ at $\hat B=0.15$, while for $\hat a=+0.7$ it remains about $0.01$--$0.02\%$. For $\hat k=6$ the same configuration gives $|\Delta|=0.05\%$, $0.5\%$ and $25.3\%$. The final value reflects the disconnected circular-orbit family discussed in Sec.~\ref{sec:ISCOsMP-TD}, rather than slow convergence alone. Large deviations at $\hat B=0.15$ also occur without a gap (e.g.\ $9.2\%$ for $\hat a=0$), so the loss of accuracy coincides with the large value of $\hat B\hat r$ at the turning point, and the disconnection enhances it further for $\hat a=-0.7$ and $-0.5$. The retrograde turning point lies at $\hat r_{J_z}\simeq12$--$16$, where $\hat B\hat r\simeq1.8$--$2.4$ for $\hat B=0.15$, so the magnetic field changes the geometry strongly over the orbit; the prograde turning point lies at $\hat r_{J_z}\simeq5$--$8$, where $\hat B\hat r \lesssim1.2$. The magnetic field also bounds the region of circular orbits: at $\hat B=0.15$, timelike circular geodesics with $\Omega>0$ exist only for $\hat r\lesssim31$--$51$ (from $\hat a=-0.7$ to $+0.7$), and stable circular geodesics disappear altogether for $\hat B\gtrsim0.21$ ($\hat a=-0.7$), $0.27$ ($\hat a=0$) and $0.42$ ($\hat a=+0.7$). The range $\hat B\le0.15$ considered here therefore stays below these thresholds. For $|\sigma|\le0.5$, the two methods agree to better than $1.3\%$ at all sampled points.

%\FloatBarrier
%%%%%%%%%%%%%%%%%%%%%%%%%%%%%%%%%%%%%%%%%%%%%%%%%%%%%%%%%%%%%%%%%%%%%%%%%%%
\section{Conclusion} \label{sec:Conc}
%%%%%%%%%%%%%%%%%%%%%%%%%%%%%%%%%%%%%%%%%%%%%%%%%%%%%%%%%%%%%%%%%%%%%%%%%%%

The motion of extended bodies in strong gravitational fields depends not only on the background spacetime geometry, but also on how the body's internal multipole structure interacts with the surrounding curvature. We have used the MPD framework to study circular equatorial motion in the KBR spacetime of an extended spinning body with a spin-induced quadrupole moment under the MP SSC. Since the test body is neutral, the influence of the external magnetic field should be regarded as an effect of the background geometry rather than as a direct force acting on the body: the field enters the MPD dynamics only through the curvature tensors and their gradients, which determine the spin--curvature and quadrupole--curvature couplings. The limit \(B\rightarrow0\) provides a direct consistency check against the Kerr case, since the MPD framework, the SSC, and the spin-induced quadrupole model remain unchanged, while the background geometry reduces continuously to Kerr. For $\hat{k}\neq 0$, the minima of $E$ and $J_z$ along the circular-orbit sequence occur at different radii, whereas in the pole--dipole limit they coincide within numerical accuracy. This is a direct consequence of how the sequence is parametrized. As Eq.~\eqref{eq:MP-mass-Evolution} shows, the kinematical mass $m$ is not a constant of motion in the presence of the spin-induced quadrupole (although it is constant on each circular orbit), whereas we hold $m$ fixed across the sequence. The same behavior is observed in the corresponding Kerr analysis under the MP SSC~\cite{Shahzadi:2025ebj}. In that analysis, the turning point in $J_z$ is defined as $\hat{r}_{J_z}$ via $dJ_z/dr=0$, which is the angular-momentum turning point of the fixed-$m$ sequence. For $\hat{k}=0$ it coincides with the ISCO; for $\hat{k}\neq 0$ we follow Ref.~\cite{Shahzadi:2025ebj} and call it the $J_z$-based ISCO, keeping in mind that a fully self-consistent ISCO would require a conserved mass-like quantity. The enhanced contribution of the spin-induced quadrupole is seen in the stronger nonlinear dependence on \(\sigma\) for \(\hat{k}=6\), and the dependence on \(\hat{k}\) disappears at \(\sigma=0\) because the spin-induced quadrupole vanishes in the spinless limit. The close agreement between the full MP result and the $\mathcal{O}(\sigma^4)$ expansion for small and moderate values of $|\sigma|$ shows that the fourth-order approximation reproduces the full MP result in this regime, with deviations increasing toward the largest spin values considered. For $|\sigma|\le0.5$, the truncated radius agrees with the full radius to within approximately $1\%$ across all three fields, with an error scaling as $|\sigma|^{5}$, as expected for a consistent fourth-order truncation. When $|\sigma|=1$, the error increases to about $20\%$ for aligned spin, where the turning point is near the horizon, and $25.3\%$ at $\hat B=0.15$ for anti-aligned spin, where $\hat B\hat r\gtrsim1$ at the turning point and the circular-orbit family becomes disconnected. These results indicate that, within the pole--dipole--quadrupole model, the $\mathcal{O}(\sigma^4)$ expansion quantitatively approximates the full MP result in the small-to-moderate spin regime considered here.

The orbital frequencies and ISCO properties derived here refer to a particular non-helical representative worldline on which the MP SSC is imposed. They should therefore not be interpreted as SSC-independent quantities. The conclusions are further limited to the spin-induced quadrupole model used here, including its trace, which in the non-vacuum KBR background couples to the Ricci tensor and is not fixed by Kerr matching; the pole--dipole--quadrupole truncation, which neglects higher multipole moments; and the test-body approximation, which neglects the backreaction of the extended body on the KBR spacetime.

For the configuration of Tab.~\ref{tab:turning} ($\hat a=0.7$, $\sigma=0.7$), the field increases the coordinate radius $\hat r_{J_z}$ of the $\hat k=1$ body by $8.8\times10^{-3}M$, $3.4\times10^{-2}M$ and $7.2\times10^{-2}M$ at $\hat B=0.05$, $0.10$ and $0.15$ relative to the Kerr value, so the shift grows steadily with $\hat B$. For $\hat k=6$, the response differs: the energy turning point moves inward by $0.335M$ at $\hat B=0.15$, while $\hat r_{J_z}$ first moves outward and then back inward, so that the separation of the two turning points decreases by about one third. Since Tab~\ref{tab:turning} is the only case computed at $\hat B=0$, these shifts refer only to this configuration. Because $r$ is defined separately in each spacetime, this displacement is not coordinate-invariant. For non spinning particles, the circumferential radius $\sqrt{g_{\phi\phi}}$ of the ISCO in fact decreases with $\hat B$ (for $\hat a=-0.7$ from $8.18M$ at $\hat B=0$ to $5.19M$ at $\hat B=0.15$), while the orbital frequency increases, consistent with Ref.~\cite{Li:2025rtf}. Because  $\sigma=\chi_{\rm s}\,m/M\ll1$ for realistic secondaries, where $\chi_2=S/m^2$ is the dimensionless spin of the secondary, results at $|\sigma|\gtrsim0.5$ test the convergence of the spin expansion rather than physical configurations. These results extend the Kerr MP circular-orbit framework to the KBR background.

%%%%%%%%%%%%%%%%%%%%%%%%%%%%%%%%%%%%%%%%%%%%%%%%%%%%%%%%%%%%%%%%%%%%%%%%%%%
%\section*{Acknowledgments}
%%%%%%%%%%%%%%%%%%%%%%%%%%%%%%%%%%%%%%%%%%%%%%%%%%%%%%%%%%%%%%%%%%%%%%%%%%%
\section*{Supplemental Material}

The explicit forms of the lengthy analytical expressions are available from the corresponding author upon reasonable request, facilitating independent verification and reproducibility of our results.

%=========================================================================%

\def\prc{Phys. Rev. C}
\def\pre{Phys. Rev. E}
\def\prd{Phys. Rev. D}
\def\jcap{Journal of Cosmology and Astroparticle Physics}
\def\apss{Astrophysics and Space Science}
\def\mnras{Monthly Notices of the Royal Astronomical Society}
\def\apj{The Astrophysical Journal}
\def\aap{Astronomy and Astrophysics}
\def\actaa{Acta Astronomica}
\def\pasj{Publications of the Astronomical Society of Japan}
\def\apjl{Astrophysical Journal Letters}
\def\pasa{Publications of the Astronomical Society of Australia}
\def\nat{Nature}
\def\physrep{Physics Reports}
\def\araa{Annual Review of Astronomy and Astrophysics}
\def\apjs{The Astrophysical Journal Supplement}
\def\aapr{The Astronomy and Astrophysics Review}
\def\procspie{Proceedings of the SPIE}

\appendix
\raggedbottom
\section{Lengthy expressions}
\label{app:lengthy}

This appendix collects the lengthy expressions for the functions that enter the MP circular-orbit equations.
\begin{align}
\mathcal{A}_{p_3}={}&-4\hat{a}^{5}M^{2}r^{5}(u^{\phi})^{2}\hat{B}^{8}+4\hat{a}^{7}Mr^{4}(u^{\phi})^{2}\hat{B}^{8}-\hat{a}^{5}r^{5}(u^{t})^{2}\hat{B}^{8}\nonumber\\
&-4\hat{a}^{3}M^{2}r^{5}(u^{t})^{2}\hat{B}^{8}+4\hat{a}^{5}Mr^{4}(u^{t})^{2}\hat{B}^{8}+\hat{a}^{6}r^{5}u^{\phi}u^{t}\hat{B}^{8}\nonumber\\
&+8\hat{a}^{4}M^{2}r^{5}u^{\phi}u^{t}\hat{B}^{8}-8\hat{a}^{6}Mr^{4}u^{\phi}u^{t}\hat{B}^{8}+8\hat{a}^{3}M^{2}r^{5}(u^{\phi})^{2}\hat{B}^{6}\nonumber\\
&-22\hat{a}^{5}Mr^{4}(u^{\phi})^{2}\hat{B}^{6}-6\hat{a}^{7}Mr^{2}(u^{\phi})^{2}\hat{B}^{6}+4\hat{a}^{3}r^{5}(u^{t})^{2}\hat{B}^{6}\nonumber\\
&+4\hat{a}M^{2}r^{5}(u^{t})^{2}\hat{B}^{6}-12\hat{a}^{3}Mr^{4}(u^{t})^{2}\hat{B}^{6}-6\hat{a}^{5}Mr^{2}(u^{t})^{2}\hat{B}^{6}\nonumber\\
&-5\hat{a}^{4}r^{5}u^{\phi}u^{t}\hat{B}^{6}-12\hat{a}^{2}M^{2}r^{5}u^{\phi}u^{t}\hat{B}^{6}+34\hat{a}^{4}Mr^{4}u^{\phi}u^{t}\hat{B}^{6}\nonumber\\
&+12\hat{a}^{6}Mr^{2}u^{\phi}u^{t}\hat{B}^{6}-4\hat{a}M^{2}r^{5}(u^{\phi})^{2}\hat{B}^{4}+38\hat{a}^{3}Mr^{4}(u^{\phi})^{2}\hat{B}^{4}\nonumber\\
&+12\hat{a}^{5}Mr^{2}(u^{\phi})^{2}\hat{B}^{4}-6\hat{a}^{7}M(u^{\phi})^{2}\hat{B}^{4}-4\hat{a}r^{5}(u^{t})^{2}\hat{B}^{4}\nonumber\\
&+8\hat{a}Mr^{4}(u^{t})^{2}\hat{B}^{4}+18\hat{a}^{3}Mr^{2}(u^{t})^{2}\hat{B}^{4}-6\hat{a}^{5}M(u^{t})^{2}\hat{B}^{4}\nonumber\\
&+8\hat{a}^{2}r^{5}u^{\phi}u^{t}\hat{B}^{4}+4M^{2}r^{5}u^{\phi}u^{t}\hat{B}^{4}-46\hat{a}^{2}Mr^{4}u^{\phi}u^{t}\hat{B}^{4}\nonumber\\
&-30\hat{a}^{4}Mr^{2}u^{\phi}u^{t}\hat{B}^{4}+12\hat{a}^{6}Mu^{\phi}u^{t}\hat{B}^{4}-20\hat{a}Mr^{4}(u^{\phi})^{2}\hat{B}^{2}\nonumber\\
&+6\hat{a}^{3}Mr^{2}(u^{\phi})^{2}\hat{B}^{2}+18\hat{a}^{5}M(u^{\phi})^{2}\hat{B}^{2}-12\hat{a}Mr^{2}(u^{t})^{2}\hat{B}^{2}\nonumber\\
&+18\hat{a}^{3}M(u^{t})^{2}\hat{B}^{2}-4r^{5}u^{\phi}u^{t}\hat{B}^{2}+20Mr^{4}u^{\phi}u^{t}\hat{B}^{2}\nonumber\\
&+6\hat{a}^{2}Mr^{2}u^{\phi}u^{t}\hat{B}^{2}-36\hat{a}^{4}Mu^{\phi}u^{t}\hat{B}^{2}-12\hat{a}Mr^{2}(u^{\phi})^{2}\nonumber\\
&-12\hat{a}^{3}M(u^{\phi})^{2}-12\hat{a}M(u^{t})^{2}+12Mr^{2}u^{\phi}u^{t}\nonumber\\
&+24\hat{a}^{2}Mu^{\phi}u^{t}.
\label{AS}
\end{align}

\begin{align}
\mathcal A_{p_{4a}}={}&\hat{B}^{14}\bigl[4\hat{a}^{6}M^{3}r^{10}(u^{\phi})^{2}-\hat{a}^{8}Mr^{10}(u^{\phi})^{2}-4\hat{a}^{8}M^{2}r^{9}(u^{\phi})^{2}\nonumber\\
&-\hat{a}^{10}Mr^{8}(u^{\phi})^{2}+4\hat{a}^{4}M^{3}r^{10}(u^{t})^{2}+\hat{a}^{6}Mr^{10}(u^{t})^{2}-4\hat{a}^{6}\nonumber\\
&\times M^{2}r^{9}(u^{t})^{2}-\hat{a}^{8}Mr^{8}(u^{t})^{2}-8\hat{a}^{5}M^{3}r^{10}u^{\phi}u^{t}+8\hat{a}^{7}M^{2}r^{9}\nonumber\\
&\times u^{\phi}u^{t}+2\hat{a}^{9}Mr^{8}u^{\phi}u^{t}\bigr]+\hat{B}^{12}\bigl[-8\hat{a}^{4}M^{3}r^{10}(u^{\phi})^{2}+9\hat{a}^{6}M\nonumber\\
&\times r^{10}(u^{\phi})^{2}+16\hat{a}^{6}M^{2}r^{9}(u^{\phi})^{2}+24\hat{a}^{6}M^{3}r^{8}(u^{\phi})^{2}+19\hat{a}^{8}\nonumber\\
&\times Mr^{8}(u^{\phi})^{2}-24\hat{a}^{8}M^{2}r^{7}(u^{\phi})^{2}+10\hat{a}^{10}Mr^{6}(u^{\phi})^{2}-8\hat{a}^{2}\nonumber\\
&\times M^{3}r^{10}(u^{t})^{2}-5\hat{a}^{4}Mr^{10}(u^{t})^{2}+16\hat{a}^{4}M^{2}r^{9}(u^{t})^{2}+24\hat{a}^{4}\nonumber\\
&\times M^{3}r^{8}(u^{t})^{2}+11\hat{a}^{6}Mr^{8}(u^{t})^{2}-24\hat{a}^{6}M^{2}r^{7}(u^{t})^{2}+10\hat{a}^{8}\nonumber\\
&\times Mr^{6}(u^{t})^{2}+16\hat{a}^{3}M^{3}r^{10}u^{\phi}u^{t}-32\hat{a}^{5}M^{2}r^{9}u^{\phi}u^{t}-48\hat{a}^{5}\nonumber\\
&\times M^{3}r^{8}u^{\phi}u^{t}-30\hat{a}^{7}Mr^{8}u^{\phi}u^{t}+48\hat{a}^{7}M^{2}r^{7}u^{\phi}u^{t}-20\hat{a}^{9}M\nonumber\\
&\times r^{6}u^{\phi}u^{t}\bigr]+\hat{B}^{10}\bigl[4\hat{a}^{2}M^{3}r^{10}(u^{\phi})^{2}-28\hat{a}^{4}Mr^{10}(u^{\phi})^{2}-20\nonumber\\
&\times \hat{a}^{4}M^{2}r^{9}(u^{\phi})^{2}-48\hat{a}^{4}M^{3}r^{8}(u^{\phi})^{2}-64\hat{a}^{6}Mr^{8}(u^{\phi})^{2}+96\nonumber\\
&\times \hat{a}^{6}M^{2}r^{7}(u^{\phi})^{2}+48\hat{a}^{6}M^{3}r^{6}(u^{\phi})^{2}+2\hat{a}^{8}Mr^{6}(u^{\phi})^{2}-48\nonumber\\
&\times \hat{a}^{8}M^{2}r^{5}(u^{\phi})^{2}+38\hat{a}^{10}Mr^{4}(u^{\phi})^{2}+4M^{3}r^{10}(u^{t})^{2}+8\hat{a}^{2}\nonumber\\
&\times Mr^{10}(u^{t})^{2}-20\hat{a}^{2}M^{2}r^{9}(u^{t})^{2}-48\hat{a}^{2}M^{3}r^{8}(u^{t})^{2}-38\hat{a}^{4}\nonumber\\
&\times Mr^{8}(u^{t})^{2}+96\hat{a}^{4}M^{2}r^{7}(u^{t})^{2}+48\hat{a}^{4}M^{3}r^{6}(u^{t})^{2}-38\hat{a}^{6}\nonumber\\
&\times Mr^{6}(u^{t})^{2}-48\hat{a}^{6}M^{2}r^{5}(u^{t})^{2}+38\hat{a}^{8}Mr^{4}(u^{t})^{2}-8\hat{a}M^{3}\nonumber\\
&\times r^{10}u^{\phi}u^{t}+40\hat{a}^{3}M^{2}r^{9}u^{\phi}u^{t}+96\hat{a}^{3}M^{3}r^{8}u^{\phi}u^{t}+116\hat{a}^{5}M\nonumber\\
&\times r^{8}u^{\phi}u^{t}-192\hat{a}^{5}M^{2}r^{7}u^{\phi}u^{t}-96\hat{a}^{5}M^{3}r^{6}u^{\phi}u^{t}+36\hat{a}^{7}M\nonumber\\
&\times r^{6}u^{\phi}u^{t}+96\hat{a}^{7}M^{2}r^{5}u^{\phi}u^{t}-76\hat{a}^{9}Mr^{4}u^{\phi}u^{t}\bigr].
\label{AQ1}
\end{align}
\begin{align}
\mathcal A_{p_{4b}}={}&\hat{B}^{8}\bigl[36\hat{a}^{2}Mr^{10}(u^{\phi})^{2}+8\hat{a}^{2}M^{2}r^{9}(u^{\phi})^{2}+24\hat{a}^{2}M^{3}r^{8}(u^{\phi})^{2}\nonumber\\
&+46\hat{a}^{4}Mr^{8}(u^{\phi})^{2}-120\hat{a}^{4}M^{2}r^{7}(u^{\phi})^{2}-96\hat{a}^{4}M^{3}r^{6}(u^{\phi})^{2}\nonumber\\
&-164\hat{a}^{6}Mr^{6}(u^{\phi})^{2}+192\hat{a}^{6}M^{2}r^{5}(u^{\phi})^{2}+40\hat{a}^{6}M^{3}r^{4}(u^{\phi})^{2}\nonumber\\
&-132\hat{a}^{8}Mr^{4}(u^{\phi})^{2}-40\hat{a}^{8}M^{2}r^{3}(u^{\phi})^{2}+42\hat{a}^{10}Mr^{2}(u^{\phi})^{2}\nonumber\\
&-4Mr^{10}(u^{t})^{2}+8M^{2}r^{9}(u^{t})^{2}+24M^{3}r^{8}(u^{t})^{2}+52\hat{a}^{2}Mr^{8}\nonumber\\
&\times (u^{t})^{2}-120\hat{a}^{2}M^{2}r^{7}(u^{t})^{2}-96\hat{a}^{2}M^{3}r^{6}(u^{t})^{2}+20\hat{a}^{4}Mr^{6}\nonumber\\
&\times (u^{t})^{2}+192\hat{a}^{4}M^{2}r^{5}(u^{t})^{2}+40\hat{a}^{4}M^{3}r^{4}(u^{t})^{2}-180\hat{a}^{6}M\nonumber\\
&\times r^{4}(u^{t})^{2}-40\hat{a}^{6}M^{2}r^{3}(u^{t})^{2}+42\hat{a}^{8}Mr^{2}(u^{t})^{2}-16\hat{a}M^{2}r^{9}\nonumber\\
&\times u^{\phi}u^{t}-48\hat{a}M^{3}r^{8}u^{\phi}u^{t}-168\hat{a}^{3}Mr^{8}u^{\phi}u^{t}+240\hat{a}^{3}M^{2}r^{7}\nonumber\\
&\times u^{\phi}u^{t}+192\hat{a}^{3}M^{3}r^{6}u^{\phi}u^{t}+160\hat{a}^{5}Mr^{6}u^{\phi}u^{t}-384\hat{a}^{5}M^{2}\nonumber\\
&\times r^{5}u^{\phi}u^{t}-80\hat{a}^{5}M^{3}r^{4}u^{\phi}u^{t}+312\hat{a}^{7}Mr^{4}u^{\phi}u^{t}+80\hat{a}^{7}M^{2}\nonumber\\
&\times r^{3}u^{\phi}u^{t}-84\hat{a}^{9}Mr^{2}u^{\phi}u^{t}\bigr]+\hat{B}^{6}\bigl[-16Mr^{10}(u^{\phi})^{2}+56\hat{a}^{2}\nonumber\\
&\times Mr^{8}(u^{\phi})^{2}+48\hat{a}^{2}M^{2}r^{7}(u^{\phi})^{2}+48\hat{a}^{2}M^{3}r^{6}(u^{\phi})^{2}+296\nonumber\\
&\times \hat{a}^{4}Mr^{6}(u^{\phi})^{2}-240\hat{a}^{4}M^{2}r^{5}(u^{\phi})^{2}-80\hat{a}^{4}M^{3}r^{4}(u^{\phi})^{2}\nonumber\\
&+20\hat{a}^{6}Mr^{4}(u^{\phi})^{2}+160\hat{a}^{6}M^{2}r^{3}(u^{\phi})^{2}+12\hat{a}^{6}M^{3}r^{2}(u^{\phi})^{2}\nonumber\\
&-189\hat{a}^{8}Mr^{2}(u^{\phi})^{2}+15\hat{a}^{10}M(u^{\phi})^{2}-12\hat{a}^{8}M^{2}r(u^{\phi})^{2}-24\nonumber\\
&\times Mr^{8}(u^{t})^{2}+48M^{2}r^{7}(u^{t})^{2}+48M^{3}r^{6}(u^{t})^{2}+56\hat{a}^{2}Mr^{6}\nonumber\\
&\times (u^{t})^{2}-240\hat{a}^{2}M^{2}r^{5}(u^{t})^{2}-80\hat{a}^{2}M^{3}r^{4}(u^{t})^{2}+254\hat{a}^{4}M\nonumber\\
&\times r^{4}(u^{t})^{2}+160\hat{a}^{4}M^{2}r^{3}(u^{t})^{2}+12\hat{a}^{4}M^{3}r^{2}(u^{t})^{2}-207\hat{a}^{6}\nonumber\\
&\times Mr^{2}(u^{t})^{2}+15\hat{a}^{8}M(u^{t})^{2}-12\hat{a}^{6}M^{2}r(u^{t})^{2}+80\hat{a}Mr^{8}\nonumber\\
&\times u^{\phi}u^{t}-96\hat{a}M^{2}r^{7}u^{\phi}u^{t}-96\hat{a}M^{3}r^{6}u^{\phi}u^{t}-432\hat{a}^{3}Mr^{6}\nonumber\\
&\times u^{\phi}u^{t}+480\hat{a}^{3}M^{2}r^{5}u^{\phi}u^{t}+160\hat{a}^{3}M^{3}r^{4}u^{\phi}u^{t}-268\hat{a}^{5}M\nonumber\\
&\times r^{4}u^{\phi}u^{t}-320\hat{a}^{5}M^{2}r^{3}u^{\phi}u^{t}-24\hat{a}^{5}M^{3}r^{2}u^{\phi}u^{t}+396\hat{a}^{7}M\nonumber\\
&\times r^{2}u^{\phi}u^{t}-30\hat{a}^{9}Mu^{\phi}u^{t}+24\hat{a}^{7}M^{2}ru^{\phi}u^{t}\bigr].
\label{AQ2}
\end{align}
\begin{align}
\mathcal A_{p_{4c}}={}&\hat{B}^{4}\bigl[-56Mr^{8}(u^{\phi})^{2}-80\hat{a}^{2}Mr^{6}(u^{\phi})^{2}+96\hat{a}^{2}M^{2}r^{5}(u^{\phi})^{2}\nonumber\\
&+40\hat{a}^{2}M^{3}r^{4}(u^{\phi})^{2}+282\hat{a}^{4}Mr^{4}(u^{\phi})^{2}-200\hat{a}^{4}M^{2}r^{3}(u^{\phi})^{2}\nonumber\\
&-24\hat{a}^{4}M^{3}r^{2}(u^{\phi})^{2}+231\hat{a}^{6}Mr^{2}(u^{\phi})^{2}-75\hat{a}^{8}M(u^{\phi})^{2}+48\nonumber\\
&\times \hat{a}^{6}M^{2}r(u^{\phi})^{2}-48Mr^{6}(u^{t})^{2}+96M^{2}r^{5}(u^{t})^{2}+40M^{3}r^{4}\nonumber\\
&\times (u^{t})^{2}-72\hat{a}^{2}Mr^{4}(u^{t})^{2}-200\hat{a}^{2}M^{2}r^{3}(u^{t})^{2}-24\hat{a}^{2}M^{3}r^{2}\nonumber\\
&\times (u^{t})^{2}+321\hat{a}^{4}Mr^{2}(u^{t})^{2}-75\hat{a}^{6}M(u^{t})^{2}+48\hat{a}^{4}M^{2}r(u^{t})^{2}\nonumber\\
&+256\hat{a}Mr^{6}u^{\phi}u^{t}-192\hat{a}M^{2}r^{5}u^{\phi}u^{t}-80\hat{a}M^{3}r^{4}u^{\phi}u^{t}-240\nonumber\\
&\times \hat{a}^{3}Mr^{4}u^{\phi}u^{t}+400\hat{a}^{3}M^{2}r^{3}u^{\phi}u^{t}+48\hat{a}^{3}M^{3}r^{2}u^{\phi}u^{t}-552\nonumber\\
&\times \hat{a}^{5}Mr^{2}u^{\phi}u^{t}+150\hat{a}^{7}Mu^{\phi}u^{t}-96\hat{a}^{5}M^{2}ru^{\phi}u^{t}\bigr]+\hat{B}^{2}\bigl[-64\nonumber\\
&\times Mr^{6}(u^{\phi})^{2}-184\hat{a}^{2}Mr^{4}(u^{\phi})^{2}+80\hat{a}^{2}M^{2}r^{3}(u^{\phi})^{2}+12\hat{a}^{2}\nonumber\\
&\times M^{3}r^{2}(u^{\phi})^{2}+120\hat{a}^{6}M(u^{\phi})^{2}-60\hat{a}^{4}M^{2}r(u^{\phi})^{2}-40Mr^{4}\nonumber\\
&\times (u^{t})^{2}+80M^{2}r^{3}(u^{t})^{2}+12M^{3}r^{2}(u^{t})^{2}-144\hat{a}^{2}Mr^{2}(u^{t})^{2}\nonumber\\
&+120\hat{a}^{4}M(u^{t})^{2}-60\hat{a}^{2}M^{2}r(u^{t})^{2}+272\hat{a}Mr^{4}u^{\phi}u^{t}-160\nonumber\\
&\times \hat{a}M^{2}r^{3}u^{\phi}u^{t}-24\hat{a}M^{3}r^{2}u^{\phi}u^{t}+144\hat{a}^{3}Mr^{2}u^{\phi}u^{t}-240\nonumber\\
&\times \hat{a}^{5}Mu^{\phi}u^{t}+120\hat{a}^{3}M^{2}ru^{\phi}u^{t}\bigr]-24Mr^{4}(u^{\phi})^{2}-84\hat{a}^{2}M\nonumber\\
&\times r^{2}(u^{\phi})^{2}-60\hat{a}^{4}M(u^{\phi})^{2}+24\hat{a}^{2}M^{2}r(u^{\phi})^{2}-12Mr^{2}(u^{t})^{2}\nonumber\\
&-60\hat{a}^{2}M(u^{t})^{2}+24M^{2}r(u^{t})^{2}+96\hat{a}Mr^{2}u^{\phi}u^{t}+120\hat{a}^{3}M\nonumber\\
&\times u^{\phi}u^{t}-48\hat{a}M^{2}ru^{\phi}u^{t}.
\label{AQ3}
\end{align}

\allowdisplaybreaks[4]
\section{Explicit form of the coefficient \texorpdfstring{$\chi_0$}{chi0}}
\label{app:chi0}

The functions entering Eq.~\eqref{eq:chi0KBR} are
\begin{align}
\mathcal{P}_0={}&\hat{B}^{16}(8\hat{a}^{8}M^{3}r^{11}+2\hat{a}^{10}Mr^{11}-12\hat{a}^{10}M^{2}r^{10}-\hat{a}^{12}r^{10}\nonumber\\
&+6\hat{a}^{12}Mr^{9}-\hat{a}^{14}r^{8})+\hat{B}^{14}(-48\hat{a}^{6}M^{3}r^{11}-18\hat{a}^{8}Mr^{11}\nonumber\\
&+92\hat{a}^{8}M^{2}r^{10}+10\hat{a}^{10}r^{10}+24\hat{a}^{8}M^{3}r^{9}-48\hat{a}^{10}Mr^{9}\nonumber\\
&-28\hat{a}^{10}M^{2}r^{8}+9\hat{a}^{12}r^{8}+8\hat{a}^{12}Mr^{7})+\hat{B}^{12}(104\hat{a}^{4}M^{3}r^{11}\nonumber\\
&+64\hat{a}^{6}Mr^{11}-272\hat{a}^{6}M^{2}r^{10}-40\hat{a}^{8}r^{10}-144\hat{a}^{6}M^{3}r^{9}\nonumber\\
&+138\hat{a}^{8}Mr^{9}+220\hat{a}^{8}M^{2}r^{8}-30\hat{a}^{10}r^{8}+24\hat{a}^{8}M^{3}r^{7}\nonumber\\
&-66\hat{a}^{10}Mr^{7}-24\hat{a}^{10}M^{2}r^{6}+2\hat{a}^{12}Mr^{5})+\hat{B}^{10}(-96\hat{a}^{2}M^{3}r^{11}\nonumber\\
&-112\hat{a}^{4}Mr^{11}+384\hat{a}^{4}M^{2}r^{10}+80\hat{a}^{6}r^{10}+312\hat{a}^{4}M^{3}r^{9}\nonumber\\
&-144\hat{a}^{6}Mr^{9}-672\hat{a}^{6}M^{2}r^{8}+40\hat{a}^{8}r^{8}-144\hat{a}^{6}M^{3}r^{7}\nonumber\\
&+202\hat{a}^{8}Mr^{7}+192\hat{a}^{8}M^{2}r^{6}+8\hat{a}^{8}M^{3}r^{5}-16\hat{a}^{10}Mr^{5}\nonumber\\
&-8\hat{a}^{10}M^{2}r^{4})+\hat{B}^{8}(32M^{3}r^{11}+96\hat{a}^{2}Mr^{11}-256\hat{a}^{2}M^{2}r^{10}\nonumber\\
&-80\hat{a}^{4}r^{10}-288\hat{a}^{2}M^{3}r^{9}-48\hat{a}^{4}Mr^{9}+992\hat{a}^{4}M^{2}r^{8}\nonumber\\
&+312\hat{a}^{4}M^{3}r^{7}-256\hat{a}^{6}Mr^{7}-600\hat{a}^{6}M^{2}r^{6}-48\hat{a}^{6}M^{3}r^{5}\nonumber\\
&+46\hat{a}^{8}Mr^{5}+64\hat{a}^{8}M^{2}r^{4})+\hat{B}^{6}(-32Mr^{11}+64M^{2}r^{10}\nonumber\\
&+32\hat{a}^{2}r^{10}+96M^{3}r^{9}+192\hat{a}^{2}Mr^{9}-704\hat{a}^{2}M^{2}r^{8}-48\hat{a}^{4}r^{8}\nonumber\\
&-288\hat{a}^{2}M^{3}r^{7}+48\hat{a}^{4}Mr^{7}+912\hat{a}^{4}M^{2}r^{6}+104\hat{a}^{4}M^{3}r^{5}\nonumber\\
&-48\hat{a}^{6}Mr^{5}-200\hat{a}^{6}M^{2}r^{4})+\hat{B}^{4}(-96Mr^{9}+192M^{2}r^{8}\nonumber\\
&+32\hat{a}^{2}r^{8}+96M^{3}r^{7}+160\hat{a}^{2}Mr^{7}-672\hat{a}^{2}M^{2}r^{6}\nonumber\\
&-96\hat{a}^{2}M^{3}r^{5}-16\hat{a}^{4}Mr^{5}+304\hat{a}^{4}M^{2}r^{4})+\hat{B}^{2}(-96Mr^{7}\nonumber\\
&+192M^{2}r^{6}+32M^{3}r^{5}+64\hat{a}^{2}Mr^{5}-224\hat{a}^{2}M^{2}r^{4})\nonumber\\
&-32Mr^{5}+64M^{2}r^{4}.
\label{eq:P0}
\end{align}
\begin{align}
\mathcal{S}_0={}&\hat{B}^{16}(\hat{a}^{11}r^{10}+16\hat{a}^{7}M^{4}r^{10}+8\hat{a}^{9}M^{2}r^{10}-24\hat{a}^{9}M^{3}r^{9}\nonumber\\
&-6\hat{a}^{11}Mr^{9}+12\hat{a}^{11}M^{2}r^{8}-2\hat{a}^{13}Mr^{7})+\hat{B}^{14}(-10\hat{a}^{9}r^{10}\nonumber\\
&-64\hat{a}^{5}M^{4}r^{10}-56\hat{a}^{7}M^{2}r^{10}+144\hat{a}^{7}M^{3}r^{9}+54\hat{a}^{9}Mr^{9}\nonumber\\
&+\hat{a}^{11}r^{8}+16\hat{a}^{7}M^{4}r^{8}-88\hat{a}^{9}M^{2}r^{8}+8\hat{a}^{9}M^{3}r^{7}+20\hat{a}^{11}Mr^{7}\nonumber\\
&-12\hat{a}^{11}M^{2}r^{6}+4\hat{a}^{13}Mr^{5})+\hat{B}^{12}(40\hat{a}^{7}r^{10}+80\hat{a}^{3}M^{4}r^{10}\nonumber\\
&+144\hat{a}^{5}M^{2}r^{10}-312\hat{a}^{5}M^{3}r^{9}-192\hat{a}^{7}Mr^{9}-10\hat{a}^{9}r^{8}\nonumber\\
&-64\hat{a}^{5}M^{4}r^{8}+244\hat{a}^{7}M^{2}r^{8}-48\hat{a}^{7}M^{3}r^{7}-82\hat{a}^{9}Mr^{7}\nonumber\\
&+96\hat{a}^{9}M^{2}r^{6}+56\hat{a}^{9}M^{3}r^{5}-22\hat{a}^{11}Mr^{5}-44\hat{a}^{11}M^{2}r^{4}\nonumber\\
&+6\hat{a}^{13}Mr^{3})+\hat{B}^{10}(-80\hat{a}^{5}r^{10}-32\hat{a}M^{4}r^{10}-160\hat{a}^{3}M^{2}r^{10}\nonumber\\
&+288\hat{a}^{3}M^{3}r^{9}+336\hat{a}^{5}Mr^{9}+40\hat{a}^{7}r^{8}+80\hat{a}^{3}M^{4}r^{8}\nonumber\\
&-312\hat{a}^{5}M^{2}r^{8}+104\hat{a}^{5}M^{3}r^{7}+176\hat{a}^{7}Mr^{7}-300\hat{a}^{7}M^{2}r^{6}\nonumber\\
&-336\hat{a}^{7}M^{3}r^{5}+2\hat{a}^{9}Mr^{5}+352\hat{a}^{9}M^{2}r^{4}+24\hat{a}^{9}M^{3}r^{3}\nonumber\\
&-48\hat{a}^{11}Mr^{3}-20\hat{a}^{11}M^{2}r^{2})+\hat{B}^{8}(80\hat{a}^{3}r^{10}+64\hat{a}M^{2}r^{10}\nonumber\\
&-96\hat{a}M^{3}r^{9}-288\hat{a}^{3}Mr^{9}-80\hat{a}^{5}r^{8}-32\hat{a}M^{4}r^{8}\nonumber\\
&+176\hat{a}^{3}M^{2}r^{8}-96\hat{a}^{3}M^{3}r^{7}-208\hat{a}^{5}Mr^{7}+456\hat{a}^{5}M^{2}r^{6}\nonumber\\
&+728\hat{a}^{5}M^{3}r^{5}+224\hat{a}^{7}Mr^{5}-1100\hat{a}^{7}M^{2}r^{4}-144\hat{a}^{7}M^{3}r^{3}\nonumber\\
&+138\hat{a}^{9}Mr^{3}+160\hat{a}^{9}M^{2}r^{2})+\hat{B}^{6}(-32\hat{a}r^{10}+96\hat{a}Mr^{9}\nonumber\\
&+80\hat{a}^{3}r^{8}-32\hat{a}M^{2}r^{8}+32\hat{a}M^{3}r^{7}+128\hat{a}^{3}Mr^{7}\nonumber\\
&-336\hat{a}^{3}M^{2}r^{6}-672\hat{a}^{3}M^{3}r^{5}-592\hat{a}^{5}Mr^{5}+1672\hat{a}^{5}M^{2}r^{4}\nonumber\\
&+312\hat{a}^{5}M^{3}r^{3}-144\hat{a}^{7}Mr^{3}-500\hat{a}^{7}M^{2}r^{2})+\hat{B}^{4}(-32\hat{a}r^{8}\nonumber\\
&-32\hat{a}Mr^{7}+96\hat{a}M^{2}r^{6}+224\hat{a}M^{3}r^{5}+608\hat{a}^{3}Mr^{5}\nonumber\\
&-1232\hat{a}^{3}M^{2}r^{4}-288\hat{a}^{3}M^{3}r^{3}-48\hat{a}^{5}Mr^{3}+760\hat{a}^{5}M^{2}r^{2})\nonumber\\
&+\hat{B}^{2}(-224\hat{a}Mr^{5}+352\hat{a}M^{2}r^{4}+96\hat{a}M^{3}r^{3}+192\hat{a}^{3}Mr^{3}\nonumber\\
&-560\hat{a}^{3}M^{2}r^{2})-96\hat{a}Mr^{3}+160\hat{a}M^{2}r^{2}.
\label{eq:S0}
\end{align}
\begin{equation}
\mathcal{N}_0=\mathcal{N}_1+\mathcal{N}_2+\mathcal{N}_3+\mathcal{N}_4 .
\label{eq:K0_split}
\end{equation}
\begin{align*}
\mathcal{N}_1={}&\hat{B}^{18}(16\hat{a}^{6}M^{5}r^{11}+8\hat{a}^{8}M^{3}r^{11}+\hat{a}^{10}Mr^{11}-16\hat{a}^{8}M^{4}r^{10}\\
&+\hat{a}^{12}r^{10}-8\hat{a}^{10}M^{3}r^{9}-6\hat{a}^{12}Mr^{9}+8\hat{a}^{12}M^{2}r^{8}-\hat{a}^{14}M\\
&\times r^{7})+\hat{B}^{16}(-48\hat{a}^{4}M^{5}r^{11}-48\hat{a}^{6}M^{3}r^{11}-9\hat{a}^{8}Mr^{11}+96\\
&\times \hat{a}^{6}M^{4}r^{10}+8\hat{a}^{8}M^{2}r^{10}-10\hat{a}^{10}r^{10}+96\hat{a}^{6}M^{5}r^{9}+80\hat{a}^{8}\\
&\times M^{3}r^{9}+60\hat{a}^{10}Mr^{9}-176\hat{a}^{8}M^{4}r^{8}-104\hat{a}^{10}M^{2}r^{8}+\hat{a}^{12}\\
&\times r^{8}+164\hat{a}^{10}M^{3}r^{7}+26\hat{a}^{12}Mr^{7}-72\hat{a}^{12}M^{2}r^{6}+11\\
&\times \hat{a}^{14}Mr^{5})+\hat{B}^{14}(48\hat{a}^{2}M^{5}r^{11}+104\hat{a}^{4}M^{3}r^{11}+32\hat{a}^{6}M\\
&\times r^{11}-208\hat{a}^{4}M^{4}r^{10}-56\hat{a}^{6}M^{2}r^{10}+40\hat{a}^{8}r^{10}-288\hat{a}^{4}M^{5}\\
&\times r^{9}-296\hat{a}^{6}M^{3}r^{9}-246\hat{a}^{8}Mr^{9}+896\hat{a}^{6}M^{4}r^{8}+528\hat{a}^{8}M^{2}\\
&\times r^{8}-10\hat{a}^{10}r^{8}+192\hat{a}^{6}M^{5}r^{7}-984\hat{a}^{8}M^{3}r^{7}-173\hat{a}^{10}M\\
&\times r^{7}-384\hat{a}^{8}M^{4}r^{6})
\end{align*}
\begin{align*}
\mathcal{N}_2={}&\hat{B}^{14}(480\hat{a}^{10}M^{2}r^{6}+428\hat{a}^{10}M^{3}r^{5}-40\hat{a}^{12}Mr^{5}-200\hat{a}^{12}M^{2}\\
&\times r^{4}+27\hat{a}^{14}Mr^{3})+\hat{B}^{12}(-16M^{5}r^{11}-96\hat{a}^{2}M^{3}r^{11}-56\hat{a}^{4}\\
&\times Mr^{11}+192\hat{a}^{2}M^{4}r^{10}+144\hat{a}^{4}M^{2}r^{10}-80\hat{a}^{6}r^{10}+288\\
&\times \hat{a}^{2}M^{5}r^{9}+512\hat{a}^{4}M^{3}r^{9}+528\hat{a}^{6}Mr^{9}-1648\hat{a}^{4}M^{4}r^{8}\\
&-1360\hat{a}^{6}M^{2}r^{8}+40\hat{a}^{8}r^{8}-576\hat{a}^{4}M^{5}r^{7}+2132\hat{a}^{6}M^{3}r^{7}\\
&+492\hat{a}^{8}Mr^{7}+1920\hat{a}^{6}M^{4}r^{6}-1032\hat{a}^{8}M^{2}r^{6}+160\hat{a}^{6}M^{5}r^{5}\\
&-2680\hat{a}^{8}M^{3}r^{5}-169\hat{a}^{10}Mr^{5}-320\hat{a}^{8}M^{4}r^{4}+1520\hat{a}^{10}M^{2}\\
&\times r^{4}+364\hat{a}^{10}M^{3}r^{3}-192\hat{a}^{12}Mr^{3}-168\hat{a}^{12}M^{2}r^{2}+15\hat{a}^{14}\\
&\times Mr)+\hat{B}^{10}(32M^{3}r^{11}+48\hat{a}^{2}Mr^{11}-64M^{4}r^{10}-160\hat{a}^{2}\\
&\times M^{2}r^{10}+80\hat{a}^{4}r^{10}-96M^{5}r^{9}-416\hat{a}^{2}M^{3}r^{9}-624\hat{a}^{4}Mr^{9}\\
&+1312\hat{a}^{2}M^{4}r^{8}+1888\hat{a}^{4}M^{2}r^{8})
\end{align*}
\begin{align*}
\mathcal{N}_3={}&\hat{B}^{10}(-80\hat{a}^{6}r^{8}+576\hat{a}^{2}M^{5}r^{7}-1968\hat{a}^{4}M^{3}r^{7}-616\hat{a}^{6}M\\
&\times r^{7}-3456\hat{a}^{4}M^{4}r^{6}+336\hat{a}^{6}M^{2}r^{6}-480\hat{a}^{4}M^{5}r^{5}+6236\\
&\times \hat{a}^{6}M^{3}r^{5}+1182\hat{a}^{8}Mr^{5}+1600\hat{a}^{6}M^{4}r^{4}-4360\hat{a}^{8}M^{2}\\
&\times r^{4}+48\hat{a}^{6}M^{5}r^{3}-2320\hat{a}^{8}M^{3}r^{3}+408\hat{a}^{10}Mr^{3}-48\hat{a}^{12}\\
&\times M^{2}-96\hat{a}^{8}M^{4}r^{2}+1320\hat{a}^{10}M^{2}r^{2}+108\hat{a}^{10}M^{3}r-120\\
&\times \hat{a}^{12}Mr)+\hat{B}^{8}(-16Mr^{11}+64M^{2}r^{10}-32\hat{a}^{2}r^{10}+128\\
&\times M^{3}r^{9}+384\hat{a}^{2}Mr^{9}-384M^{4}r^{8}-1344\hat{a}^{2}M^{2}r^{8}+80\hat{a}^{4}\\
&\times r^{8}-192M^{5}r^{7}+656\hat{a}^{2}M^{3}r^{7}+160\hat{a}^{4}Mr^{7}+2688\hat{a}^{2}M^{4}\\
&\times r^{6}+1632\hat{a}^{4}M^{2}r^{6}+480\hat{a}^{2}M^{5}r^{5}-6592\hat{a}^{4}M^{3}r^{5}-2456\\
&\times \hat{a}^{6}Mr^{5}-2880\hat{a}^{4}M^{4}r^{4}+5600\hat{a}^{6}M^{2}r^{4}-144\hat{a}^{4}M^{5}r^{3}\\
&+5548\hat{a}^{6}M^{3}r^{3}+93\hat{a}^{8}Mr^{3}+384\hat{a}^{10}M^{2}+480\hat{a}^{6}M^{4}r^{2}\\
&-4008\hat{a}^{8}M^{2}r^{2}-696\hat{a}^{8}M^{3}r+345\hat{a}^{10}Mr)+\hat{B}^{6}(-96Mr^{9}\\
&+384M^{2}r^{8}-32\hat{a}^{2}r^{8})
\end{align*}
\begin{align*}
\mathcal{N}_4={}&\hat{B}^{6}(304\hat{a}^{2}Mr^{7}-768M^{4}r^{6}-2112\hat{a}^{2}M^{2}r^{6}-160M^{5}\\
&\times r^{5}+3056\hat{a}^{2}M^{3}r^{5}+2096\hat{a}^{4}Mr^{5}+2240\hat{a}^{2}M^{4}r^{4}-2560\\
&\times \hat{a}^{4}M^{2}r^{4}+144\hat{a}^{2}M^{5}r^{3}-6136\hat{a}^{4}M^{3}r^{3}-1464\hat{a}^{6}M\\
&\times r^{3}-1200\hat{a}^{8}M^{2}-864\hat{a}^{4}M^{4}r^{2}+5784\hat{a}^{6}M^{2}r^{2}+1692\\
&\times \hat{a}^{6}M^{3}r-360\hat{a}^{8}Mr)+\hat{B}^{4}(-192Mr^{7}+768M^{2}r^{6}-448\\
&\times M^{3}r^{5}-464\hat{a}^{2}Mr^{5}-640M^{4}r^{4}-640\hat{a}^{2}M^{2}r^{4}-48M^{5}\\
&\times r^{3}+3088\hat{a}^{2}M^{3}r^{3}+1848\hat{a}^{4}Mr^{3}+1824\hat{a}^{6}M^{2}+672\\
&\times \hat{a}^{2}M^{4}r^{2}-3792\hat{a}^{4}M^{2}r^{2}-1920\hat{a}^{4}M^{3}r-120\hat{a}^{6}M\\
&\times r)+\hat{B}^{2}(-160Mr^{5}+640M^{2}r^{4}-544M^{3}r^{3}-672\hat{a}^{2}M\\
&\times r^{3}-1344\hat{a}^{4}M^{2}-192M^{4}r^{2}+672\hat{a}^{2}M^{2}r^{2}+1008\hat{a}^{2}M^{3}\\
&\times r+480\hat{a}^{4}Mr)-48Mr^{3}+192M^{2}r^{2}-192M^{3}r-240\\
&\times \hat{a}^{2}Mr+384\hat{a}^{2}M^{2}.
\end{align*}
\section{Explicit form of the coefficient \texorpdfstring{$\chi_1$}{chi1}}
\label{app:chi1}

The functions entering Eq.~\eqref{eq:chi1KBR} are
\begin{align}
\mathcal{P}_1={}&\hat{B}^{16}(-32\hat{a}^{9}M^{3}r^{11}-8\hat{a}^{11}Mr^{11}+48\hat{a}^{11}M^{2}r^{10}\nonumber\\
&+4\hat{a}^{13}r^{10}-24\hat{a}^{13}Mr^{9}+4\hat{a}^{15}r^{8})+\hat{B}^{14}(192\hat{a}^{7}M^{3}r^{11}\nonumber\\
&+72\hat{a}^{9}Mr^{11}-376\hat{a}^{9}M^{2}r^{10}-42\hat{a}^{11}r^{10}-96\hat{a}^{9}M^{3}r^{9}\nonumber\\
&+204\hat{a}^{11}Mr^{9}+112\hat{a}^{11}M^{2}r^{8}-40\hat{a}^{13}r^{8}-32\hat{a}^{13}Mr^{7})\nonumber\\
&+\hat{B}^{12}(-416\hat{a}^{5}M^{3}r^{11}-256\hat{a}^{7}Mr^{11}+1144\hat{a}^{7}M^{2}r^{10}\nonumber\\
&+180\hat{a}^{9}r^{10}+576\hat{a}^{7}M^{3}r^{9}-660\hat{a}^{9}Mr^{9}-888\hat{a}^{9}M^{2}r^{8}\nonumber\\
&+158\hat{a}^{11}r^{8}-96\hat{a}^{9}M^{3}r^{7}+280\hat{a}^{11}Mr^{7}+96\hat{a}^{11}M^{2}r^{6}\nonumber\\
&-8\hat{a}^{13}Mr^{5})+\hat{B}^{10}(384\hat{a}^{3}M^{3}r^{11}+448\hat{a}^{5}Mr^{11}\nonumber\\
&-1680\hat{a}^{5}M^{2}r^{10}-400\hat{a}^{7}r^{10}-1248\hat{a}^{5}M^{3}r^{9}+960\hat{a}^{7}Mr^{9}\nonumber\\
&+2744\hat{a}^{7}M^{2}r^{8}-300\hat{a}^{9}r^{8}+576\hat{a}^{7}M^{3}r^{7}-952\hat{a}^{9}Mr^{7}\nonumber\\
&-768\hat{a}^{9}M^{2}r^{6}-32\hat{a}^{9}M^{3}r^{5}+68\hat{a}^{11}Mr^{5}+32\hat{a}^{11}M^{2}r^{4})\nonumber\\
&+\hat{B}^{8}(-128\hat{a}M^{3}r^{11}-384\hat{a}^{3}Mr^{11}+1184\hat{a}^{3}M^{2}r^{10}\nonumber\\
&+480\hat{a}^{5}r^{10}+1152\hat{a}^{3}M^{3}r^{9}-480\hat{a}^{5}Mr^{9}-4112\hat{a}^{5}M^{2}r^{8}\nonumber\\
&+240\hat{a}^{7}r^{8}-1248\hat{a}^{5}M^{3}r^{7}+1536\hat{a}^{7}Mr^{7}+2400\hat{a}^{7}M^{2}r^{6}\nonumber\\
&+192\hat{a}^{7}M^{3}r^{5}-220\hat{a}^{9}Mr^{5}-256\hat{a}^{9}M^{2}r^{4})+\hat{B}^{6}(128\hat{a}Mr^{11}\nonumber\\
&-320\hat{a}M^{2}r^{10}-288\hat{a}^{3}r^{10}-384\hat{a}M^{3}r^{9}-192\hat{a}^{3}Mr^{9}\nonumber\\
&+2976\hat{a}^{3}M^{2}r^{8}+32\hat{a}^{5}r^{8}+1152\hat{a}^{3}M^{3}r^{7}-1088\hat{a}^{5}Mr^{7}\nonumber\\
&-3648\hat{a}^{5}M^{2}r^{6}-416\hat{a}^{5}M^{3}r^{5}+320\hat{a}^{7}Mr^{5}+800\hat{a}^{7}M^{2}r^{4})\nonumber\\
&+\hat{B}^{4}(64\hat{a}r^{10}+192\hat{a}Mr^{9}-832\hat{a}M^{2}r^{8}-160\hat{a}^{3}r^{8}\nonumber\\
&-384\hat{a}M^{3}r^{7}+128\hat{a}^{3}Mr^{7}+2688\hat{a}^{3}M^{2}r^{6}+384\hat{a}^{3}M^{3}r^{5}\nonumber\\
&-160\hat{a}^{5}Mr^{5}-1216\hat{a}^{5}M^{2}r^{4})+\hat{B}^{2}(64\hat{a}r^{8}+128\hat{a}Mr^{7}\nonumber\\
&-768\hat{a}M^{2}r^{6}-128\hat{a}M^{3}r^{5}-64\hat{a}^{3}Mr^{5}+896\hat{a}^{3}M^{2}r^{4})\nonumber\\
&+64\hat{a}Mr^{5}-256\hat{a}M^{2}r^{4}.
\label{eq:P1}
\end{align}
\begin{align}
\mathcal{S}_1={}&\hat{B}^{16}(-3\hat{a}^{12}r^{10}-64\hat{a}^{8}M^{4}r^{10}-32\hat{a}^{10}M^{2}r^{10}+96\hat{a}^{10}M^{3}r^{9}\nonumber\\
&+24\hat{a}^{12}Mr^{9}-48\hat{a}^{12}M^{2}r^{8}+8\hat{a}^{14}Mr^{7})+\hat{B}^{14}(31\hat{a}^{10}r^{10}\nonumber\\
&+272\hat{a}^{6}M^{4}r^{10}+236\hat{a}^{8}M^{2}r^{10}-624\hat{a}^{8}M^{3}r^{9}\nonumber\\
&-228\hat{a}^{10}Mr^{9}-3\hat{a}^{12}r^{8}-64\hat{a}^{8}M^{4}r^{8}+376\hat{a}^{10}M^{2}r^{8}\nonumber\\
&-32\hat{a}^{10}M^{3}r^{7}-88\hat{a}^{12}Mr^{7}+48\hat{a}^{12}M^{2}r^{6}-16\hat{a}^{14}Mr^{5})\nonumber\\
&+\hat{B}^{12}(-130\hat{a}^{8}r^{10}-384\hat{a}^{4}M^{4}r^{10}-660\hat{a}^{6}M^{2}r^{10}\nonumber\\
&+1536\hat{a}^{6}M^{3}r^{9}+876\hat{a}^{8}Mr^{9}+31\hat{a}^{10}r^{8}+272\hat{a}^{6}M^{4}r^{8}\nonumber\\
&-1156\hat{a}^{8}M^{2}r^{8}+128\hat{a}^{8}M^{3}r^{7}+384\hat{a}^{10}Mr^{7}-348\hat{a}^{10}M^{2}r^{6}\nonumber\\
&-224\hat{a}^{10}M^{3}r^{5}+92\hat{a}^{12}Mr^{5}+176\hat{a}^{12}M^{2}r^{4}-24\hat{a}^{14}Mr^{3})\nonumber\\
&+\hat{B}^{10}(280\hat{a}^{6}r^{10}+208\hat{a}^{2}M^{4}r^{10}+856\hat{a}^{4}M^{2}r^{10}\nonumber\\
&-1776\hat{a}^{4}M^{3}r^{9}-1728\hat{a}^{6}Mr^{9}-130\hat{a}^{8}r^{8}-384\hat{a}^{4}M^{4}r^{8}\nonumber\\
&+1764\hat{a}^{6}M^{2}r^{8}-32\hat{a}^{6}M^{3}r^{7}-816\hat{a}^{8}Mr^{7}+912\hat{a}^{8}M^{2}r^{6}\nonumber\\
&+1328\hat{a}^{8}M^{3}r^{5}-48\hat{a}^{10}Mr^{5}-1396\hat{a}^{10}M^{2}r^{4}-96\hat{a}^{10}M^{3}r^{3}\nonumber\\
&+204\hat{a}^{12}Mr^{3}+80\hat{a}^{12}M^{2}r^{2})+\hat{B}^{8}(-320\hat{a}^{4}r^{10}-32M^{4}r^{10}\nonumber\\
&-496\hat{a}^{2}M^{2}r^{10}+960\hat{a}^{2}M^{3}r^{9}+1824\hat{a}^{4}Mr^{9}+280\hat{a}^{6}r^{8}\nonumber\\
&+208\hat{a}^{2}M^{4}r^{8}-1400\hat{a}^{4}M^{2}r^{8}-448\hat{a}^{4}M^{3}r^{7}+768\hat{a}^{6}Mr^{7}\nonumber\\
&-924\hat{a}^{6}M^{2}r^{6}-2816\hat{a}^{6}M^{3}r^{5}-732\hat{a}^{8}Mr^{5}+4304\hat{a}^{8}M^{2}r^{4}\nonumber\\
&+576\hat{a}^{8}M^{3}r^{3}-660\hat{a}^{10}Mr^{3}-640\hat{a}^{10}M^{2}r^{2})\nonumber\\
&+\hat{B}^{6}(176\hat{a}^{2}r^{10}+96M^{2}r^{10}-192M^{3}r^{9}-960\hat{a}^{2}Mr^{9}\nonumber\\
&-320\hat{a}^{4}r^{8}-32M^{4}r^{8}+560\hat{a}^{2}M^{2}r^{8}+640\hat{a}^{2}M^{3}r^{7}\nonumber\\
&-24\hat{a}^{4}M^{2}r^{6}+2480\hat{a}^{4}M^{3}r^{5}+2016\hat{a}^{6}Mr^{5}-6388\hat{a}^{6}M^{2}r^{4}\nonumber\\
&-1248\hat{a}^{6}M^{3}r^{3}+960\hat{a}^{8}Mr^{3}+2000\hat{a}^{8}M^{2}r^{2})+\hat{B}^{4}(-32r^{10}\nonumber\\
&+192Mr^{9}+176\hat{a}^{2}r^{8}-96M^{2}r^{8}-256M^{3}r^{7}-512\hat{a}^{2}Mr^{7}\nonumber\\
&+624\hat{a}^{2}M^{2}r^{6}-704\hat{a}^{2}M^{3}r^{5}-2016\hat{a}^{4}Mr^{5}+4472\hat{a}^{4}M^{2}r^{4}\nonumber\\
&+1152\hat{a}^{4}M^{3}r^{3}-480\hat{a}^{6}Mr^{3}-3040\hat{a}^{6}M^{2}r^{2})+\hat{B}^{2}(-32r^{8}\nonumber\\
&+256Mr^{7}-288M^{2}r^{6}-64M^{3}r^{5}+640\hat{a}^{2}Mr^{5}\nonumber\\
&-1072\hat{a}^{2}M^{2}r^{4}-384\hat{a}^{2}M^{3}r^{3}-192\hat{a}^{4}Mr^{3}+2240\hat{a}^{4}M^{2}r^{2})\nonumber\\
&+64Mr^{5}-96M^{2}r^{4}+192\hat{a}^{2}Mr^{3}-640\hat{a}^{2}M^{2}r^{2}.
\label{eq:S1}
\end{align}
\begin{equation}
\mathcal{K}_1=\mathcal{K}_{1a}+\mathcal{K}_{1b}+\mathcal{K}_{1c}.
\label{eq:K1}
\end{equation}
\begin{align}
\mathcal{K}_{1a}={}&\hat{B}^{18}(-64\hat{a}^{7}M^{5}r^{11}-32\hat{a}^{9}M^{3}r^{11}-4\hat{a}^{11}Mr^{11}+64\hat{a}^{9}M^{4}r^{10}\nonumber\\
&+8\hat{a}^{11}M^{2}r^{10}-2\hat{a}^{13}r^{10}+32\hat{a}^{11}M^{3}r^{9}+20\hat{a}^{13}Mr^{9}-32\nonumber\\
&\times \hat{a}^{13}M^{2}r^{8}+4\hat{a}^{15}Mr^{7})+\hat{B}^{16}(192\hat{a}^{5}M^{5}r^{11}+192\hat{a}^{7}M^{3}\nonumber\\
&\times r^{11}+36\hat{a}^{9}Mr^{11}-352\hat{a}^{7}M^{4}r^{10}-72\hat{a}^{9}M^{2}r^{10}+22\hat{a}^{11}\nonumber\\
&\times r^{10}-384\hat{a}^{7}M^{5}r^{9}-440\hat{a}^{9}M^{3}r^{9}-234\hat{a}^{11}Mr^{9}+704\hat{a}^{9}\nonumber\\
&\times M^{4}r^{8}+488\hat{a}^{11}M^{2}r^{8}-2\hat{a}^{13}r^{8}-656\hat{a}^{11}M^{3}r^{7}-114\hat{a}^{13}\nonumber\\
&\times Mr^{7}+288\hat{a}^{13}M^{2}r^{6}-44\hat{a}^{15}Mr^{5})+\hat{B}^{14}(-192\hat{a}^{3}M^{5}r^{11}\nonumber\\
&-416\hat{a}^{5}M^{3}r^{11}-128\hat{a}^{7}Mr^{11}+704\hat{a}^{5}M^{4}r^{10}+256\hat{a}^{7}M^{2}\nonumber\\
&\times r^{10}-100\hat{a}^{9}r^{10}+1152\hat{a}^{5}M^{5}r^{9}+1904\hat{a}^{7}M^{3}r^{9}+1126\nonumber\\
&\times \hat{a}^{9}Mr^{9}-3552\hat{a}^{7}M^{4}r^{8}-2664\hat{a}^{9}M^{2}r^{8}+22\hat{a}^{11}r^{8}-768\nonumber\\
&\times \hat{a}^{7}M^{5}r^{7}+3736\hat{a}^{9}M^{3}r^{7}+732\hat{a}^{11}Mr^{7}+1536\hat{a}^{9}M^{4}r^{6}\nonumber\\
&-1824\hat{a}^{11}M^{2}r^{6}-1712\hat{a}^{11}M^{3}r^{5}+166\hat{a}^{13}Mr^{5}+800\hat{a}^{13}\nonumber\\
&\times M^{2}r^{4}-108\hat{a}^{15}Mr^{3}).
\label{eq:K1a}
\end{align}
\begin{align}
\mathcal{K}_{1b}={}&\hat{B}^{12}(64\hat{a}M^{5}r^{11}+384\hat{a}^{3}M^{3}r^{11}+224\hat{a}^{5}Mr^{11}-608\hat{a}^{3}M^{4}\nonumber\\
&\times r^{10}-448\hat{a}^{5}M^{2}r^{10}+240\hat{a}^{7}r^{10}-1152\hat{a}^{3}M^{5}r^{9}-3608\nonumber\\
&\times \hat{a}^{5}M^{3}r^{9}-2848\hat{a}^{7}Mr^{9}+6464\hat{a}^{5}M^{4}r^{8}+7072\hat{a}^{7}M^{2}r^{8}\nonumber\\
&-100\hat{a}^{9}r^{8}+2304\hat{a}^{5}M^{5}r^{7}-7328\hat{a}^{7}M^{3}r^{7}-1838\hat{a}^{9}Mr^{7}\nonumber\\
&-7680\hat{a}^{7}M^{4}r^{6}+3360\hat{a}^{9}M^{2}r^{6}-640\hat{a}^{7}M^{5}r^{5}+10616\nonumber\\
&\times \hat{a}^{9}M^{3}r^{5}+596\hat{a}^{11}Mr^{5}+1280\hat{a}^{9}M^{4}r^{4}-6048\hat{a}^{11}M^{2}\nonumber\\
&\times r^{4}-1456\hat{a}^{11}M^{3}r^{3}+810\hat{a}^{13}Mr^{3}+672\hat{a}^{13}M^{2}r^{2}-60\nonumber\\
&\times \hat{a}^{15}Mr)+\hat{B}^{10}(-128\hat{a}M^{3}r^{11}-192\hat{a}^{3}Mr^{11}+192\hat{a}M^{4}\nonumber\\
&\times r^{10}+384\hat{a}^{3}M^{2}r^{10}-320\hat{a}^{5}r^{10}+384\hat{a}M^{5}r^{9}+3104\nonumber\\
&\times \hat{a}^{3}M^{3}r^{9}+3984\hat{a}^{5}Mr^{9}-5088\hat{a}^{3}M^{4}r^{8}-9856\hat{a}^{5}M^{2}\nonumber\\
&\times r^{8}+240\hat{a}^{7}r^{8}-2304\hat{a}^{3}M^{5}r^{7}+5272\hat{a}^{5}M^{3}r^{7}+1424\hat{a}^{7}\nonumber\\
&\times Mr^{7}+13824\hat{a}^{5}M^{4}r^{6}+1056\hat{a}^{7}M^{2}r^{6}+1920\hat{a}^{5}M^{5}r^{5}\nonumber\\
&-24320\hat{a}^{7}M^{3}r^{5}-4302\hat{a}^{9}Mr^{5}-6400\hat{a}^{7}M^{4}r^{4}+17184\nonumber\\
&\times \hat{a}^{9}M^{2}r^{4}-192\hat{a}^{7}M^{5}r^{3}+9256\hat{a}^{9}M^{3}r^{3}-2016\hat{a}^{11}Mr^{3}\nonumber\\
&+192\hat{a}^{13}M^{2}+384\hat{a}^{9}M^{4}r^{2}-5280\hat{a}^{11}M^{2}r^{2}-432\hat{a}^{11}M^{3}\nonumber\\
&\times r+510\hat{a}^{13}Mr)+\hat{B}^{8}(64\hat{a}Mr^{11}-128\hat{a}M^{2}r^{10}+224\hat{a}^{3}\nonumber\\
&\times r^{10}-992\hat{a}M^{3}r^{9}-2912\hat{a}^{3}Mr^{9}+1472\hat{a}M^{4}r^{8}+6912\hat{a}^{3}\nonumber\\
&\times M^{2}r^{8}-320\hat{a}^{5}r^{8}+768\hat{a}M^{5}r^{7}-224\hat{a}^{3}M^{3}r^{7}+1680\hat{a}^{5}\nonumber\\
&\times Mr^{7}-10752\hat{a}^{3}M^{4}r^{6}-10176\hat{a}^{5}M^{2}r^{6}-1920\hat{a}^{3}M^{5}r^{5}\nonumber\\
&+25016\hat{a}^{5}M^{3}r^{5}+8656\hat{a}^{7}Mr^{5}+11520\hat{a}^{5}M^{4}r^{4}-21600\nonumber\\
&\times \hat{a}^{7}M^{2}r^{4}+576\hat{a}^{5}M^{5}r^{3}-22048\hat{a}^{7}M^{3}r^{3}+1026\hat{a}^{9}Mr^{3}\nonumber\\
&-1536\hat{a}^{11}M^{2}-1920\hat{a}^{7}M^{4}r^{2}+16032\hat{a}^{9}M^{2}r^{2}+2784\hat{a}^{9}\nonumber\\
&\times M^{3}r-1650\hat{a}^{11}Mr).
\label{eq:K1b}
\end{align}
\begin{align}
\mathcal{K}_{1c}={}&\hat{B}^{6}(-64\hat{a}r^{10}+864\hat{a}Mr^{9}-1920\hat{a}M^{2}r^{8}+224\hat{a}^{3}r^{8}-800\nonumber\\
&\times \hat{a}M^{3}r^{7}-3456\hat{a}^{3}Mr^{7}+3072\hat{a}M^{4}r^{6}+11136\hat{a}^{3}M^{2}\nonumber\\
&\times r^{6}+640\hat{a}M^{5}r^{5}-10976\hat{a}^{3}M^{3}r^{5}-6640\hat{a}^{5}Mr^{5}-8960\nonumber\\
&\times \hat{a}^{3}M^{4}r^{4}+9024\hat{a}^{5}M^{2}r^{4}-576\hat{a}^{3}M^{5}r^{3}+24232\hat{a}^{5}M^{3}r^{3}\nonumber\\
&+3312\hat{a}^{7}Mr^{3}+4800\hat{a}^{9}M^{2}+3456\hat{a}^{5}M^{4}r^{2}-23136\hat{a}^{7}M^{2}\nonumber\\
&\times r^{2}-6768\hat{a}^{7}M^{3}r+2400\hat{a}^{9}Mr)+\hat{B}^{4}(-64\hat{a}r^{8}+1568\hat{a}\nonumber\\
&\times Mr^{7}-3840\hat{a}M^{2}r^{6}+1376\hat{a}M^{3}r^{5}+512\hat{a}^{3}Mr^{5}+2560\nonumber\\
&\times \hat{a}M^{4}r^{4}+3456\hat{a}^{3}M^{2}r^{4}+192\hat{a}M^{5}r^{3}-12064\hat{a}^{3}M^{3}\nonumber\\
&\times r^{3}-5040\hat{a}^{5}Mr^{3}-7296\hat{a}^{7}M^{2}-2688\hat{a}^{3}M^{4}r^{2}+15168\nonumber\\
&\times \hat{a}^{5}M^{2}r^{2}+7680\hat{a}^{5}M^{3}r-1200\hat{a}^{7}Mr)+\hat{B}^{2}(1056\hat{a}Mr^{5}\nonumber\\
&-2816\hat{a}M^{2}r^{4}+2080\hat{a}M^{3}r^{3}+1728\hat{a}^{3}Mr^{3}+5376\hat{a}^{5}M^{2}\nonumber\\
&+768\hat{a}M^{4}r^{2}-2688\hat{a}^{3}M^{2}r^{2}-4032\hat{a}^{3}M^{3}r-480\hat{a}^{5}Mr)\nonumber\\
&+288\hat{a}Mr^{3}-1536\hat{a}^{3}M^{2}-768\hat{a}M^{2}r^{2}+768\hat{a}M^{3}r\nonumber\\
&+480\hat{a}^{3}Mr.
\label{eq:K1c}
\end{align}
\section{Explicit functions entering \texorpdfstring{$\Omega_1$, $E$ and $J_z$}{Omega1, E and Jz}}
\label{app:Omega1}

For completeness, we collect here the four polynomial functions
entering the coefficient linear in the spin. In terms of the
quantities $\mathcal{A}$ and $\mathcal{R}$ defined just before Eq.~\eqref{eq:Omega1_compact},
the two branches are given by Eq.~\eqref{eq:Omega1_compact}.
The upper and lower signs in that equation are to be chosen consistently, with
\begin{align}
\mathcal{T}_{\pm}&=\pm\mathcal{T}_{1}+\sqrt{2}(1+\hat{B}^{2}r^{2})\sqrt{\mathcal{A}Mr^{3}}\,\mathcal{T}_{2},\\
\mathcal{P}_{a,\pm}&=\pm(\mathcal{P}_{A1}+\mathcal{P}_{A2}),\qquad
\mathcal{P}_{b,\pm}=\mathcal{P}_{B}.
\end{align}
\begin{align}
\mathcal{P}_{A1}
&=\mathcal{P}_{A1a}+\mathcal{P}_{A1b}+\mathcal{P}_{A1c},
\\
\mathcal{P}_{A2}&=\mathcal{P}_{A2a}+\mathcal{P}_{A2b}+\mathcal{P}_{A2c}.
\end{align}
\begin{align}
\mathcal{P}_{A1a}={}&384M\hat{a}r^{2}(-5M^{3}\hat{a}^{4}-7M^{2}\hat{a}^{4}r-12M^{3}\hat{a}^{2}r^{2}-26M^{2}\hat{a}^{2}r^{3}\nonumber\\
&-2M\hat{a}^{2}r^{4}-12M^{2}r^{5}-Mr^{6}+r^{7})+64M\hat{a}r^{2}\hat{B}^{2}(75M^{3}\hat{a}^{6}\nonumber\\
&+126M^{2}\hat{a}^{6}r-6M^{4}\hat{a}^{4}r+40M^{3}\hat{a}^{4}r^{2}+362M^{2}\hat{a}^{4}r^{3}+54\nonumber\\
&\times M\hat{a}^{4}r^{4}-24M^{4}\hat{a}^{2}r^{3}-468M^{3}\hat{a}^{2}r^{4}-392M^{2}\hat{a}^{2}r^{5}-3\nonumber\\
&\times M\hat{a}^{2}r^{6}-36\hat{a}^{2}r^{7}-24M^{3}r^{6}-294M^{2}r^{7}+20Mr^{8}+10\nonumber\\
&\times r^{9})+32M\hat{a}r^{2}\hat{B}^{4}(-135M^{3}\hat{a}^{8}-294M^{2}\hat{a}^{8}r+24M^{4}\hat{a}^{6}\nonumber\\
&\times r+376M^{3}\hat{a}^{6}r^{2}-456M^{2}\hat{a}^{6}r^{3}-204M\hat{a}^{6}r^{4}+60M^{4}\hat{a}^{4}\nonumber\\
&\times r^{3}+1988M^{3}\hat{a}^{4}r^{4}+3124M^{2}\hat{a}^{4}r^{5}+168M\hat{a}^{4}r^{6}+189\nonumber\\
&\times \hat{a}^{4}r^{7}-320M^{4}\hat{a}^{2}r^{5}-2208M^{3}\hat{a}^{2}r^{6}+36M^{2}\hat{a}^{2}r^{7}-268\nonumber\\
&\times M\hat{a}^{2}r^{8}-120\hat{a}^{2}r^{9}-224M^{3}r^{8}-804M^{2}r^{9}+128Mr^{10}\nonumber\\
&+4r^{11}).
\label{eq:PA1a}
\end{align}
\begin{align}
\mathcal{P}_{A1b}={}&16M\hat{a}r^{2}\hat{B}^{6}(105M^{3}\hat{a}^{10}+336M^{2}\hat{a}^{10}r-30M^{4}\hat{a}^{8}r-1008\nonumber\\
&\times M^{3}\hat{a}^{8}r^{2}-236M^{2}\hat{a}^{8}r^{3}+420M\hat{a}^{8}r^{4}+24M^{4}\hat{a}^{6}r^{3}\nonumber\\
&-2452M^{3}\hat{a}^{6}r^{4}-7816M^{2}\hat{a}^{6}r^{5}-810M\hat{a}^{6}r^{6}-570\hat{a}^{6}r^{7}\nonumber\\
&+1416M^{4}\hat{a}^{4}r^{5}+11808M^{3}\hat{a}^{4}r^{6}+6924M^{2}\hat{a}^{4}r^{7}+1472\nonumber\\
&\times M\hat{a}^{4}r^{8}+630\hat{a}^{4}r^{9}-32M^{5}\hat{a}^{2}r^{6}-1632M^{4}\hat{a}^{2}r^{7}-4416\nonumber\\
&\times M^{3}\hat{a}^{2}r^{8}+2408M^{2}\hat{a}^{2}r^{9}-1312M\hat{a}^{2}r^{10}-48\hat{a}^{2}r^{11}-32\nonumber\\
&\times M^{4}r^{9}-640M^{3}r^{10}-840M^{2}r^{11}+176Mr^{12}-8r^{13})\nonumber\\
&+8M\hat{a}r^{2}\hat{B}^{8}(-30M^{3}\hat{a}^{12}-189M^{2}\hat{a}^{12}r+12M^{4}\hat{a}^{10}r\nonumber\\
&+908M^{3}\hat{a}^{10}r^{2}+994M^{2}\hat{a}^{10}r^{3}-510M\hat{a}^{10}r^{4}-132M^{4}\hat{a}^{8}\nonumber\\
&\times r^{3}+108M^{3}\hat{a}^{8}r^{4}+9124M^{2}\hat{a}^{8}r^{5}+1845M\hat{a}^{8}r^{6}+1089\nonumber\\
&\times \hat{a}^{8}r^{7}-2144M^{4}\hat{a}^{6}r^{5}-22704M^{3}\hat{a}^{6}r^{6}-23520M^{2}\hat{a}^{6}r^{7}\nonumber\\
&-4392M\hat{a}^{6}r^{8}-1900\hat{a}^{6}r^{9}+160M^{5}\hat{a}^{4}r^{6}+8112M^{4}\hat{a}^{4}r^{7}\nonumber\\
&+28672M^{3}\hat{a}^{4}r^{8}+4648M^{2}\hat{a}^{4}r^{9}+5792M\hat{a}^{4}r^{10}+252\nonumber\\
&\times \hat{a}^{4}r^{11}-256M^{5}\hat{a}^{2}r^{8}-3840M^{4}\hat{a}^{2}r^{9}-3456M^{3}\hat{a}^{2}r^{10}\nonumber\\
&+2864M^{2}\hat{a}^{2}r^{11}-1648M\hat{a}^{2}r^{12}+96\hat{a}^{2}r^{13}-128M^{4}r^{11}\nonumber\\
&-640M^{3}r^{12}-240M^{2}r^{13}+48Mr^{14}).
\label{eq:PA1b}
\end{align}
\begin{align}
\mathcal{P}_{A1c}={}&4M\hat{a}r^{3}\hat{B}^{10}(42M^{2}\hat{a}^{14}-280M^{3}\hat{a}^{12}r-798M^{2}\hat{a}^{12}r^{2}+366\nonumber\\
&\times M\hat{a}^{12}r^{3}+72M^{4}\hat{a}^{10}r^{2}+1528M^{3}\hat{a}^{10}r^{3}-5080M^{2}\hat{a}^{10}r^{4}\nonumber\\
&-2367M\hat{a}^{10}r^{5}-1368\hat{a}^{10}r^{6}+1320M^{4}\hat{a}^{8}r^{4}+19704M^{3}\nonumber\\
&\times \hat{a}^{8}r^{5}+34410M^{2}\hat{a}^{8}r^{6}+7860M\hat{a}^{8}r^{7}+3630\hat{a}^{8}r^{8}-256\nonumber\\
&\times M^{5}\hat{a}^{6}r^{5}-14496M^{4}\hat{a}^{6}r^{6}-63296M^{3}\hat{a}^{6}r^{7}-29408\nonumber\\
&\times M^{2}\hat{a}^{6}r^{8}-14400M\hat{a}^{6}r^{9}-760\hat{a}^{6}r^{10}+1280M^{5}\hat{a}^{4}\nonumber\\
&\times r^{7}+20416M^{4}\hat{a}^{4}r^{8}+32192M^{3}\hat{a}^{4}r^{9}+2576M^{2}\hat{a}^{4}r^{10}\nonumber\\
&+6560M\hat{a}^{4}r^{11}-504\hat{a}^{4}r^{12}-768M^{5}\hat{a}^{2}r^{9}-4224M^{4}\hat{a}^{2}\nonumber\\
&\times r^{10}-960M^{3}\hat{a}^{2}r^{11}+96M^{2}\hat{a}^{2}r^{12}-336M\hat{a}^{2}r^{13}-128\nonumber\\
&\times M^{4}r^{12}-128M^{3}r^{13}).
\label{eq:PA1c}
\end{align}
\begin{align}
\mathcal{P}_{A2a}={}&2M\hat{a}^{3}r^{5}\hat{B}^{12}(212M^{2}\hat{a}^{12}-144M\hat{a}^{12}r-704M^{3}\hat{a}^{10}\nonumber\\
&\times r+1036M^{2}\hat{a}^{10}r^{2}+1758M\hat{a}^{10}r^{3}+1131\hat{a}^{10}r^{4}-272\nonumber\\
&\times M^{4}\hat{a}^{8}r^{2}-7344M^{3}\hat{a}^{8}r^{3}-25716M^{2}\hat{a}^{8}r^{4}-8700M\hat{a}^{8}\nonumber\\
&\times r^{5}-4560\hat{a}^{8}r^{6}+128M^{5}\hat{a}^{6}r^{3}+11184M^{4}\hat{a}^{6}r^{4}+65376\nonumber\\
&\times M^{3}\hat{a}^{6}r^{5}+51132M^{2}\hat{a}^{6}r^{6}+22080M\hat{a}^{6}r^{7}+1452\hat{a}^{6}\nonumber\\
&\times r^{8}-2048M^{5}\hat{a}^{4}r^{5}-38592M^{4}\hat{a}^{4}r^{6}-78784M^{3}\hat{a}^{4}r^{7}\nonumber\\
&-24704M^{2}\hat{a}^{4}r^{8}-14496M\hat{a}^{4}r^{9}+1520\hat{a}^{4}r^{10}+3840\nonumber\\
&\times M^{5}\hat{a}^{2}r^{7}+24256M^{4}\hat{a}^{2}r^{8}+17856M^{3}\hat{a}^{2}r^{9}+5088M^{2}\nonumber\\
&\times \hat{a}^{2}r^{10}+768M\hat{a}^{2}r^{11}-1024M^{5}r^{9}-2048M^{4}r^{10}-768\nonumber\\
&\times M^{3}r^{11}-128M^{2}r^{12})+2M\hat{a}^{3}r^{6}\hat{B}^{14}(12M\hat{a}^{14}+20M^{2}\nonumber\\
&\times \hat{a}^{12}r-354M\hat{a}^{12}r^{2}-297\hat{a}^{12}r^{3}+384M^{3}\hat{a}^{10}r^{2}+4752\nonumber\\
&\times M^{2}\hat{a}^{10}r^{3}+2924M\hat{a}^{10}r^{4}+1885\hat{a}^{10}r^{5}-1584M^{4}\hat{a}^{8}r^{3}\nonumber\\
&-16064M^{3}\hat{a}^{8}r^{4}-21332M^{2}\hat{a}^{8}r^{5}-10704M\hat{a}^{8}r^{6}-912\nonumber\\
&\times \hat{a}^{8}r^{7}+512M^{5}\hat{a}^{6}r^{4}+15728M^{4}\hat{a}^{6}r^{5}+43680M^{3}\hat{a}^{6}r^{6}\nonumber\\
&+22588M^{2}\hat{a}^{6}r^{7}+9720M\hat{a}^{6}r^{8}-1452\hat{a}^{6}r^{9}-3072M^{5}\nonumber\\
&\times \hat{a}^{4}r^{6}-23616M^{4}\hat{a}^{4}r^{7}-23520M^{3}\hat{a}^{4}r^{8}-8640M^{2}\hat{a}^{4}r^{9}\nonumber\\
&-48M\hat{a}^{4}r^{10}+2560M^{5}\hat{a}^{2}r^{8}+6272M^{4}\hat{a}^{2}r^{9}+3200M^{3}\hat{a}^{2}\nonumber\\
&\times r^{10}+192M^{2}\hat{a}^{2}r^{11}-256M^{5}r^{10}-256M^{4}r^{11}).
\label{eq:PA2a}
\end{align}
\begin{align}
\mathcal{P}_{A2b}={}&2M\hat{a}^{5}r^{8}\hat{B}^{16}(30M\hat{a}^{12}+45\hat{a}^{12}r-336M^{2}\hat{a}^{10}r-548M\hat{a}^{10}\nonumber\\
&\times r^{2}-495\hat{a}^{10}r^{3}+1504M^{3}\hat{a}^{8}r^{2}+4376M^{2}\hat{a}^{8}r^{3}+3208\nonumber\\
&\times M\hat{a}^{8}r^{4}+377\hat{a}^{8}r^{5}-2352M^{4}\hat{a}^{6}r^{3}-11504M^{3}\hat{a}^{6}r^{4}\nonumber\\
&-9596M^{2}\hat{a}^{6}r^{5}-4044M\hat{a}^{6}r^{6}+912\hat{a}^{6}r^{7}+768M^{5}\hat{a}^{4}r^{4}\nonumber\\
&+9808M^{4}\hat{a}^{4}r^{5}+13296M^{3}\hat{a}^{4}r^{6}+6180M^{2}\hat{a}^{4}r^{7}-660\nonumber\\
&\times M\hat{a}^{4}r^{8}-2048M^{5}\hat{a}^{2}r^{6}-6080M^{4}\hat{a}^{2}r^{7}-3584M^{3}\hat{a}^{2}\nonumber\\
&\times r^{8}+128M^{2}\hat{a}^{2}r^{9}+640M^{5}r^{8}+576M^{4}r^{9}-64M^{3}r^{10})\nonumber\\
&+2M\hat{a}^{7}r^{9}\hat{B}^{18}(-3\hat{a}^{12}+44M\hat{a}^{10}r+75\hat{a}^{10}r^{2}-352M^{2}\hat{a}^{8}\nonumber\\
&\times r^{2}-544M\hat{a}^{8}r^{3}-99\hat{a}^{8}r^{4}+1168M^{3}\hat{a}^{6}r^{3}+1984M^{2}\nonumber\\
&\times \hat{a}^{6}r^{4}+1016M\hat{a}^{6}r^{5}-377\hat{a}^{6}r^{6}-1488M^{4}\hat{a}^{4}r^{4}-3504\nonumber\\
&\times M^{3}\hat{a}^{4}r^{5}-2220M^{2}\hat{a}^{4}r^{6}+654M\hat{a}^{4}r^{7}+512M^{5}\hat{a}^{2}r^{5}\nonumber\\
&+2480M^{4}\hat{a}^{2}r^{6}+1776M^{3}\hat{a}^{2}r^{7}-416M^{2}\hat{a}^{2}r^{8}-512M^{5}r^{7}\nonumber\\
&-448M^{4}r^{8}+160M^{3}r^{9}).
\label{eq:PA2b}
\end{align}
\begin{align}
\mathcal{P}_{A2c}={}&2M\hat{a}^{9}r^{11}\hat{B}^{20}(-5\hat{a}^{10}+40M\hat{a}^{8}r+15\hat{a}^{8}r^{2}-160M^{2}\nonumber\\
&\times \hat{a}^{6}r^{2}-140M\hat{a}^{6}r^{3}+99\hat{a}^{6}r^{4}+352M^{3}\hat{a}^{4}r^{3}+384\nonumber\\
&\times M^{2}\hat{a}^{4}r^{4}-294M\hat{a}^{4}r^{5}-368M^{4}\hat{a}^{2}r^{4}-400M^{3}\hat{a}^{2}\nonumber\\
&\times r^{5}+312M^{2}\hat{a}^{2}r^{6}+128M^{5}r^{5}+144M^{4}r^{6}-144M^{3}\nonumber\\
&\times r^{7})+2M\hat{a}^{11}r^{13}\hat{B}^{22}(-\hat{a}^{8}+8M\hat{a}^{6}r-15\hat{a}^{6}r^{2}-24M^{2}\hat{a}^{4}\nonumber\\
&\times r^{2}+66M\hat{a}^{4}r^{3}+32M^{3}\hat{a}^{2}r^{3}-100M^{2}\hat{a}^{2}r^{4}-16M^{4}r^{4}\nonumber\\
&+56M^{3}r^{5})+2M\hat{a}^{13}r^{15}\hat{B}^{24}(\hat{a}^{6}-6M\hat{a}^{4}r+12M^{2}\hat{a}^{2}r^{2}-8\nonumber\\
&\times M^{3}r^{3}).
\label{eq:PA2c}
\end{align}
\begin{equation}
\mathcal{P}_B
=\mathcal{P}_{B1}+\mathcal{P}_{B2}+\mathcal{P}_{B3}.
\label{eq:app_P2}
\end{equation}
\begin{align}
\mathcal{P}_{B1}={}&192M(2M^{2}\hat{a}^{6}+3M^{3}\hat{a}^{4}r+19M^{2}\hat{a}^{4}r^{2}+8M\hat{a}^{4}r^{3}+18M^{2}\nonumber\\
&\times \hat{a}^{2}r^{4}+14M\hat{a}^{2}r^{5}-2\hat{a}^{2}r^{6}+3Mr^{7}-r^{8})+32\hat{B}^{2}(-18M^{3}\nonumber\\
&\times \hat{a}^{8}-36M^{4}\hat{a}^{6}r-209M^{3}\hat{a}^{6}r^{2}-144M^{2}\hat{a}^{6}r^{3}+6M^{5}\hat{a}^{4}\nonumber\\
&\times r^{2}+132M^{4}\hat{a}^{4}r^{3}+190M^{3}\hat{a}^{4}r^{4}-142M^{2}\hat{a}^{4}r^{5}+54M\hat{a}^{4}\nonumber\\
&\times r^{6}+36M^{4}\hat{a}^{2}r^{5}+456M^{3}\hat{a}^{2}r^{6}+110M^{2}\hat{a}^{2}r^{7}+M\hat{a}^{2}r^{8}\nonumber\\
&+6M^{3}r^{8}+36M^{2}r^{9}-16Mr^{10}+2r^{11})+16\hat{B}^{4}(18M^{3}\hat{a}^{10}\nonumber\\
&+45M^{4}\hat{a}^{8}r+285M^{3}\hat{a}^{8}r^{2}+336M^{2}\hat{a}^{8}r^{3}-18M^{5}\hat{a}^{6}r^{2}\nonumber\\
&-528M^{4}\hat{a}^{6}r^{3}-1406M^{3}\hat{a}^{6}r^{4}-72M^{2}\hat{a}^{6}r^{5}-204M\hat{a}^{6}r^{6}\nonumber\\
&+80M^{5}\hat{a}^{4}r^{4}+540M^{4}\hat{a}^{4}r^{5}-916M^{3}\hat{a}^{4}r^{6}-630M^{2}\hat{a}^{4}r^{7}\nonumber\\
&+132M\hat{a}^{4}r^{8}+336M^{4}\hat{a}^{2}r^{7}+1242M^{3}\hat{a}^{2}r^{8}-72M^{2}\hat{a}^{2}r^{9}\nonumber\\
&+120M\hat{a}^{2}r^{10}-24\hat{a}^{2}r^{11}+32M^{3}r^{10}+12M^{2}r^{11}-4M\nonumber\\
&\times r^{12}).
\label{eq:PB1}
\end{align}
\begin{align}
\mathcal{P}_{B2}={}&8\hat{B}^{6}(-6M^{3}\hat{a}^{12}-18M^{4}\hat{a}^{10}r-171M^{3}\hat{a}^{10}r^{2}-384M^{2}\hat{a}^{10}r^{3}\nonumber\\
&+12M^{5}\hat{a}^{8}r^{2}+660M^{4}\hat{a}^{8}r^{3}+2538M^{3}\hat{a}^{8}r^{4}+868M^{2}\hat{a}^{8}r^{5}\nonumber\\
&+420M\hat{a}^{8}r^{6}-240M^{5}\hat{a}^{6}r^{4}-2556M^{4}\hat{a}^{6}r^{5}-1516M^{3}\hat{a}^{6}\nonumber\\
&\times r^{6}+784M^{2}\hat{a}^{6}r^{7}-674M\hat{a}^{6}r^{8}+8M^{6}\hat{a}^{4}r^{5}+408M^{5}\hat{a}^{4}\nonumber\\
&\times r^{6}+192M^{4}\hat{a}^{4}r^{7}-4266M^{3}\hat{a}^{4}r^{8}+24M^{2}\hat{a}^{4}r^{9}-328M\nonumber\\
&\times \hat{a}^{4}r^{10}+126\hat{a}^{4}r^{11}+48M^{5}\hat{a}^{2}r^{8}+960M^{4}\hat{a}^{2}r^{9}+1152\nonumber\\
&\times M^{3}\hat{a}^{2}r^{10}-24M^{2}\hat{a}^{2}r^{11}+12M\hat{a}^{2}r^{12}+8M^{4}r^{11}+8M^{3}\nonumber\\
&\times r^{12})+4\hat{a}^{2}r^{2}\hat{B}^{8}(38M^{3}\hat{a}^{10}+216M^{2}\hat{a}^{10}r-264M^{4}\hat{a}^{8}r\nonumber\\
&-1888M^{3}\hat{a}^{8}r^{2}-1382M^{2}\hat{a}^{8}r^{3}-510M\hat{a}^{8}r^{4}+160M^{5}\hat{a}^{6}\nonumber\\
&\times r^{2}+3348M^{4}\hat{a}^{6}r^{3}+5484M^{3}\hat{a}^{6}r^{4}+649M^{2}\hat{a}^{6}r^{5}+1565\nonumber\\
&\times M\hat{a}^{6}r^{6}-16M^{6}\hat{a}^{4}r^{3}-1224M^{5}\hat{a}^{4}r^{4}-4464M^{4}\hat{a}^{4}r^{5}\nonumber\\
&+3286M^{3}\hat{a}^{4}r^{6}-864M^{2}\hat{a}^{4}r^{7}+304M\hat{a}^{4}r^{8}-380\hat{a}^{4}r^{9}\nonumber\\
&+64M^{6}\hat{a}^{2}r^{5}+784M^{5}\hat{a}^{2}r^{6}-2256M^{4}\hat{a}^{2}r^{7}-4240M^{3}\hat{a}^{2}\nonumber\\
&\times r^{8}+184M^{2}\hat{a}^{2}r^{9}+80M\hat{a}^{2}r^{10}+192M^{5}r^{8}+896M^{4}r^{9}\nonumber\\
&+408M^{3}r^{10}-32M^{2}r^{11})+2\hat{a}^{2}r^{3}\hat{B}^{10}(-48M^{2}\hat{a}^{12}+512\nonumber\\
&\times M^{3}\hat{a}^{10}r+906M^{2}\hat{a}^{10}r^{2}+366M\hat{a}^{10}r^{3}-1368M^{4}\hat{a}^{8}r^{2}\nonumber\\
&-5036M^{3}\hat{a}^{8}r^{3}-2190M^{2}\hat{a}^{8}r^{4}-2027M\hat{a}^{8}r^{5}+816M^{5}\hat{a}^{6}\nonumber\\
&\times r^{3}+7008M^{4}\hat{a}^{6}r^{4}+3228M^{3}\hat{a}^{6}r^{5}+3396M^{2}\hat{a}^{6}r^{6}+320\nonumber\\
&\times M\hat{a}^{6}r^{7}+726\hat{a}^{6}r^{8}-128M^{6}\hat{a}^{4}r^{4}-2688M^{5}\hat{a}^{4}r^{5}-1536\nonumber\\
&\times M^{4}\hat{a}^{4}r^{6}+3536M^{3}\hat{a}^{4}r^{7}-1344M^{2}\hat{a}^{4}r^{8}-536M\hat{a}^{4}r^{9}\nonumber\\
&+192M^{6}\hat{a}^{2}r^{6}+352M^{5}\hat{a}^{2}r^{7}-2680M^{4}\hat{a}^{2}r^{8}-920M^{3}\hat{a}^{2}\nonumber\\
&\times r^{9}+288M^{2}\hat{a}^{2}r^{10}+192M^{5}r^{9}+192M^{4}r^{10}).
\label{eq:PB2}
\end{align}
\begin{align}
\mathcal{P}_{B3}={}&2\hat{a}^{4}r^{5}\hat{B}^{12}(-110M^{2}\hat{a}^{10}-72M\hat{a}^{10}r+764M^{3}\hat{a}^{8}r+862\nonumber\\
&\times M^{2}\hat{a}^{8}r^{2}+757M\hat{a}^{8}r^{3}-1536M^{4}\hat{a}^{6}r^{2}-2748M^{3}\hat{a}^{6}r^{3}\nonumber\\
&-2460M^{2}\hat{a}^{6}r^{4}-532M\hat{a}^{6}r^{5}-456\hat{a}^{6}r^{6}+928M^{5}\hat{a}^{4}r^{3}\nonumber\\
&+3000M^{4}\hat{a}^{4}r^{4}+1416M^{3}\hat{a}^{4}r^{5}+1798M^{2}\hat{a}^{4}r^{6}+670M\hat{a}^{4}\nonumber\\
&\times r^{7}-192M^{6}\hat{a}^{2}r^{4}-1200M^{5}\hat{a}^{2}r^{5}+328M^{4}\hat{a}^{2}r^{6}-556\nonumber\\
&\times M^{3}\hat{a}^{2}r^{7}-512M^{2}\hat{a}^{2}r^{8}+128M^{6}r^{6}-96M^{5}r^{7}-96M^{4}r^{8}\nonumber\\
&+96M^{3}r^{9})+\hat{a}^{4}r^{6}\hat{B}^{14}(12M\hat{a}^{12}-228M^{2}\hat{a}^{10}r-306M\hat{a}^{10}\nonumber\\
&\times r^{2}+1000M^{3}\hat{a}^{8}r^{2}+1584M^{2}\hat{a}^{8}r^{3}+540M\hat{a}^{8}r^{4}+377\hat{a}^{8}\nonumber\\
&\times r^{5}-1584M^{4}\hat{a}^{6}r^{3}-2632M^{3}\hat{a}^{6}r^{4}-2228M^{2}\hat{a}^{6}r^{5}-898\nonumber\\
&\times M\hat{a}^{6}r^{6}+928M^{5}\hat{a}^{4}r^{4}+1552M^{4}\hat{a}^{4}r^{5}+2328M^{3}\hat{a}^{4}r^{6}\nonumber\\
&+928M^{2}\hat{a}^{4}r^{7}-256M^{6}\hat{a}^{2}r^{5}-384M^{5}\hat{a}^{2}r^{6}-672M^{4}\hat{a}^{2}\nonumber\\
&\times r^{7}-352M^{3}\hat{a}^{2}r^{8}+64M^{6}r^{7}+64M^{5}r^{8})+\hat{a}^{6}r^{8}\hat{B}^{16}(26M\nonumber\\
&\times \hat{a}^{10}-192M^{2}\hat{a}^{8}r-128M\hat{a}^{8}r^{2}-99\hat{a}^{8}r^{3}+488M^{3}\hat{a}^{6}r^{2}\nonumber\\
&+660M^{2}\hat{a}^{6}r^{3}+342M\hat{a}^{6}r^{4}-496M^{4}\hat{a}^{4}r^{3}-1096M^{3}\hat{a}^{4}r^{4}\nonumber\\
&-456M^{2}\hat{a}^{4}r^{5}+192M^{5}\hat{a}^{2}r^{4}+624M^{4}\hat{a}^{2}r^{5}+240M^{3}\hat{a}^{2}r^{6}\nonumber\\
&-64M^{6}r^{5}-96M^{5}r^{6})+\hat{a}^{8}r^{10}\hat{B}^{18}(12M\hat{a}^{8}+15\hat{a}^{8}r-76\nonumber\\
&\times M^{2}\hat{a}^{6}r-70M\hat{a}^{6}r^{2}+168M^{3}\hat{a}^{4}r^{2}+116M^{2}\hat{a}^{4}r^{3}-144\nonumber\\
&\times M^{4}\hat{a}^{2}r^{3}-72M^{3}\hat{a}^{2}r^{4}+32M^{5}r^{4})+\hat{a}^{12}r^{11}\hat{B}^{20}(-\hat{a}^{6}+6\nonumber\\
&\times M\hat{a}^{4}r-12M^{2}\hat{a}^{2}r^{2}+8M^{3}r^{3}).
\label{eq:PB3}
\end{align}
\begin{align}
\mathcal{T}_{1}={}&32M^{2}\hat{a}r(\hat{a}^{2}+3r^{2})+32M^{2}\hat{a}r\hat{B}^{2}(-\hat{a}^{4}-2\hat{a}^{2}r^{2}+Mr^{3}+7r^{4})\nonumber\\
&+8M^{2}\hat{a}r\hat{B}^{4}(\hat{a}^{6}-\hat{a}^{4}r^{2}-6M\hat{a}^{2}r^{3}-32\hat{a}^{2}r^{4}+8Mr^{5}+20r^{6})\nonumber\\
&+8M^{2}\hat{a}r^{3}\hat{B}^{6}(\hat{a}^{6}+2M\hat{a}^{4}r+11\hat{a}^{4}r^{2}-12M\hat{a}^{2}r^{3}-24\hat{a}^{2}r^{4}\nonumber\\
&+4Mr^{5}+4r^{6})+8M^{2}\hat{a}^{3}r^{5}\hat{B}^{8}(-\hat{a}^{4}+4M\hat{a}^{2}r+9\hat{a}^{2}r^{2}-6M\nonumber\\
&\times r^{3}-4r^{4})+8M^{2}\hat{a}^{5}r^{7}\hat{B}^{10}(-\hat{a}^{2}+2Mr+r^{2}).
\label{eq:app_K1}
\end{align}
\begin{align*}
\mathcal{T}_{2}={}&8(-3M^{2}\hat{a}^{2}-3M\hat{a}^{2}r-3Mr^{3}+r^{4})+4\hat{B}^{2}(3M^{2}\hat{a}^{4}+6M\\
&\times \hat{a}^{4}r-2M^{3}\hat{a}^{2}r-14M^{2}\hat{a}^{2}r^{2}-5\hat{a}^{2}r^{4}-2M^{2}r^{4}-2Mr^{5})\\
&+2\hat{a}^{2}r\hat{B}^{4}(-3M\hat{a}^{4}+14M^{2}\hat{a}^{2}r+9M\hat{a}^{2}r^{2}+9\hat{a}^{2}r^{3}-8M^{3}r^{2}\\
&-14M^{2}r^{3}-4Mr^{4})+\hat{a}^{2}r^{3}\hat{B}^{6}(-6M\hat{a}^{4}-7\hat{a}^{4}r+16M^{2}\hat{a}^{2}r\\
&+14M\hat{a}^{2}r^{2}-8M^{3}r^{2}-8M^{2}r^{3})+\hat{a}^{4}r^{4}\hat{B}^{8}(\hat{a}^{4}-4M\hat{a}^{2}r+4\\
&\times M^{2}r^{2})
\end{align*}

The energy $E$ under the MP SSC can be written as
\begin{equation}
E=\frac{m\,\mathcal{E}_1+S\,\mathcal{E}_2+kS^2\,\mathcal{E}_3}{z_B}.
\label{eq:app_E}
\end{equation}
Here,
\begin{equation}
\Delta_B=\hat{a}^2\hat{B}^2-2,\qquad H=1+\hat{B}^2r^2,
\end{equation}
and the common denominator is
\begin{align}
&z_B=\Delta_B^2r^5\sqrt{H}\Bigl[\frac{4\hat{B}^2(\hat{a}^2\hat{B}^2-1)M^2(\hat{a}\Omega-1)^2}{\Delta_B^2}\nonumber\\[4pt]
&\quad -\frac{4(\hat{a}^2\hat{B}^2-1)M(\hat{a}\Omega-1)^2}{\Delta_Br}\nonumber\\[4pt]
&\quad +\frac{1+(\hat{a}^2+r^2)[\hat{B}^2(\hat{a}\Omega-1)^2-\Omega^2]}{H}\Bigr]^{3/2}.
\end{align}
The three coefficients are
\begin{align}
&\mathcal{E}_1=\Delta_B^2r^5\sqrt{H}\Bigl[\frac{4\hat{B}^2(\hat{a}^2\hat{B}^2-1)M^2(\hat{a}\Omega-1)^2}{\Delta_B^2}\nonumber\\[4pt]
&\quad -\frac{4(\hat{a}^2\hat{B}^2-1)M(\hat{a}\Omega-1)^2}{\Delta_Br}\nonumber\\[4pt]
&\quad +\frac{1+(\hat{a}^2+r^2)[\hat{B}^2(\hat{a}\Omega-1)^2-\Omega^2]}{H}\Bigr]\Bigl\{1+\frac{4\hat{B}^2(\hat{a}^2\hat{B}^2-1)M^2}{\Delta_B^2}\nonumber\\[4pt]
&\quad -\frac{4(\hat{a}^2\hat{B}^2-1)M}{\Delta_Br}+\frac{\hat{a}^2\hat{B}^2}{H}-\hat{a}\Omega\Bigl[\frac{4\hat{B}^2(\hat{a}^2\hat{B}^2-1)M^2}{\Delta_B^2}\nonumber\\[4pt]
&\quad -\frac{4(\hat{a}^2\hat{B}^2-1)M}{\Delta_Br}+\frac{\hat{B}^2(\hat{a}^2+r^2)}{H}\Bigr]\Bigr\},
\end{align}
\begin{align}
&\mathcal{E}_2=\{\Delta_B^2r^5[(\hat{a}^2\hat{B}^2-1)\Omega-\hat{a}\hat{B}^2]^2-2(\hat{a}^2\hat{B}^2-1)\Delta_BMr^2H^2\nonumber\\[4pt]
&\quad \times(\hat{a}\Omega-1)^2\}\Bigl\{\frac{1}{r^2}\Bigl[1+\frac{4\hat{B}^2(\hat{a}^2\hat{B}^2-1)M^2}{\Delta_B^2}-\frac{4(\hat{a}^2\hat{B}^2-1)M}{\Delta_Br}\nonumber\\[4pt]
&\quad +\frac{\hat{a}^2\hat{B}^2}{H}\Bigr]\Bigl[\Omega\Bigl(\frac{(\hat{a}^2+r^2)^2}{H}-\hat{a}^2\Bigl[\hat{a}^2-\frac{4(\hat{a}^2\hat{B}^2-1)Mr}{\Delta_B}\nonumber\\[4pt]
&\quad +\Bigl(1+\frac{4\hat{B}^2(\hat{a}^2\hat{B}^2-1)M^2}{\Delta_B^2}\Bigr)r^2\Bigr]\Bigr)+\frac{\hat{a}}{H}\Bigl(-\hat{a}^2-r^2+H\Bigl[\hat{a}^2\nonumber\\[4pt]
&\quad -\frac{4(\hat{a}^2\hat{B}^2-1)Mr}{\Delta_B}+\Bigl(1+\frac{4\hat{B}^2(\hat{a}^2\hat{B}^2-1)M^2}{\Delta_B^2}\Bigr)r^2\Bigr]\Bigr)\Bigr]\nonumber\\[4pt]
&\quad +\hat{a}\Bigl[\frac{4\hat{B}^2(\hat{a}^2\hat{B}^2-1)M^2}{\Delta_B^2}-\frac{4(\hat{a}^2\hat{B}^2-1)M}{\Delta_Br}+\frac{\hat{B}^2(\hat{a}^2+r^2)}{H}\Bigr]\nonumber\\[4pt]
&\quad \times\Bigl[\frac{4\hat{B}^2(\hat{a}^2\hat{B}^2-1)M^2(\hat{a}\Omega-1)}{\Delta_B^2}-\frac{4(\hat{a}^2\hat{B}^2-1)M(\hat{a}\Omega-1)}{\Delta_Br}\nonumber\\[4pt]
&\quad +\frac{-1-\hat{a}^2\hat{B}^2-\hat{B}^2r^2+\hat{a}\hat{B}^2(\hat{a}^2+r^2)\Omega}{H}\Bigr]\Bigr\}+r^2\nonumber\\[4pt]
&\quad \times\Bigl[\frac{4\hat{B}^2(\hat{a}^2\hat{B}^2-1)M^2(\hat{a}\Omega-1)^2}{\Delta_B^2}-\frac{4(\hat{a}^2\hat{B}^2-1)M(\hat{a}\Omega-1)^2}{\Delta_Br}\nonumber\\[4pt]
&\quad +\frac{1+(\hat{a}^2+r^2)[\hat{B}^2(\hat{a}\Omega-1)^2-\Omega^2]}{H}\Bigr]\{2(\hat{a}^2\hat{B}^2-1)\Delta_BM\nonumber\\[4pt]
&\quad \times[(r^2H+\hat{a}^2(1-\hat{B}^2r^2))\Omega+\hat{a}(\hat{B}^2r^2-1)]+4\hat{a}\hat{B}^4\nonumber\\[4pt]
&\quad \times(\hat{a}^2\hat{B}^2-1)M^2r^3(\hat{a}\Omega-1)-\hat{a}\hat{B}^2\Delta_B^2r^3\},
\end{align}
\begin{align}
&\mathcal{E}_3=\sqrt{H}\{\Delta_B^2\hat{B}^2r^5[(\hat{a}^2\hat{B}^2-1)\Omega-\hat{a}\hat{B}^2]-4\hat{B}^4\nonumber\\[4pt]
&\quad \times(\hat{a}^2\hat{B}^2-1)M^2r^5(\hat{a}\Omega-1)[(\hat{a}^2\hat{B}^2-1)\Omega-\hat{a}\hat{B}^2]\nonumber\\[4pt]
&\quad -2(\hat{a}^2\hat{B}^2-1)\Delta_BM(\hat{a}\Omega-1)[3\hat{a}(\hat{a}\Omega-1)+3r^2\nonumber\\[4pt]
&\quad \times[(1+\hat{a}^2\hat{B}^2)\Omega-\hat{a}\hat{B}^2]+\hat{B}^2r^4[(5-2\hat{a}^2\hat{B}^2)\Omega+2\hat{a}\hat{B}^2]]\}\nonumber\\[4pt]
&\quad \times\Bigl\{\frac{1}{r^2}\Bigl[1+\frac{4\hat{B}^2(\hat{a}^2\hat{B}^2-1)M^2}{\Delta_B^2}-\frac{4(\hat{a}^2\hat{B}^2-1)M}{\Delta_Br}\nonumber\\[4pt]
&\quad +\frac{\hat{a}^2\hat{B}^2}{H}\Bigr]\Bigl[\Omega\Bigl(\frac{(\hat{a}^2+r^2)^2}{H}-\hat{a}^2\Bigl[\hat{a}^2-\frac{4(\hat{a}^2\hat{B}^2-1)Mr}{\Delta_B}\nonumber\\[4pt]
&\quad +\Bigl(1+\frac{4\hat{B}^2(\hat{a}^2\hat{B}^2-1)M^2}{\Delta_B^2}\Bigr)r^2\Bigr]\Bigr)+\frac{\hat{a}}{H}\Bigl(-\hat{a}^2-r^2+H\Bigl[\hat{a}^2\nonumber\\[4pt]
&\quad -\frac{4(\hat{a}^2\hat{B}^2-1)Mr}{\Delta_B}+\Bigl(1+\frac{4\hat{B}^2(\hat{a}^2\hat{B}^2-1)M^2}{\Delta_B^2}\Bigr)r^2\Bigr]\Bigr)\Bigr]\nonumber\\[4pt]
&\quad +\hat{a}\Bigl[\frac{4\hat{B}^2(\hat{a}^2\hat{B}^2-1)M^2}{\Delta_B^2}-\frac{4(\hat{a}^2\hat{B}^2-1)M}{\Delta_Br}+\frac{\hat{B}^2(\hat{a}^2+r^2)}{H}\Bigr]\nonumber\\[4pt]
&\quad \times\Bigl[\frac{4\hat{B}^2(\hat{a}^2\hat{B}^2-1)M^2(\hat{a}\Omega-1)}{\Delta_B^2}-\frac{4(\hat{a}^2\hat{B}^2-1)M(\hat{a}\Omega-1)}{\Delta_Br}\nonumber\\[4pt]
&\quad +\frac{-1-\hat{a}^2\hat{B}^2-\hat{B}^2r^2+\hat{a}\hat{B}^2(\hat{a}^2+r^2)\Omega}{H}\Bigr]\Bigr\}.
\end{align}
Similarly, the
$z$ component of the total angular momentum under the MP SSC
can be written as
\begin{equation}
J_z|_{\mathrm{MP}}^{\mathrm{KBR}}=\frac{m\mathcal J_{1}+S\mathcal J_{2}+kS^{2}\mathcal J_{3}}
{z_B}.
\end{equation}
\begin{align}
&\mathcal{J}_1=\Delta_B^2r^3\sqrt{H}\Bigl[\frac{4\hat{B}^2(\hat{a}^2\hat{B}^2-1)M^2(\hat{a}\Omega-1)^2}{\Delta_B^2}\nonumber\\[4pt]
&\quad -\frac{4(\hat{a}^2\hat{B}^2-1)M(\hat{a}\Omega-1)^2}{\Delta_Br}\nonumber\\[4pt]
&\quad +\frac{1+(\hat{a}^2+r^2)[\hat{B}^2(\hat{a}\Omega-1)^2-\Omega^2]}{H}\Bigr]\Bigl[\hat{a}r^2\Bigl[\frac{4\hat{B}^2(\hat{a}^2\hat{B}^2-1)M^2}{\Delta_B^2}\nonumber\\[4pt]
&\quad -\frac{4(\hat{a}^2\hat{B}^2-1)M}{\Delta_Br}+\frac{\hat{B}^2(\hat{a}^2+r^2)}{H}\Bigr]+\Omega\Bigl[\frac{(\hat{a}^2+r^2)^2}{H}-\hat{a}^2\Bigl(\hat{a}^2\nonumber\\[4pt]
&\quad -\frac{4(\hat{a}^2\hat{B}^2-1)Mr}{\Delta_B}+\Bigl[1+\frac{4\hat{B}^2(\hat{a}^2\hat{B}^2-1)M^2}{\Delta_B^2}\Bigr]r^2\Bigr)\Bigr]\Bigr].
\label{eq:J1_KBR}
\end{align}
\begin{align}
&\mathcal{J}_2=\frac{1}{r^2}[\Delta_B^2r^5[(\hat{a}^2\hat{B}^2-1)\Omega-\hat{a}\hat{B}^2]^2-2(\hat{a}^2\hat{B}^2-1)\Delta_BMr^2H^2\nonumber\\[4pt]
&\quad \times(\hat{a}\Omega-1)^2]\Bigl[\hat{a}\Bigl[\frac{4\hat{B}^2(\hat{a}^2\hat{B}^2-1)M^2}{\Delta_B^2}-\frac{4(\hat{a}^2\hat{B}^2-1)M}{\Delta_Br}\nonumber\\[4pt]
&\quad +\frac{\hat{B}^2(\hat{a}^2+r^2)}{H}\Bigr]\Bigl[\Omega\Bigl(\frac{(\hat{a}^2+r^2)^2}{H}-\hat{a}^2\Bigl(\hat{a}^2\nonumber\\[4pt]
&\quad -\frac{4(\hat{a}^2\hat{B}^2-1)Mr}{\Delta_B}+\Bigl[1+\frac{4\hat{B}^2(\hat{a}^2\hat{B}^2-1)M^2}{\Delta_B^2}\Bigr]r^2\Bigr)\Bigr)\nonumber\\[4pt]
&\quad +\frac{\hat{a}}{H}\Bigl(-\hat{a}^2-r^2+H\Bigl[\hat{a}^2-\frac{4(\hat{a}^2\hat{B}^2-1)Mr}{\Delta_B}+\Bigl(1\nonumber\\[4pt]
&\quad +\frac{4\hat{B}^2(\hat{a}^2\hat{B}^2-1)M^2}{\Delta_B^2}\Bigr)r^2\Bigr]\Bigr)\Bigr]-\Bigl[\frac{(\hat{a}^2+r^2)^2}{H}-\hat{a}^2\Bigl(\hat{a}^2\nonumber\\[4pt]
&\quad -\frac{4(\hat{a}^2\hat{B}^2-1)Mr}{\Delta_B}+\Bigl[1+\frac{4\hat{B}^2(\hat{a}^2\hat{B}^2-1)M^2}{\Delta_B^2}\Bigr]r^2\Bigr)\Bigr]\nonumber\\[4pt]
&\quad \times\Bigl[\frac{4\hat{B}^2(\hat{a}^2\hat{B}^2-1)M^2(\hat{a}\Omega-1)}{\Delta_B^2}-\frac{4(\hat{a}^2\hat{B}^2-1)M(\hat{a}\Omega-1)}{\Delta_Br}\nonumber\\[4pt]
&\quad +\frac{-1-\hat{a}^2\hat{B}^2-\hat{B}^2r^2+\hat{a}\hat{B}^2(\hat{a}^2+r^2)\Omega}{H}\Bigr]\Bigr]+r^2(\hat{a}^2\hat{B}^2-1)\nonumber\\[4pt]
&\quad \times\Bigl[\frac{4\hat{B}^2(\hat{a}^2\hat{B}^2-1)M^2(\hat{a}\Omega-1)^2}{\Delta_B^2}-\frac{4(\hat{a}^2\hat{B}^2-1)M(\hat{a}\Omega-1)^2}{\Delta_Br}\nonumber\\[4pt]
&\quad +\frac{1+(\hat{a}^2+r^2)[\hat{B}^2(\hat{a}\Omega-1)^2-\Omega^2]}{H}\Bigr]\{2\Delta_BM[\hat{a}\nonumber\\[4pt]
&\quad \times(r^2(3+\hat{B}^2r^2)+\hat{a}^2(1-\hat{B}^2r^2))\Omega+\hat{a}^2(\hat{B}^2r^2-1)-2r^2]\nonumber\\[4pt]
&\quad +4\hat{B}^2(\hat{a}^2\hat{B}^2-1)M^2r^3(\hat{a}\Omega-1)-\Delta_B^2r^3\}.
\label{eq:J2_KBR}
\end{align}
\begin{align}
&\mathcal{J}_3=\sqrt{H}\{\Delta_B^2\hat{B}^2r^5[(\hat{a}^2\hat{B}^2-1)\Omega-\hat{a}\hat{B}^2]-4\hat{B}^4(\hat{a}^2\hat{B}^2-1)M^2r^5\nonumber\\*[4pt]
&\quad \times(\hat{a}\Omega-1)[(\hat{a}^2\hat{B}^2-1)\Omega-\hat{a}\hat{B}^2]-2(\hat{a}^2\hat{B}^2-1)\Delta_BM\nonumber\\*[4pt]
&\quad \times(\hat{a}\Omega-1)[3\hat{a}(\hat{a}\Omega-1)+3r^2[(1+\hat{a}^2\hat{B}^2)\Omega-\hat{a}\hat{B}^2]\nonumber\\*[4pt]
&\quad +\hat{B}^2r^4[(5-2\hat{a}^2\hat{B}^2)\Omega+2\hat{a}\hat{B}^2]]\}\frac{1}{r^2}\Bigl\{\hat{a}\Bigl[\frac{4\hat{B}^2(\hat{a}^2\hat{B}^2-1)M^2}{\Delta_B^2}\nonumber\\*[4pt]
&\quad -\frac{4(\hat{a}^2\hat{B}^2-1)M}{\Delta_Br}+\frac{\hat{B}^2(\hat{a}^2+r^2)}{H}\Bigr]\Bigl[\Omega\Bigl(\frac{(\hat{a}^2+r^2)^2}{H}-\hat{a}^2\Bigl[\hat{a}^2\nonumber\\*[4pt]
&\quad -\frac{4(\hat{a}^2\hat{B}^2-1)Mr}{\Delta_B}+\Bigl(1+\frac{4\hat{B}^2(\hat{a}^2\hat{B}^2-1)M^2}{\Delta_B^2}\Bigr)r^2\Bigr]\Bigr)\nonumber\\*[4pt]
&\quad +\frac{\hat{a}}{H}\Bigl(-\hat{a}^2-r^2+H\Bigl[\hat{a}^2-\frac{4(\hat{a}^2\hat{B}^2-1)Mr}{\Delta_B}+\Bigl(1\nonumber\\*[4pt]
&\quad +\frac{4\hat{B}^2(\hat{a}^2\hat{B}^2-1)M^2}{\Delta_B^2}\Bigr)r^2\Bigr]\Bigr)\Bigr]-\Bigl[\frac{(\hat{a}^2+r^2)^2}{H}-\hat{a}^2\Bigl[\hat{a}^2\nonumber\\*[4pt]
&\quad -\frac{4(\hat{a}^2\hat{B}^2-1)Mr}{\Delta_B}+\Bigl(1+\frac{4\hat{B}^2(\hat{a}^2\hat{B}^2-1)M^2}{\Delta_B^2}\Bigr)r^2\Bigr]\Bigr]\nonumber\\*[4pt]
&\quad \times\Bigl[\frac{4\hat{B}^2(\hat{a}^2\hat{B}^2-1)M^2(\hat{a}\Omega-1)}{\Delta_B^2}-\frac{4(\hat{a}^2\hat{B}^2-1)M(\hat{a}\Omega-1)}{\Delta_Br}\nonumber\\*[4pt]
&\quad +\frac{-1-\hat{a}^2\hat{B}^2-\hat{B}^2r^2+\hat{a}\hat{B}^2(\hat{a}^2+r^2)\Omega}{H}\Bigr]\Bigr\}.
\label{eq:J3_KBR}
\end{align}

\twocolumngrid

\bibliographystyle{apsrev4-1}
\bibliography{main}

%merlin.mbs apsrev4-1.bst 2010-07-25 4.21a (PWD, AO, DPC) hacked
%Control: key (0)
%Control: author (72) initials jnrlst
%Control: editor formatted (1) identically to author
%Control: production of article title (-1) disabled
%Control: page (0) single
%Control: year (1) truncated
%Control: production of eprint (0) enabled
\begin{thebibliography}{70}%
\makeatletter
\providecommand \@ifxundefined [1]{%
 \@ifx{#1\undefined}
}%
\providecommand \@ifnum [1]{%
 \ifnum #1\expandafter \@firstoftwo
 \else \expandafter \@secondoftwo
 \fi
}%
\providecommand \@ifx [1]{%
 \ifx #1\expandafter \@firstoftwo
 \else \expandafter \@secondoftwo
 \fi
}%
\providecommand \natexlab [1]{#1}%
\providecommand \enquote  [1]{``#1''}%
\providecommand \bibnamefont  [1]{#1}%
\providecommand \bibfnamefont [1]{#1}%
\providecommand \citenamefont [1]{#1}%
\providecommand \href@noop [0]{\@secondoftwo}%
\providecommand \href [0]{\begingroup \@sanitize@url \@href}%
\providecommand \@href[1]{\@@startlink{#1}\@@href}%
\providecommand \@@href[1]{\endgroup#1\@@endlink}%
\providecommand \@sanitize@url [0]{\catcode `\\12\catcode `\$12\catcode `\&12\catcode `\#12\catcode `\^12\catcode `\_12\catcode `\%12\relax}%
\providecommand \@@startlink[1]{}%
\providecommand \@@endlink[0]{}%
\providecommand \url  [0]{\begingroup\@sanitize@url \@url }%
\providecommand \@url [1]{\endgroup\@href {#1}{\urlprefix }}%
\providecommand \urlprefix  [0]{URL }%
\providecommand \Eprint [0]{\href }%
\providecommand \doibase [0]{http://dx.doi.org/}%
\providecommand \selectlanguage [0]{\@gobble}%
\providecommand \bibinfo  [0]{\@secondoftwo}%
\providecommand \bibfield  [0]{\@secondoftwo}%
\providecommand \translation [1]{[#1]}%
\providecommand \BibitemOpen [0]{}%
\providecommand \bibitemStop [0]{}%
\providecommand \bibitemNoStop [0]{.\EOS\space}%
\providecommand \EOS [0]{\spacefactor3000\relax}%
\providecommand \BibitemShut  [1]{\csname bibitem#1\endcsname}%
\let\auto@bib@innerbib\@empty
%</preamble>
\bibitem [{\citenamefont {Podolsky}\ and\ \citenamefont {Ovcharenko}(2025)}]{Podolsky:2025tle}%
  \BibitemOpen
  \bibfield  {author} {\bibinfo {author} {\bibfnamefont {J.}~\bibnamefont {Podolsky}}\ and\ \bibinfo {author} {\bibfnamefont {H.}~\bibnamefont {Ovcharenko}},\ }\href {\doibase 10.1103/rfgv-ybz5} {\bibfield  {journal} {\bibinfo  {journal} {Phys. Rev. Lett.}\ }\textbf {\bibinfo {volume} {135}},\ \bibinfo {pages} {181401} (\bibinfo {year} {2025})},\ \Eprint {http://arxiv.org/abs/2507.05199} {arXiv:2507.05199 [gr-qc]} \BibitemShut {NoStop}%
\bibitem [{\citenamefont {Bertotti}(1959)}]{Bertotti:1959pf}%
  \BibitemOpen
  \bibfield  {author} {\bibinfo {author} {\bibfnamefont {B.}~\bibnamefont {Bertotti}},\ }\href {\doibase 10.1103/PhysRev.116.1331} {\bibfield  {journal} {\bibinfo  {journal} {Phys. Rev.}\ }\textbf {\bibinfo {volume} {116}},\ \bibinfo {pages} {1331} (\bibinfo {year} {1959})}\BibitemShut {NoStop}%
\bibitem [{\citenamefont {Robinson}(1959)}]{Robinson:1959ev}%
  \BibitemOpen
  \bibfield  {author} {\bibinfo {author} {\bibfnamefont {I.}~\bibnamefont {Robinson}},\ }\href@noop {} {\bibfield  {journal} {\bibinfo  {journal} {Bull. Acad. Pol. Sci. Ser. Sci. Math. Astron. Phys.}\ }\textbf {\bibinfo {volume} {7}},\ \bibinfo {pages} {351} (\bibinfo {year} {1959})}\BibitemShut {NoStop}%
\bibitem [{\citenamefont {Melvin}(1964)}]{Melvin:1963qx}%
  \BibitemOpen
  \bibfield  {author} {\bibinfo {author} {\bibfnamefont {M.~A.}\ \bibnamefont {Melvin}},\ }\href {\doibase 10.1016/0031-9163(64)90801-7} {\bibfield  {journal} {\bibinfo  {journal} {Phys. Lett.}\ }\textbf {\bibinfo {volume} {8}},\ \bibinfo {pages} {65} (\bibinfo {year} {1964})}\BibitemShut {NoStop}%
\bibitem [{\citenamefont {Wang}\ \emph {et~al.}(2026)\citenamefont {Wang}, \citenamefont {Hou}, \citenamefont {Wan}, \citenamefont {Guo},\ and\ \citenamefont {Chen}}]{Wang:2025vsx}%
  \BibitemOpen
  \bibfield  {author} {\bibinfo {author} {\bibfnamefont {X.}~\bibnamefont {Wang}}, \bibinfo {author} {\bibfnamefont {Y.}~\bibnamefont {Hou}}, \bibinfo {author} {\bibfnamefont {X.}~\bibnamefont {Wan}}, \bibinfo {author} {\bibfnamefont {M.}~\bibnamefont {Guo}}, \ and\ \bibinfo {author} {\bibfnamefont {B.}~\bibnamefont {Chen}},\ }\href {\doibase 10.1088/1475-7516/2026/02/050} {\bibfield  {journal} {\bibinfo  {journal} {JCAP}\ }\textbf {\bibinfo {volume} {02}},\ \bibinfo {pages} {050} (\bibinfo {year} {2026})},\ \Eprint {http://arxiv.org/abs/2507.22494} {arXiv:2507.22494 [gr-qc]} \BibitemShut {NoStop}%
\bibitem [{\citenamefont {Wang}(2026)}]{Wang:2025bjf}%
  \BibitemOpen
  \bibfield  {author} {\bibinfo {author} {\bibfnamefont {T.}~\bibnamefont {Wang}},\ }\href {\doibase 10.1016/j.physletb.2026.140913} {\bibfield  {journal} {\bibinfo  {journal} {Phys. Lett. B}\ }\textbf {\bibinfo {volume} {881}},\ \bibinfo {pages} {140913} (\bibinfo {year} {2026})},\ \Eprint {http://arxiv.org/abs/2508.04684} {arXiv:2508.04684 [gr-qc]} \BibitemShut {NoStop}%
\bibitem [{\citenamefont {Mustafa}\ \emph {et~al.}(2026)\citenamefont {Mustafa}, \citenamefont {Donmez}, \citenamefont {Gogoi}, \citenamefont {Ghosh}, \citenamefont {Hussain},\ and\ \citenamefont {Yuan}}]{Mustafa:2026gly}%
  \BibitemOpen
  \bibfield  {author} {\bibinfo {author} {\bibfnamefont {G.}~\bibnamefont {Mustafa}}, \bibinfo {author} {\bibfnamefont {O.}~\bibnamefont {Donmez}}, \bibinfo {author} {\bibfnamefont {D.~J.}\ \bibnamefont {Gogoi}}, \bibinfo {author} {\bibfnamefont {S.~G.}\ \bibnamefont {Ghosh}}, \bibinfo {author} {\bibfnamefont {I.}~\bibnamefont {Hussain}}, \ and\ \bibinfo {author} {\bibfnamefont {C.}~\bibnamefont {Yuan}},\ }\href {\doibase 10.1088/1475-7516/2026/07/065} {\bibfield  {journal} {\bibinfo  {journal} {JCAP}\ }\textbf {\bibinfo {volume} {07}},\ \bibinfo {pages} {065} (\bibinfo {year} {2026})},\ \Eprint {http://arxiv.org/abs/2602.08911} {arXiv:2602.08911 [gr-qc]} \BibitemShut {NoStop}%
\bibitem [{\citenamefont {Zhang}\ and\ \citenamefont {Wei}(2026)}]{Zhang:2025ole}%
  \BibitemOpen
  \bibfield  {author} {\bibinfo {author} {\bibfnamefont {Y.-K.}\ \bibnamefont {Zhang}}\ and\ \bibinfo {author} {\bibfnamefont {S.-W.}\ \bibnamefont {Wei}},\ }\href {\doibase 10.1103/dmh3-ht32} {\bibfield  {journal} {\bibinfo  {journal} {Phys. Rev. D}\ }\textbf {\bibinfo {volume} {113}},\ \bibinfo {pages} {104024} (\bibinfo {year} {2026})},\ \Eprint {http://arxiv.org/abs/2510.07914} {arXiv:2510.07914 [gr-qc]} \BibitemShut {NoStop}%
\bibitem [{\citenamefont {Timogiannis}\ \emph {et~al.}(2023)\citenamefont {Timogiannis}, \citenamefont {Lukes-Gerakopoulos},\ and\ \citenamefont {Apostolatos}}]{Timogiannis:2023pop}%
  \BibitemOpen
  \bibfield  {author} {\bibinfo {author} {\bibfnamefont {I.}~\bibnamefont {Timogiannis}}, \bibinfo {author} {\bibfnamefont {G.}~\bibnamefont {Lukes-Gerakopoulos}}, \ and\ \bibinfo {author} {\bibfnamefont {T.~A.}\ \bibnamefont {Apostolatos}},\ }\href {\doibase 10.1103/PhysRevD.108.084023} {\bibfield  {journal} {\bibinfo  {journal} {Phys. Rev. D}\ }\textbf {\bibinfo {volume} {108}},\ \bibinfo {pages} {084023} (\bibinfo {year} {2023})},\ \Eprint {http://arxiv.org/abs/2306.11558} {arXiv:2306.11558 [gr-qc]} \BibitemShut {NoStop}%
\bibitem [{\citenamefont {Shahzadi}\ \emph {et~al.}(2025)\citenamefont {Shahzadi}, \citenamefont {Lukes-Gerakopoulos},\ and\ \citenamefont {Kolo{\v{s}}}}]{Shahzadi:2025ebj}%
  \BibitemOpen
  \bibfield  {author} {\bibinfo {author} {\bibfnamefont {M.}~\bibnamefont {Shahzadi}}, \bibinfo {author} {\bibfnamefont {G.}~\bibnamefont {Lukes-Gerakopoulos}}, \ and\ \bibinfo {author} {\bibfnamefont {M.}~\bibnamefont {Kolo{\v{s}}}},\ }\href {\doibase 10.1103/wkcy-38fh} {\bibfield  {journal} {\bibinfo  {journal} {Phys. Rev. D}\ }\textbf {\bibinfo {volume} {112}},\ \bibinfo {pages} {064013} (\bibinfo {year} {2025})},\ \Eprint {http://arxiv.org/abs/2505.16783} {arXiv:2505.16783 [gr-qc]} \BibitemShut {NoStop}%
\bibitem [{\citenamefont {Bini}\ \emph {et~al.}(2015)\citenamefont {Bini}, \citenamefont {Faye},\ and\ \citenamefont {Geralico}}]{Bini:2015zya}%
  \BibitemOpen
  \bibfield  {author} {\bibinfo {author} {\bibfnamefont {D.}~\bibnamefont {Bini}}, \bibinfo {author} {\bibfnamefont {G.}~\bibnamefont {Faye}}, \ and\ \bibinfo {author} {\bibfnamefont {A.}~\bibnamefont {Geralico}},\ }\href {\doibase 10.1103/PhysRevD.92.104003} {\bibfield  {journal} {\bibinfo  {journal} {Phys. Rev. D}\ }\textbf {\bibinfo {volume} {92}},\ \bibinfo {pages} {104003} (\bibinfo {year} {2015})},\ \Eprint {http://arxiv.org/abs/1507.07441} {arXiv:1507.07441 [gr-qc]} \BibitemShut {NoStop}%
\bibitem [{\citenamefont {Bini}\ and\ \citenamefont {Geralico}(2014)}]{Bini:2013uwa}%
  \BibitemOpen
  \bibfield  {author} {\bibinfo {author} {\bibfnamefont {D.}~\bibnamefont {Bini}}\ and\ \bibinfo {author} {\bibfnamefont {A.}~\bibnamefont {Geralico}},\ }\href {\doibase 10.1103/PhysRevD.89.044013} {\bibfield  {journal} {\bibinfo  {journal} {Phys. Rev. D}\ }\textbf {\bibinfo {volume} {89}},\ \bibinfo {pages} {044013} (\bibinfo {year} {2014})},\ \Eprint {http://arxiv.org/abs/1311.7512} {arXiv:1311.7512 [gr-qc]} \BibitemShut {NoStop}%
\bibitem [{\citenamefont {Steinhoff}\ and\ \citenamefont {Puetzfeld}(2012)}]{Steinhoff:2012rw}%
  \BibitemOpen
  \bibfield  {author} {\bibinfo {author} {\bibfnamefont {J.}~\bibnamefont {Steinhoff}}\ and\ \bibinfo {author} {\bibfnamefont {D.}~\bibnamefont {Puetzfeld}},\ }\href {\doibase 10.1103/PhysRevD.86.044033} {\bibfield  {journal} {\bibinfo  {journal} {Phys. Rev. D}\ }\textbf {\bibinfo {volume} {86}},\ \bibinfo {pages} {044033} (\bibinfo {year} {2012})},\ \Eprint {http://arxiv.org/abs/1205.3926} {arXiv:1205.3926 [gr-qc]} \BibitemShut {NoStop}%
\bibitem [{\citenamefont {Bini}\ and\ \citenamefont {Geralico}(2013)}]{Bini:2013rrx}%
  \BibitemOpen
  \bibfield  {author} {\bibinfo {author} {\bibfnamefont {D.}~\bibnamefont {Bini}}\ and\ \bibinfo {author} {\bibfnamefont {A.}~\bibnamefont {Geralico}},\ }\href {\doibase 10.1103/PhysRevD.87.024028} {\bibfield  {journal} {\bibinfo  {journal} {Phys. Rev. D}\ }\textbf {\bibinfo {volume} {87}},\ \bibinfo {pages} {024028} (\bibinfo {year} {2013})},\ \Eprint {http://arxiv.org/abs/1408.5261} {arXiv:1408.5261 [gr-qc]} \BibitemShut {NoStop}%
\bibitem [{\citenamefont {Rahman}\ and\ \citenamefont {Bhattacharyya}(2023)}]{Rahman:2021eay}%
  \BibitemOpen
  \bibfield  {author} {\bibinfo {author} {\bibfnamefont {M.}~\bibnamefont {Rahman}}\ and\ \bibinfo {author} {\bibfnamefont {A.}~\bibnamefont {Bhattacharyya}},\ }\href {\doibase 10.1103/PhysRevD.107.024006} {\bibfield  {journal} {\bibinfo  {journal} {Phys. Rev. D}\ }\textbf {\bibinfo {volume} {107}},\ \bibinfo {pages} {024006} (\bibinfo {year} {2023})},\ \Eprint {http://arxiv.org/abs/2112.13869} {arXiv:2112.13869 [gr-qc]} \BibitemShut {NoStop}%
\bibitem [{\citenamefont {Li}\ \emph {et~al.}(2022)\citenamefont {Li}, \citenamefont {Wu}, \citenamefont {Leung},\ and\ \citenamefont {Singh}}]{Li:2021fyp}%
  \BibitemOpen
  \bibfield  {author} {\bibinfo {author} {\bibfnamefont {K.~J.}\ \bibnamefont {Li}}, \bibinfo {author} {\bibfnamefont {K.}~\bibnamefont {Wu}}, \bibinfo {author} {\bibfnamefont {P.~K.}\ \bibnamefont {Leung}}, \ and\ \bibinfo {author} {\bibfnamefont {D.}~\bibnamefont {Singh}},\ }\href {\doibase 10.1093/mnras/stab2925} {\bibfield  {journal} {\bibinfo  {journal} {Mon. Not. Roy. Astron. Soc.}\ }\textbf {\bibinfo {volume} {511}},\ \bibinfo {pages} {3602} (\bibinfo {year} {2022})},\ \Eprint {http://arxiv.org/abs/2110.03494} {arXiv:2110.03494 [astro-ph.HE]} \BibitemShut {NoStop}%
\bibitem [{\citenamefont {Vines}\ \emph {et~al.}(2016)\citenamefont {Vines}, \citenamefont {Kunst}, \citenamefont {Steinhoff},\ and\ \citenamefont {Hinderer}}]{Vines:2016unv}%
  \BibitemOpen
  \bibfield  {author} {\bibinfo {author} {\bibfnamefont {J.}~\bibnamefont {Vines}}, \bibinfo {author} {\bibfnamefont {D.}~\bibnamefont {Kunst}}, \bibinfo {author} {\bibfnamefont {J.}~\bibnamefont {Steinhoff}}, \ and\ \bibinfo {author} {\bibfnamefont {T.}~\bibnamefont {Hinderer}},\ }\href {\doibase 10.1103/PhysRevD.104.029902} {\bibfield  {journal} {\bibinfo  {journal} {Phys. Rev. D}\ }\textbf {\bibinfo {volume} {93}},\ \bibinfo {pages} {103008} (\bibinfo {year} {2016})},\ \bibinfo {note} {[Erratum: Phys.Rev.D 104, 029902 (2021)]},\ \Eprint {http://arxiv.org/abs/1601.07529} {arXiv:1601.07529 [gr-qc]} \BibitemShut {NoStop}%
\bibitem [{\citenamefont {Mukherjee}\ \emph {et~al.}(2022)\citenamefont {Mukherjee}, \citenamefont {Lukes-Gerakopoulos},\ and\ \citenamefont {Nayak}}]{Mukherjee:2019keh}%
  \BibitemOpen
  \bibfield  {author} {\bibinfo {author} {\bibfnamefont {S.}~\bibnamefont {Mukherjee}}, \bibinfo {author} {\bibfnamefont {G.}~\bibnamefont {Lukes-Gerakopoulos}}, \ and\ \bibinfo {author} {\bibfnamefont {R.~K.}\ \bibnamefont {Nayak}},\ }\href {\doibase 10.1007/s10714-022-02985-6} {\bibfield  {journal} {\bibinfo  {journal} {Gen. Rel. Grav.}\ }\textbf {\bibinfo {volume} {54}},\ \bibinfo {pages} {113} (\bibinfo {year} {2022})},\ \Eprint {http://arxiv.org/abs/1907.05659} {arXiv:1907.05659 [gr-qc]} \BibitemShut {NoStop}%
\bibitem [{\citenamefont {Zhang}\ and\ \citenamefont {Jiang}(2022)}]{Zhang:2022tlk}%
  \BibitemOpen
  \bibfield  {author} {\bibinfo {author} {\bibfnamefont {M.}~\bibnamefont {Zhang}}\ and\ \bibinfo {author} {\bibfnamefont {J.}~\bibnamefont {Jiang}},\ }\href {\doibase 10.1016/j.physletb.2022.137476} {\bibfield  {journal} {\bibinfo  {journal} {Phys. Lett. B}\ }\textbf {\bibinfo {volume} {834}},\ \bibinfo {pages} {137476} (\bibinfo {year} {2022})},\ \Eprint {http://arxiv.org/abs/2210.00959} {arXiv:2210.00959 [gr-qc]} \BibitemShut {NoStop}%
\bibitem [{\citenamefont {Sang}\ \emph {et~al.}(2023)\citenamefont {Sang}, \citenamefont {Jiang},\ and\ \citenamefont {Zhang}}]{Sang:2023iyy}%
  \BibitemOpen
  \bibfield  {author} {\bibinfo {author} {\bibfnamefont {A.}~\bibnamefont {Sang}}, \bibinfo {author} {\bibfnamefont {J.}~\bibnamefont {Jiang}}, \ and\ \bibinfo {author} {\bibfnamefont {M.}~\bibnamefont {Zhang}},\ }\href {\doibase 10.1140/epjc/s10052-023-12171-w} {\bibfield  {journal} {\bibinfo  {journal} {Eur. Phys. J. C}\ }\textbf {\bibinfo {volume} {83}},\ \bibinfo {pages} {976} (\bibinfo {year} {2023})},\ \Eprint {http://arxiv.org/abs/2307.10619} {arXiv:2307.10619 [gr-qc]} \BibitemShut {NoStop}%
\bibitem [{\citenamefont {Skoup{\'y}}\ and\ \citenamefont {Lukes-Gerakopoulos}(2021)}]{Skoupy:2021asz}%
  \BibitemOpen
  \bibfield  {author} {\bibinfo {author} {\bibfnamefont {V.}~\bibnamefont {Skoup{\'y}}}\ and\ \bibinfo {author} {\bibfnamefont {G.}~\bibnamefont {Lukes-Gerakopoulos}},\ }\href {\doibase 10.1103/PhysRevD.103.104045} {\bibfield  {journal} {\bibinfo  {journal} {Phys. Rev. D}\ }\textbf {\bibinfo {volume} {103}},\ \bibinfo {pages} {104045} (\bibinfo {year} {2021})},\ \Eprint {http://arxiv.org/abs/2102.04819} {arXiv:2102.04819 [gr-qc]} \BibitemShut {NoStop}%
\bibitem [{\citenamefont {Piovano}\ \emph {et~al.}(2021)\citenamefont {Piovano}, \citenamefont {Brito}, \citenamefont {Maselli},\ and\ \citenamefont {Pani}}]{Piovano:2021iwv}%
  \BibitemOpen
  \bibfield  {author} {\bibinfo {author} {\bibfnamefont {G.~A.}\ \bibnamefont {Piovano}}, \bibinfo {author} {\bibfnamefont {R.}~\bibnamefont {Brito}}, \bibinfo {author} {\bibfnamefont {A.}~\bibnamefont {Maselli}}, \ and\ \bibinfo {author} {\bibfnamefont {P.}~\bibnamefont {Pani}},\ }\href {\doibase 10.1103/PhysRevD.104.124019} {\bibfield  {journal} {\bibinfo  {journal} {Phys. Rev. D}\ }\textbf {\bibinfo {volume} {104}},\ \bibinfo {pages} {124019} (\bibinfo {year} {2021})},\ \Eprint {http://arxiv.org/abs/2105.07083} {arXiv:2105.07083 [gr-qc]} \BibitemShut {NoStop}%
\bibitem [{\citenamefont {{Kolo{\v{s}}}}\ \emph {et~al.}(2023)\citenamefont {{Kolo{\v{s}}}}, \citenamefont {{Shahzadi}},\ and\ \citenamefont {{Tursunov}}}]{Martin:2023:EPJC:}%
  \BibitemOpen
  \bibfield  {author} {\bibinfo {author} {\bibfnamefont {M.}~\bibnamefont {{Kolo{\v{s}}}}}, \bibinfo {author} {\bibfnamefont {M.}~\bibnamefont {{Shahzadi}}}, \ and\ \bibinfo {author} {\bibfnamefont {A.}~\bibnamefont {{Tursunov}}},\ }\href {\doibase 10.1140/epjc/s10052-023-11498-8} {\bibfield  {journal} {\bibinfo  {journal} {European Physical Journal C}\ }\textbf {\bibinfo {volume} {83}},\ \bibinfo {eid} {323} (\bibinfo {year} {2023})},\ \Eprint {http://arxiv.org/abs/2304.13603} {arXiv:2304.13603 [gr-qc]} \BibitemShut {NoStop}%
\bibitem [{\citenamefont {{Shahzadi}}\ \emph {et~al.}(2026)\citenamefont {{Shahzadi}}, \citenamefont {{Kolo{\v{s}}}}, \citenamefont {{Zelenka}},\ and\ \citenamefont {{Lukes-Gerakopoulos}}}]{Shahzadi:2026PhRvD:}%
  \BibitemOpen
  \bibfield  {author} {\bibinfo {author} {\bibfnamefont {M.}~\bibnamefont {{Shahzadi}}}, \bibinfo {author} {\bibfnamefont {M.}~\bibnamefont {{Kolo{\v{s}}}}}, \bibinfo {author} {\bibfnamefont {O.}~\bibnamefont {{Zelenka}}}, \ and\ \bibinfo {author} {\bibfnamefont {G.}~\bibnamefont {{Lukes-Gerakopoulos}}},\ }\href {\doibase 10.1103/jp9y-5qwl} {\bibfield  {journal} {\bibinfo  {journal} {\prd}\ }\textbf {\bibinfo {volume} {114}},\ \bibinfo {eid} {024085} (\bibinfo {year} {2026})},\ \Eprint {http://arxiv.org/abs/2605.02084} {arXiv:2605.02084 [gr-qc]} \BibitemShut {NoStop}%
\bibitem [{\citenamefont {{Shahzadi}}\ \emph {et~al.}(2023)\citenamefont {{Shahzadi}}, \citenamefont {{Kolo{\v{s}}}}, \citenamefont {{Saleem}}, \citenamefont {{Habib}},\ and\ \citenamefont {{Eduarte-Rojas}}}]{Shahzadi:2023PhRvD}%
  \BibitemOpen
  \bibfield  {author} {\bibinfo {author} {\bibfnamefont {M.}~\bibnamefont {{Shahzadi}}}, \bibinfo {author} {\bibfnamefont {M.}~\bibnamefont {{Kolo{\v{s}}}}}, \bibinfo {author} {\bibfnamefont {R.}~\bibnamefont {{Saleem}}}, \bibinfo {author} {\bibfnamefont {Y.}~\bibnamefont {{Habib}}}, \ and\ \bibinfo {author} {\bibfnamefont {A.}~\bibnamefont {{Eduarte-Rojas}}},\ }\href {\doibase 10.1103/PhysRevD.108.103006} {\bibfield  {journal} {\bibinfo  {journal} {\prd}\ }\textbf {\bibinfo {volume} {108}},\ \bibinfo {eid} {103006} (\bibinfo {year} {2023})},\ \Eprint {http://arxiv.org/abs/2310.04514} {arXiv:2310.04514 [gr-qc]} \BibitemShut {NoStop}%
\bibitem [{\citenamefont {Barausse}\ \emph {et~al.}(2009)\citenamefont {Barausse}, \citenamefont {Racine},\ and\ \citenamefont {Buonanno}}]{Barausse:2009aa}%
  \BibitemOpen
  \bibfield  {author} {\bibinfo {author} {\bibfnamefont {E.}~\bibnamefont {Barausse}}, \bibinfo {author} {\bibfnamefont {E.}~\bibnamefont {Racine}}, \ and\ \bibinfo {author} {\bibfnamefont {A.}~\bibnamefont {Buonanno}},\ }\href {\doibase 10.1103/PhysRevD.85.069904} {\bibfield  {journal} {\bibinfo  {journal} {Phys. Rev. D}\ }\textbf {\bibinfo {volume} {80}},\ \bibinfo {pages} {104025} (\bibinfo {year} {2009})},\ \bibinfo {note} {[Erratum: Phys.Rev.D 85, 069904 (2012)]},\ \Eprint {http://arxiv.org/abs/0907.4745} {arXiv:0907.4745 [gr-qc]} \BibitemShut {NoStop}%
\bibitem [{\citenamefont {Bailey}\ and\ \citenamefont {Israel}(1975)}]{Bailey:1975fe}%
  \BibitemOpen
  \bibfield  {author} {\bibinfo {author} {\bibfnamefont {I.}~\bibnamefont {Bailey}}\ and\ \bibinfo {author} {\bibfnamefont {W.}~\bibnamefont {Israel}},\ }\href {\doibase 10.1007/BF01609434} {\bibfield  {journal} {\bibinfo  {journal} {Commun. Math. Phys.}\ }\textbf {\bibinfo {volume} {42}},\ \bibinfo {pages} {65} (\bibinfo {year} {1975})}\BibitemShut {NoStop}%
\bibitem [{\citenamefont {Ramond}(2025)}]{Ramond:2024ozy}%
  \BibitemOpen
  \bibfield  {author} {\bibinfo {author} {\bibfnamefont {P.}~\bibnamefont {Ramond}},\ }\href {\doibase 10.1088/1361-6382/adb197} {\bibfield  {journal} {\bibinfo  {journal} {Class. Quant. Grav.}\ }\textbf {\bibinfo {volume} {42}},\ \bibinfo {pages} {065019} (\bibinfo {year} {2025})},\ \Eprint {http://arxiv.org/abs/2402.02670} {arXiv:2402.02670 [gr-qc]} \BibitemShut {NoStop}%
\bibitem [{\citenamefont {Timogiannis}\ \emph {et~al.}(2021)\citenamefont {Timogiannis}, \citenamefont {Lukes-Gerakopoulos},\ and\ \citenamefont {Apostolatos}}]{Timogiannis:2021ung}%
  \BibitemOpen
  \bibfield  {author} {\bibinfo {author} {\bibfnamefont {I.}~\bibnamefont {Timogiannis}}, \bibinfo {author} {\bibfnamefont {G.}~\bibnamefont {Lukes-Gerakopoulos}}, \ and\ \bibinfo {author} {\bibfnamefont {T.~A.}\ \bibnamefont {Apostolatos}},\ }\href {\doibase 10.1103/PhysRevD.104.024042} {\bibfield  {journal} {\bibinfo  {journal} {Phys. Rev. D}\ }\textbf {\bibinfo {volume} {104}},\ \bibinfo {pages} {024042} (\bibinfo {year} {2021})},\ \Eprint {http://arxiv.org/abs/2104.11183} {arXiv:2104.11183 [gr-qc]} \BibitemShut {NoStop}%
\bibitem [{\citenamefont {Timogiannis}\ \emph {et~al.}(2022)\citenamefont {Timogiannis}, \citenamefont {Lukes-Gerakopoulos},\ and\ \citenamefont {Apostolatos}}]{Timogiannis:2022bks}%
  \BibitemOpen
  \bibfield  {author} {\bibinfo {author} {\bibfnamefont {I.}~\bibnamefont {Timogiannis}}, \bibinfo {author} {\bibfnamefont {G.}~\bibnamefont {Lukes-Gerakopoulos}}, \ and\ \bibinfo {author} {\bibfnamefont {T.~A.}\ \bibnamefont {Apostolatos}},\ }\href {\doibase 10.1103/PhysRevD.106.044039} {\bibfield  {journal} {\bibinfo  {journal} {Phys. Rev. D}\ }\textbf {\bibinfo {volume} {106}},\ \bibinfo {pages} {044039} (\bibinfo {year} {2022})},\ \Eprint {http://arxiv.org/abs/2206.11149} {arXiv:2206.11149 [gr-qc]} \BibitemShut {NoStop}%
\bibitem [{\citenamefont {Piovano}\ \emph {et~al.}(2025)\citenamefont {Piovano}, \citenamefont {Pantelidou}, \citenamefont {Mac~Uilliam},\ and\ \citenamefont {Witzany}}]{Piovano:2024yks}%
  \BibitemOpen
  \bibfield  {author} {\bibinfo {author} {\bibfnamefont {G.~A.}\ \bibnamefont {Piovano}}, \bibinfo {author} {\bibfnamefont {C.}~\bibnamefont {Pantelidou}}, \bibinfo {author} {\bibfnamefont {J.}~\bibnamefont {Mac~Uilliam}}, \ and\ \bibinfo {author} {\bibfnamefont {V.}~\bibnamefont {Witzany}},\ }\href {\doibase 10.1103/PhysRevD.111.044009} {\bibfield  {journal} {\bibinfo  {journal} {Phys. Rev. D}\ }\textbf {\bibinfo {volume} {111}},\ \bibinfo {pages} {044009} (\bibinfo {year} {2025})},\ \Eprint {http://arxiv.org/abs/2410.05769} {arXiv:2410.05769 [gr-qc]} \BibitemShut {NoStop}%
\bibitem [{\citenamefont {Comp{\`e}re}\ \emph {et~al.}(2023)\citenamefont {Comp{\`e}re}, \citenamefont {Druart},\ and\ \citenamefont {Vines}}]{Compere:2023alp}%
  \BibitemOpen
  \bibfield  {author} {\bibinfo {author} {\bibfnamefont {G.}~\bibnamefont {Comp{\`e}re}}, \bibinfo {author} {\bibfnamefont {A.}~\bibnamefont {Druart}}, \ and\ \bibinfo {author} {\bibfnamefont {J.}~\bibnamefont {Vines}},\ }\href {\doibase 10.21468/SciPostPhys.15.6.226} {\bibfield  {journal} {\bibinfo  {journal} {SciPost Phys.}\ }\textbf {\bibinfo {volume} {15}},\ \bibinfo {pages} {226} (\bibinfo {year} {2023})},\ \Eprint {http://arxiv.org/abs/2302.14549} {arXiv:2302.14549 [gr-qc]} \BibitemShut {NoStop}%
\bibitem [{\citenamefont {Harte}(2020)}]{Harte:2020ols}%
  \BibitemOpen
  \bibfield  {author} {\bibinfo {author} {\bibfnamefont {A.~I.}\ \bibnamefont {Harte}},\ }\href {\doibase 10.1103/PhysRevD.102.124075} {\bibfield  {journal} {\bibinfo  {journal} {Phys. Rev. D}\ }\textbf {\bibinfo {volume} {102}},\ \bibinfo {pages} {124075} (\bibinfo {year} {2020})},\ \Eprint {http://arxiv.org/abs/2011.00110} {arXiv:2011.00110 [gr-qc]} \BibitemShut {NoStop}%
\bibitem [{\citenamefont {Lukes-Gerakopoulos}\ \emph {et~al.}(2014)\citenamefont {Lukes-Gerakopoulos}, \citenamefont {Seyrich},\ and\ \citenamefont {Kunst}}]{Lukes-Gerakopoulos:2014dma}%
  \BibitemOpen
  \bibfield  {author} {\bibinfo {author} {\bibfnamefont {G.}~\bibnamefont {Lukes-Gerakopoulos}}, \bibinfo {author} {\bibfnamefont {J.}~\bibnamefont {Seyrich}}, \ and\ \bibinfo {author} {\bibfnamefont {D.}~\bibnamefont {Kunst}},\ }\href {\doibase 10.1103/PhysRevD.90.104019} {\bibfield  {journal} {\bibinfo  {journal} {Phys. Rev. D}\ }\textbf {\bibinfo {volume} {90}},\ \bibinfo {pages} {104019} (\bibinfo {year} {2014})},\ \Eprint {http://arxiv.org/abs/1409.4314} {arXiv:1409.4314 [gr-qc]} \BibitemShut {NoStop}%
\bibitem [{\citenamefont {Kunst}\ \emph {et~al.}(2016)\citenamefont {Kunst}, \citenamefont {Ledvinka}, \citenamefont {Lukes-Gerakopoulos},\ and\ \citenamefont {Seyrich}}]{Kunst:2015tla}%
  \BibitemOpen
  \bibfield  {author} {\bibinfo {author} {\bibfnamefont {D.}~\bibnamefont {Kunst}}, \bibinfo {author} {\bibfnamefont {T.}~\bibnamefont {Ledvinka}}, \bibinfo {author} {\bibfnamefont {G.}~\bibnamefont {Lukes-Gerakopoulos}}, \ and\ \bibinfo {author} {\bibfnamefont {J.}~\bibnamefont {Seyrich}},\ }\href {\doibase 10.1103/PhysRevD.93.044004} {\bibfield  {journal} {\bibinfo  {journal} {Phys. Rev. D}\ }\textbf {\bibinfo {volume} {93}},\ \bibinfo {pages} {044004} (\bibinfo {year} {2016})},\ \Eprint {http://arxiv.org/abs/1506.01473} {arXiv:1506.01473 [gr-qc]} \BibitemShut {NoStop}%
\bibitem [{\citenamefont {Zelenka}\ \emph {et~al.}(2020)\citenamefont {Zelenka}, \citenamefont {Lukes-Gerakopoulos}, \citenamefont {Witzany},\ and\ \citenamefont {Kop{\'a}{\v{c}}ek}}]{Zelenka:2019nyp}%
  \BibitemOpen
  \bibfield  {author} {\bibinfo {author} {\bibfnamefont {O.}~\bibnamefont {Zelenka}}, \bibinfo {author} {\bibfnamefont {G.}~\bibnamefont {Lukes-Gerakopoulos}}, \bibinfo {author} {\bibfnamefont {V.}~\bibnamefont {Witzany}}, \ and\ \bibinfo {author} {\bibfnamefont {O.}~\bibnamefont {Kop{\'a}{\v{c}}ek}},\ }\href {\doibase 10.1103/PhysRevD.101.024037} {\bibfield  {journal} {\bibinfo  {journal} {Phys. Rev. D}\ }\textbf {\bibinfo {volume} {101}},\ \bibinfo {pages} {024037} (\bibinfo {year} {2020})},\ \Eprint {http://arxiv.org/abs/1911.00414} {arXiv:1911.00414 [gr-qc]} \BibitemShut {NoStop}%
\bibitem [{\citenamefont {Singh}\ \emph {et~al.}(2026)\citenamefont {Singh}, \citenamefont {Kala}, \citenamefont {Nandan}, \citenamefont {Yousaf}, \citenamefont {Atamurotov},\ and\ \citenamefont {Mustafa}}]{Singh:2026rbz}%
  \BibitemOpen
  \bibfield  {author} {\bibinfo {author} {\bibfnamefont {P.}~\bibnamefont {Singh}}, \bibinfo {author} {\bibfnamefont {S.}~\bibnamefont {Kala}}, \bibinfo {author} {\bibfnamefont {H.}~\bibnamefont {Nandan}}, \bibinfo {author} {\bibfnamefont {M.}~\bibnamefont {Yousaf}}, \bibinfo {author} {\bibfnamefont {F.}~\bibnamefont {Atamurotov}}, \ and\ \bibinfo {author} {\bibfnamefont {G.}~\bibnamefont {Mustafa}},\ }\href {\doibase 10.1016/j.chaos.2026.118379} {\bibfield  {journal} {\bibinfo  {journal} {Chaos, Solitons {\&}; Fractals}\ }\textbf {\bibinfo {volume} {208}},\ \bibinfo {pages} {118379} (\bibinfo {year} {2026})}\BibitemShut {NoStop}%
\bibitem [{\citenamefont {Azhar}\ \emph {et~al.}(2026)\citenamefont {Azhar}, \citenamefont {Kala}, \citenamefont {Gao}, \citenamefont {Yousaf},\ and\ \citenamefont {Mustafa}}]{Azhar:2026vpk}%
  \BibitemOpen
  \bibfield  {author} {\bibinfo {author} {\bibfnamefont {A.}~\bibnamefont {Azhar}}, \bibinfo {author} {\bibfnamefont {S.}~\bibnamefont {Kala}}, \bibinfo {author} {\bibfnamefont {X.}~\bibnamefont {Gao}}, \bibinfo {author} {\bibfnamefont {M.}~\bibnamefont {Yousaf}}, \ and\ \bibinfo {author} {\bibfnamefont {G.}~\bibnamefont {Mustafa}},\ }\href@noop {} {\  (\bibinfo {year} {2026})},\ \Eprint {http://arxiv.org/abs/2612.36665} {arXiv:2612.36665 [gr-qc]} \BibitemShut {NoStop}%
\bibitem [{\citenamefont {Kala}\ \emph {et~al.}(2026{\natexlab{a}})\citenamefont {Kala}, \citenamefont {Singh}, \citenamefont {Yousaf}, \citenamefont {Nandan}, \citenamefont {Atamurotov},\ and\ \citenamefont {Mustafa}}]{Kala:2026zuf}%
  \BibitemOpen
  \bibfield  {author} {\bibinfo {author} {\bibfnamefont {S.}~\bibnamefont {Kala}}, \bibinfo {author} {\bibfnamefont {P.}~\bibnamefont {Singh}}, \bibinfo {author} {\bibfnamefont {M.}~\bibnamefont {Yousaf}}, \bibinfo {author} {\bibfnamefont {H.}~\bibnamefont {Nandan}}, \bibinfo {author} {\bibfnamefont {F.}~\bibnamefont {Atamurotov}}, \ and\ \bibinfo {author} {\bibfnamefont {G.}~\bibnamefont {Mustafa}},\ }\href {\doibase 10.1016/j.chaos.2026.119360} {\bibfield  {journal} {\bibinfo  {journal} {Chaos Solitons Fractals}\ }\textbf {\bibinfo {volume} {213}},\ \bibinfo {pages} {119360} (\bibinfo {year} {2026}{\natexlab{a}})}\BibitemShut {NoStop}%
\bibitem [{\citenamefont {Kala}\ \emph {et~al.}(2027)\citenamefont {Kala}, \citenamefont {Yousaf}, \citenamefont {Yuan},\ and\ \citenamefont {Mustafa}}]{Kala:2026big}%
  \BibitemOpen
  \bibfield  {author} {\bibinfo {author} {\bibfnamefont {S.}~\bibnamefont {Kala}}, \bibinfo {author} {\bibfnamefont {M.}~\bibnamefont {Yousaf}}, \bibinfo {author} {\bibfnamefont {C.}~\bibnamefont {Yuan}}, \ and\ \bibinfo {author} {\bibfnamefont {G.}~\bibnamefont {Mustafa}},\ }\href {\doibase 10.1016/j.chaos.2026.119537} {\bibfield  {journal} {\bibinfo  {journal} {Chaos Solitons Fractals}\ }\textbf {\bibinfo {volume} {215}},\ \bibinfo {pages} {119537} (\bibinfo {year} {2027})}\BibitemShut {NoStop}%
\bibitem [{\citenamefont {Kala}\ \emph {et~al.}(2026{\natexlab{b}})\citenamefont {Kala}, \citenamefont {Yousaf}, \citenamefont {Singh}, \citenamefont {Javed}, \citenamefont {Nandan},\ and\ \citenamefont {Mustafa}}]{Kala:2026ino}%
  \BibitemOpen
  \bibfield  {author} {\bibinfo {author} {\bibfnamefont {S.}~\bibnamefont {Kala}}, \bibinfo {author} {\bibfnamefont {M.}~\bibnamefont {Yousaf}}, \bibinfo {author} {\bibfnamefont {P.}~\bibnamefont {Singh}}, \bibinfo {author} {\bibfnamefont {F.}~\bibnamefont {Javed}}, \bibinfo {author} {\bibfnamefont {H.}~\bibnamefont {Nandan}}, \ and\ \bibinfo {author} {\bibfnamefont {G.}~\bibnamefont {Mustafa}},\ }\href@noop {} {\  (\bibinfo {year} {2026}{\natexlab{b}})},\ \Eprint {http://arxiv.org/abs/2610.23976} {arXiv:2610.23976 [gr-qc]} \BibitemShut {NoStop}%
\bibitem [{\citenamefont {Kala}\ \emph {et~al.}(2026{\natexlab{c}})\citenamefont {Kala}, \citenamefont {Saghafi}, \citenamefont {Yousaf}, \citenamefont {Nandan}, \citenamefont {Abdujabbarov}, \citenamefont {Yuan},\ and\ \citenamefont {Mustafa}}]{Kala:2026etg}%
  \BibitemOpen
  \bibfield  {author} {\bibinfo {author} {\bibfnamefont {S.}~\bibnamefont {Kala}}, \bibinfo {author} {\bibfnamefont {S.}~\bibnamefont {Saghafi}}, \bibinfo {author} {\bibfnamefont {M.}~\bibnamefont {Yousaf}}, \bibinfo {author} {\bibfnamefont {H.}~\bibnamefont {Nandan}}, \bibinfo {author} {\bibfnamefont {A.}~\bibnamefont {Abdujabbarov}}, \bibinfo {author} {\bibfnamefont {C.}~\bibnamefont {Yuan}}, \ and\ \bibinfo {author} {\bibfnamefont {G.}~\bibnamefont {Mustafa}},\ }\href {\doibase 10.1140/epjc/s10052-026-16206-w} {\bibfield  {journal} {\bibinfo  {journal} {Eur. Phys. J. C}\ }\textbf {\bibinfo {volume} {86}},\ \bibinfo {pages} {964} (\bibinfo {year} {2026}{\natexlab{c}})},\ \Eprint {http://arxiv.org/abs/2607.14170} {arXiv:2607.14170 [gr-qc]} \BibitemShut {NoStop}%
\bibitem [{\citenamefont {Skoup{\'y}}\ and\ \citenamefont {Witzany}(2025)}]{Skoupy:2024uan}%
  \BibitemOpen
  \bibfield  {author} {\bibinfo {author} {\bibfnamefont {V.}~\bibnamefont {Skoup{\'y}}}\ and\ \bibinfo {author} {\bibfnamefont {V.}~\bibnamefont {Witzany}},\ }\href {\doibase 10.1103/PhysRevLett.134.171401} {\bibfield  {journal} {\bibinfo  {journal} {Phys. Rev. Lett.}\ }\textbf {\bibinfo {volume} {134}},\ \bibinfo {pages} {171401} (\bibinfo {year} {2025})},\ \Eprint {http://arxiv.org/abs/2411.16855} {arXiv:2411.16855 [gr-qc]} \BibitemShut {NoStop}%
\bibitem [{\citenamefont {Ramond}\ and\ \citenamefont {Isoyama}(2025)}]{Ramond:2024sfp}%
  \BibitemOpen
  \bibfield  {author} {\bibinfo {author} {\bibfnamefont {P.}~\bibnamefont {Ramond}}\ and\ \bibinfo {author} {\bibfnamefont {S.}~\bibnamefont {Isoyama}},\ }\href {\doibase 10.1103/PhysRevD.111.064027} {\bibfield  {journal} {\bibinfo  {journal} {Phys. Rev. D}\ }\textbf {\bibinfo {volume} {111}},\ \bibinfo {pages} {064027} (\bibinfo {year} {2025})},\ \Eprint {http://arxiv.org/abs/2402.05049} {arXiv:2402.05049 [gr-qc]} \BibitemShut {NoStop}%
\bibitem [{\citenamefont {Costa}\ and\ \citenamefont {Nat{\'a}rio}(2015)}]{CostaNatario2015}%
  \BibitemOpen
  \bibfield  {author} {\bibinfo {author} {\bibfnamefont {L.~F.~O.}\ \bibnamefont {Costa}}\ and\ \bibinfo {author} {\bibfnamefont {J.}~\bibnamefont {Nat{\'a}rio}},\ }in\ \href {\doibase 10.1007/978-3-319-18335-0_6} {\emph {\bibinfo {booktitle} {Equations of Motion in Relativistic Gravity}}},\ \bibinfo {series} {Fundamental Theories of Physics}, Vol.\ \bibinfo {volume} {179},\ \bibinfo {editor} {edited by\ \bibinfo {editor} {\bibfnamefont {D.}~\bibnamefont {Puetzfeld}}, \bibinfo {editor} {\bibfnamefont {C.}~\bibnamefont {L{\"a}mmerzahl}}, \ and\ \bibinfo {editor} {\bibfnamefont {B.}~\bibnamefont {Schutz}}}\ (\bibinfo  {publisher} {Springer International Publishing},\ \bibinfo {year} {2015})\ pp.\ \bibinfo {pages} {215--258},\ \Eprint {http://arxiv.org/abs/1410.6443} {arXiv:1410.6443 [gr-qc]} \BibitemShut {NoStop}%
\bibitem [{\citenamefont {Costa}\ \emph {et~al.}(2018)\citenamefont {Costa}, \citenamefont {Lukes-Gerakopoulos},\ and\ \citenamefont {Semer{\'a}k}}]{Costa:2017kdr}%
  \BibitemOpen
  \bibfield  {author} {\bibinfo {author} {\bibfnamefont {L.~F.~O.}\ \bibnamefont {Costa}}, \bibinfo {author} {\bibfnamefont {G.}~\bibnamefont {Lukes-Gerakopoulos}}, \ and\ \bibinfo {author} {\bibfnamefont {O.}~\bibnamefont {Semer{\'a}k}},\ }\href {\doibase 10.1103/PhysRevD.97.084023} {\bibfield  {journal} {\bibinfo  {journal} {Phys. Rev. D}\ }\textbf {\bibinfo {volume} {97}},\ \bibinfo {pages} {084023} (\bibinfo {year} {2018})},\ \Eprint {http://arxiv.org/abs/1712.07281} {arXiv:1712.07281 [gr-qc]} \BibitemShut {NoStop}%
\bibitem [{\citenamefont {Lukes-Gerakopoulos}(2017)}]{Lukes-Gerakopoulos:2017cru}%
  \BibitemOpen
  \bibfield  {author} {\bibinfo {author} {\bibfnamefont {G.}~\bibnamefont {Lukes-Gerakopoulos}},\ }\href {\doibase 10.1103/PhysRevD.96.104023} {\bibfield  {journal} {\bibinfo  {journal} {Phys. Rev. D}\ }\textbf {\bibinfo {volume} {96}},\ \bibinfo {pages} {104023} (\bibinfo {year} {2017})},\ \Eprint {http://arxiv.org/abs/1709.08942} {arXiv:1709.08942 [gr-qc]} \BibitemShut {NoStop}%
\bibitem [{\citenamefont {Witzany}\ \emph {et~al.}(2019)\citenamefont {Witzany}, \citenamefont {Steinhoff},\ and\ \citenamefont {Lukes-Gerakopoulos}}]{Witzany:2018ahb}%
  \BibitemOpen
  \bibfield  {author} {\bibinfo {author} {\bibfnamefont {V.}~\bibnamefont {Witzany}}, \bibinfo {author} {\bibfnamefont {J.}~\bibnamefont {Steinhoff}}, \ and\ \bibinfo {author} {\bibfnamefont {G.}~\bibnamefont {Lukes-Gerakopoulos}},\ }\href {\doibase 10.1088/1361-6382/ab002f} {\bibfield  {journal} {\bibinfo  {journal} {Class. Quant. Grav.}\ }\textbf {\bibinfo {volume} {36}},\ \bibinfo {pages} {075003} (\bibinfo {year} {2019})},\ \Eprint {http://arxiv.org/abs/1808.06582} {arXiv:1808.06582 [gr-qc]} \BibitemShut {NoStop}%
\bibitem [{\citenamefont {Lukes-Gerakopoulos}\ \emph {et~al.}(2017)\citenamefont {Lukes-Gerakopoulos}, \citenamefont {Harms}, \citenamefont {Bernuzzi},\ and\ \citenamefont {Nagar}}]{LukesGerakopoulosEtAl2017}%
  \BibitemOpen
  \bibfield  {author} {\bibinfo {author} {\bibfnamefont {G.}~\bibnamefont {Lukes-Gerakopoulos}}, \bibinfo {author} {\bibfnamefont {E.}~\bibnamefont {Harms}}, \bibinfo {author} {\bibfnamefont {S.}~\bibnamefont {Bernuzzi}}, \ and\ \bibinfo {author} {\bibfnamefont {A.}~\bibnamefont {Nagar}},\ }\href {\doibase 10.1103/PhysRevD.96.064051} {\bibfield  {journal} {\bibinfo  {journal} {Physical Review D}\ }\textbf {\bibinfo {volume} {96}},\ \bibinfo {pages} {064051} (\bibinfo {year} {2017})},\ \Eprint {http://arxiv.org/abs/1707.07537} {arXiv:1707.07537 [gr-qc]} \BibitemShut {NoStop}%
\bibitem [{\citenamefont {Zeng}\ \emph {et~al.}(2025)\citenamefont {Zeng}, \citenamefont {Yang},\ and\ \citenamefont {Yu}}]{Zeng:2025tji}%
  \BibitemOpen
  \bibfield  {author} {\bibinfo {author} {\bibfnamefont {X.-X.}\ \bibnamefont {Zeng}}, \bibinfo {author} {\bibfnamefont {C.-Y.}\ \bibnamefont {Yang}}, \ and\ \bibinfo {author} {\bibfnamefont {H.}~\bibnamefont {Yu}},\ }\href {\doibase 10.1140/epjc/s10052-025-14989-y} {\bibfield  {journal} {\bibinfo  {journal} {Eur. Phys. J. C}\ }\textbf {\bibinfo {volume} {85}},\ \bibinfo {pages} {1242} (\bibinfo {year} {2025})},\ \Eprint {http://arxiv.org/abs/2508.03020} {arXiv:2508.03020 [gr-qc]} \BibitemShut {NoStop}%
\bibitem [{\citenamefont {Roy}\ \emph {et~al.}(2026)\citenamefont {Roy}, \citenamefont {Tapase}, \citenamefont {Kala}, \citenamefont {Nandan},\ and\ \citenamefont {Sen}}]{Roy:2026poj}%
  \BibitemOpen
  \bibfield  {author} {\bibinfo {author} {\bibfnamefont {S.}~\bibnamefont {Roy}}, \bibinfo {author} {\bibfnamefont {A.}~\bibnamefont {Tapase}}, \bibinfo {author} {\bibfnamefont {S.}~\bibnamefont {Kala}}, \bibinfo {author} {\bibfnamefont {H.}~\bibnamefont {Nandan}}, \ and\ \bibinfo {author} {\bibfnamefont {A.~K.}\ \bibnamefont {Sen}},\ }\href@noop {} {\enquote {\bibinfo {title} {{Light bending around the Kerr-Bertotti-Robinson black hole using material medium approach}},}\ } (\bibinfo {year} {2026}),\ \Eprint {http://arxiv.org/abs/2607.07437} {arXiv:2607.07437 [gr-qc]} \BibitemShut {NoStop}%
\bibitem [{\citenamefont {Li}\ \emph {et~al.}(2026)\citenamefont {Li}, \citenamefont {Yan},\ and\ \citenamefont {Yue}}]{Li:2025rtf}%
  \BibitemOpen
  \bibfield  {author} {\bibinfo {author} {\bibfnamefont {X.-Q.}\ \bibnamefont {Li}}, \bibinfo {author} {\bibfnamefont {H.-P.}\ \bibnamefont {Yan}}, \ and\ \bibinfo {author} {\bibfnamefont {X.-J.}\ \bibnamefont {Yue}},\ }\href {\doibase 10.1140/epjc/s10052-026-15441-5} {\bibfield  {journal} {\bibinfo  {journal} {Eur. Phys. J. C}\ }\textbf {\bibinfo {volume} {86}},\ \bibinfo {pages} {176} (\bibinfo {year} {2026})},\ \Eprint {http://arxiv.org/abs/2512.02921} {arXiv:2512.02921 [gr-qc]} \BibitemShut {NoStop}%
\bibitem [{\citenamefont {Hu}\ \emph {et~al.}(2026{\natexlab{a}})\citenamefont {Hu}, \citenamefont {Cai},\ and\ \citenamefont {Wang}}]{Hu:2026slp}%
  \BibitemOpen
  \bibfield  {author} {\bibinfo {author} {\bibfnamefont {L.}~\bibnamefont {Hu}}, \bibinfo {author} {\bibfnamefont {R.-G.}\ \bibnamefont {Cai}}, \ and\ \bibinfo {author} {\bibfnamefont {S.-J.}\ \bibnamefont {Wang}},\ }\href {\doibase 10.1103/dybn-n2vx} {\bibfield  {journal} {\bibinfo  {journal} {Phys. Rev. D}\ }\textbf {\bibinfo {volume} {114}},\ \bibinfo {pages} {L041501} (\bibinfo {year} {2026}{\natexlab{a}})},\ \Eprint {http://arxiv.org/abs/2603.18821} {arXiv:2603.18821 [gr-qc]} \BibitemShut {NoStop}%
\bibitem [{\citenamefont {Hu}\ \emph {et~al.}(2026{\natexlab{b}})\citenamefont {Hu}, \citenamefont {Cai}, \citenamefont {Jiang},\ and\ \citenamefont {Wang}}]{Hu:2026abi}%
  \BibitemOpen
  \bibfield  {author} {\bibinfo {author} {\bibfnamefont {L.}~\bibnamefont {Hu}}, \bibinfo {author} {\bibfnamefont {R.-G.}\ \bibnamefont {Cai}}, \bibinfo {author} {\bibfnamefont {S.-W.}\ \bibnamefont {Jiang}}, \ and\ \bibinfo {author} {\bibfnamefont {S.-J.}\ \bibnamefont {Wang}},\ }\href@noop {} {\  (\bibinfo {year} {2026}{\natexlab{b}})},\ \Eprint {http://arxiv.org/abs/2611.03123} {arXiv:2611.03123 [gr-qc]} \BibitemShut {NoStop}%
\bibitem [{\citenamefont {Mathisson}(1937)}]{Mathisson:1937:Acta:}%
  \BibitemOpen
  \bibfield  {author} {\bibinfo {author} {\bibfnamefont {M.}~\bibnamefont {Mathisson}},\ }\href@noop {} {\bibfield  {journal} {\bibinfo  {journal} {Acta Phys. Polon.}\ }\textbf {\bibinfo {volume} {6}},\ \bibinfo {pages} {163} (\bibinfo {year} {1937})}\BibitemShut {NoStop}%
\bibitem [{\citenamefont {{Papapetrou}}(1951)}]{Prap:1951:proRSPSA:}%
  \BibitemOpen
  \bibfield  {author} {\bibinfo {author} {\bibfnamefont {A.}~\bibnamefont {{Papapetrou}}},\ }\href {\doibase 10.1098/rspa.1951.0200} {\bibfield  {journal} {\bibinfo  {journal} {Proceedings of the Royal Society of London Series A}\ }\textbf {\bibinfo {volume} {209}},\ \bibinfo {pages} {248} (\bibinfo {year} {1951})}\BibitemShut {NoStop}%
\bibitem [{\citenamefont {{Dixon}}(1970)}]{Dixon:1970:RSPSA:}%
  \BibitemOpen
  \bibfield  {author} {\bibinfo {author} {\bibfnamefont {W.~G.}\ \bibnamefont {{Dixon}}},\ }\href {\doibase 10.1098/rspa.1970.0020} {\bibfield  {journal} {\bibinfo  {journal} {Proceedings of the Royal Society of London Series A}\ }\textbf {\bibinfo {volume} {314}},\ \bibinfo {pages} {499} (\bibinfo {year} {1970})}\BibitemShut {NoStop}%
\bibitem [{\citenamefont {{Dixon}}(1974)}]{Dixon:1974:RSPTA:}%
  \BibitemOpen
  \bibfield  {author} {\bibinfo {author} {\bibfnamefont {W.~G.}\ \bibnamefont {{Dixon}}},\ }\href {\doibase 10.1098/rsta.1974.0046} {\bibfield  {journal} {\bibinfo  {journal} {Philosophical Transactions of the Royal Society of London Series A}\ }\textbf {\bibinfo {volume} {277}},\ \bibinfo {pages} {59} (\bibinfo {year} {1974})}\BibitemShut {NoStop}%
\bibitem [{\citenamefont {Hackmann}\ \emph {et~al.}(2014)\citenamefont {Hackmann}, \citenamefont {L{\"a}mmerzahl}, \citenamefont {Obukhov}, \citenamefont {Puetzfeld},\ and\ \citenamefont {Schaffer}}]{Hackmann:2014tga}%
  \BibitemOpen
  \bibfield  {author} {\bibinfo {author} {\bibfnamefont {E.}~\bibnamefont {Hackmann}}, \bibinfo {author} {\bibfnamefont {C.}~\bibnamefont {L{\"a}mmerzahl}}, \bibinfo {author} {\bibfnamefont {Y.~N.}\ \bibnamefont {Obukhov}}, \bibinfo {author} {\bibfnamefont {D.}~\bibnamefont {Puetzfeld}}, \ and\ \bibinfo {author} {\bibfnamefont {I.}~\bibnamefont {Schaffer}},\ }\href {\doibase 10.1103/PhysRevD.90.064035} {\bibfield  {journal} {\bibinfo  {journal} {Phys. Rev. D}\ }\textbf {\bibinfo {volume} {90}},\ \bibinfo {pages} {064035} (\bibinfo {year} {2014})},\ \Eprint {http://arxiv.org/abs/1408.1773} {arXiv:1408.1773 [gr-qc]} \BibitemShut {NoStop}%
\bibitem [{\citenamefont {{Harms}}\ \emph {et~al.}(2016)\citenamefont {{Harms}}, \citenamefont {{Lukes-Gerakopoulos}}, \citenamefont {{Bernuzzi}},\ and\ \citenamefont {{Nagar}}}]{Harms2016PhRvD}%
  \BibitemOpen
  \bibfield  {author} {\bibinfo {author} {\bibfnamefont {E.}~\bibnamefont {{Harms}}}, \bibinfo {author} {\bibfnamefont {G.}~\bibnamefont {{Lukes-Gerakopoulos}}}, \bibinfo {author} {\bibfnamefont {S.}~\bibnamefont {{Bernuzzi}}}, \ and\ \bibinfo {author} {\bibfnamefont {A.}~\bibnamefont {{Nagar}}},\ }\href {\doibase 10.1103/PhysRevD.94.104010} {\bibfield  {journal} {\bibinfo  {journal} {\prd}\ }\textbf {\bibinfo {volume} {94}},\ \bibinfo {eid} {104010} (\bibinfo {year} {2016})},\ \Eprint {http://arxiv.org/abs/1609.00356} {arXiv:1609.00356 [gr-qc]} \BibitemShut {NoStop}%
\bibitem [{\citenamefont {Skoup{\'y}}\ \emph {et~al.}(2025)\citenamefont {Skoup{\'y}}, \citenamefont {Piovano},\ and\ \citenamefont {Witzany}}]{Skoupy:2025nie}%
  \BibitemOpen
  \bibfield  {author} {\bibinfo {author} {\bibfnamefont {V.}~\bibnamefont {Skoup{\'y}}}, \bibinfo {author} {\bibfnamefont {G.~A.}\ \bibnamefont {Piovano}}, \ and\ \bibinfo {author} {\bibfnamefont {V.}~\bibnamefont {Witzany}},\ }\href {\doibase 10.1103/x9yy-c2jq} {\bibfield  {journal} {\bibinfo  {journal} {Phys. Rev. D}\ }\textbf {\bibinfo {volume} {112}},\ \bibinfo {pages} {124054} (\bibinfo {year} {2025})},\ \Eprint {http://arxiv.org/abs/2506.20726} {arXiv:2506.20726 [gr-qc]} \BibitemShut {NoStop}%
\bibitem [{\citenamefont {{Suzuki}}\ and\ \citenamefont {{Maeda}}(1998)}]{Suz-Mae:1998:PhRvD:}%
  \BibitemOpen
  \bibfield  {author} {\bibinfo {author} {\bibfnamefont {S.}~\bibnamefont {{Suzuki}}}\ and\ \bibinfo {author} {\bibfnamefont {K.-I.}\ \bibnamefont {{Maeda}}},\ }\href {\doibase 10.1103/PhysRevD.58.023005} {\bibfield  {journal} {\bibinfo  {journal} {\prd}\ }\textbf {\bibinfo {volume} {58}},\ \bibinfo {eid} {023005} (\bibinfo {year} {1998})},\ \Eprint {http://arxiv.org/abs/gr-qc/9712095} {arXiv:gr-qc/9712095 [gr-qc]} \BibitemShut {NoStop}%
\bibitem [{\citenamefont {Hartl}(2003)}]{Hartl:2002ig}%
  \BibitemOpen
  \bibfield  {author} {\bibinfo {author} {\bibfnamefont {M.~D.}\ \bibnamefont {Hartl}},\ }\href {\doibase 10.1103/PhysRevD.67.024005} {\bibfield  {journal} {\bibinfo  {journal} {Phys. Rev. D}\ }\textbf {\bibinfo {volume} {67}},\ \bibinfo {pages} {024005} (\bibinfo {year} {2003})},\ \Eprint {http://arxiv.org/abs/gr-qc/0210042} {arXiv:gr-qc/0210042} \BibitemShut {NoStop}%
\bibitem [{\citenamefont {Ehlers}\ and\ \citenamefont {Rudolph}(1977)}]{Ehlers:1977gyn}%
  \BibitemOpen
  \bibfield  {author} {\bibinfo {author} {\bibfnamefont {J.}~\bibnamefont {Ehlers}}\ and\ \bibinfo {author} {\bibfnamefont {E.}~\bibnamefont {Rudolph}},\ }\href {\doibase 10.1007/BF00763547} {\bibfield  {journal} {\bibinfo  {journal} {Gen. Rel. Grav.}\ }\textbf {\bibinfo {volume} {8}},\ \bibinfo {pages} {197} (\bibinfo {year} {1977})}\BibitemShut {NoStop}%
\bibitem [{\citenamefont {{Han}}\ and\ \citenamefont {{Cheng}}(2017)}]{Han-Cheng:2017GReGr:}%
  \BibitemOpen
  \bibfield  {author} {\bibinfo {author} {\bibfnamefont {W.-B.}\ \bibnamefont {{Han}}}\ and\ \bibinfo {author} {\bibfnamefont {R.}~\bibnamefont {{Cheng}}},\ }\href {\doibase 10.1007/s10714-017-2214-y} {\bibfield  {journal} {\bibinfo  {journal} {General Relativity and Gravitation}\ }\textbf {\bibinfo {volume} {49}},\ \bibinfo {eid} {48} (\bibinfo {year} {2017})},\ \Eprint {http://arxiv.org/abs/1611.07602} {arXiv:1611.07602 [gr-qc]} \BibitemShut {NoStop}%
\bibitem [{\citenamefont {{Laarakkers}}\ and\ \citenamefont {{Poisson}}(1999)}]{William-Poisson:1999:ApJ:}%
  \BibitemOpen
  \bibfield  {author} {\bibinfo {author} {\bibfnamefont {W.~G.}\ \bibnamefont {{Laarakkers}}}\ and\ \bibinfo {author} {\bibfnamefont {E.}~\bibnamefont {{Poisson}}},\ }\href {\doibase 10.1086/306732} {\bibfield  {journal} {\bibinfo  {journal} {\apj}\ }\textbf {\bibinfo {volume} {512}},\ \bibinfo {pages} {282} (\bibinfo {year} {1999})},\ \Eprint {http://arxiv.org/abs/gr-qc/9709033} {arXiv:gr-qc/9709033 [gr-qc]} \BibitemShut {NoStop}%
\bibitem [{\citenamefont {{Urbanec}}\ \emph {et~al.}(2013)\citenamefont {{Urbanec}}, \citenamefont {{Miller}},\ and\ \citenamefont {{Stuchl{\'\i}k}}}]{Urbanec-etal:2013MNRAS:}%
  \BibitemOpen
  \bibfield  {author} {\bibinfo {author} {\bibfnamefont {M.}~\bibnamefont {{Urbanec}}}, \bibinfo {author} {\bibfnamefont {J.~C.}\ \bibnamefont {{Miller}}}, \ and\ \bibinfo {author} {\bibfnamefont {Z.}~\bibnamefont {{Stuchl{\'\i}k}}},\ }\href {\doibase 10.1093/mnras/stt858} {\bibfield  {journal} {\bibinfo  {journal} {\mnras}\ }\textbf {\bibinfo {volume} {433}},\ \bibinfo {pages} {1903} (\bibinfo {year} {2013})},\ \Eprint {http://arxiv.org/abs/1301.5925} {arXiv:1301.5925 [astro-ph.SR]} \BibitemShut {NoStop}%
\bibitem [{\citenamefont {Costa}\ \emph {et~al.}(2012)\citenamefont {Costa}, \citenamefont {Herdeiro}, \citenamefont {Natario},\ and\ \citenamefont {Zilhao}}]{Costa2012Helical}%
  \BibitemOpen
  \bibfield  {author} {\bibinfo {author} {\bibfnamefont {L.~F.}\ \bibnamefont {Costa}}, \bibinfo {author} {\bibfnamefont {C.}~\bibnamefont {Herdeiro}}, \bibinfo {author} {\bibfnamefont {J.}~\bibnamefont {Natario}}, \ and\ \bibinfo {author} {\bibfnamefont {M.}~\bibnamefont {Zilhao}},\ }\href {\doibase 10.1103/PhysRevD.85.024001} {\bibfield  {journal} {\bibinfo  {journal} {Physical Review D}\ }\textbf {\bibinfo {volume} {85}},\ \bibinfo {pages} {024001} (\bibinfo {year} {2012})}\BibitemShut {NoStop}%
\bibitem [{\citenamefont {Ovcharenko}\ and\ \citenamefont {Podolsky}(2026)}]{Ovcharenko:2026tos}%
  \BibitemOpen
  \bibfield  {author} {\bibinfo {author} {\bibfnamefont {H.}~\bibnamefont {Ovcharenko}}\ and\ \bibinfo {author} {\bibfnamefont {J.}~\bibnamefont {Podolsky}},\ }\href {\doibase 10.1103/skq4-mn78} {\bibfield  {journal} {\bibinfo  {journal} {Phys. Rev. Lett.}\ }\textbf {\bibinfo {volume} {137}},\ \bibinfo {pages} {201403} (\bibinfo {year} {2026})},\ \Eprint {http://arxiv.org/abs/2608.21672} {arXiv:2608.21672 [gr-qc]} \BibitemShut {NoStop}%
\bibitem [{\citenamefont {{Jefremov}}\ \emph {et~al.}(2015)\citenamefont {{Jefremov}}, \citenamefont {{Tsupko}},\ and\ \citenamefont {{Bisnovatyi-Kogan}}}]{Jefremov2015PhRvD}%
  \BibitemOpen
  \bibfield  {author} {\bibinfo {author} {\bibfnamefont {P.~I.}\ \bibnamefont {{Jefremov}}}, \bibinfo {author} {\bibfnamefont {O.~Y.}\ \bibnamefont {{Tsupko}}}, \ and\ \bibinfo {author} {\bibfnamefont {G.~S.}\ \bibnamefont {{Bisnovatyi-Kogan}}},\ }\href {\doibase 10.1103/PhysRevD.91.124030} {\bibfield  {journal} {\bibinfo  {journal} {\prd}\ }\textbf {\bibinfo {volume} {91}},\ \bibinfo {eid} {124030} (\bibinfo {year} {2015})},\ \Eprint {http://arxiv.org/abs/1503.07060} {arXiv:1503.07060 [gr-qc]} \BibitemShut {NoStop}%
\end{thebibliography}%
\end{document}